\documentclass[11pt,a4paper,twoside]{article}

\usepackage[
  left=20mm,
  right=20mm,
  top=30mm,
  bottom=30mm
]{geometry}

\usepackage{amsmath,amssymb}
\usepackage{graphicx}
\usepackage{caption}
\usepackage{natbib} 
\usepackage{comment}
\usepackage{xcolor}
\usepackage{stmaryrd}

\usepackage[T1]{fontenc}
\usepackage{lmodern}
\usepackage{setspace}
\usepackage{fancyhdr}

\fancypagestyle{firstpage}{
    \fancyhf{}
    \fancyhead[C]{\small\textbf{\textit{
        Non-peer-reviewed preprint submitted for consideration}}}
    \fancyfoot[C]{\thepage}
    
}

\title{
  Free-surface effects on the slip stability of rate-and-state faults
}

\author{
  Ari G. Silver$^{1}$, Federico Ciardo$^{1,2}$\\
  \\
  \small
  $^{1}$Department of Civil and Environmental Engineering, Northwestern University, Evanston, IL, USA\\
  \small
  $^{2}$Theoretical and Applied Mechanics, Northwestern University, Evanston, IL, USA\\
  \small
  \texttt{federico.ciardo@northwestern.edu}
}

\date{} % Do not add a date

\usepackage{lineno}
\begin{document}
\maketitle
\thispagestyle{firstpage}

% ----------------------------------------------------------------------
% Abstract
% ----------------------------------------------------------------------
\begin{abstract}
We investigate the mechanical controls governing slip behavior on rate-and-state faults below a free surface, where shear-normal coupling generally arises. 
We combine exact half-space boundary-integral operators with generalized linear and leading-order self-similar nonlinear stability analyses of finite rate-weakening fault patches. The formulation considers arbitrary dip, modes II and III, and buried (locked) and surface-breaking (unlocked) fault configurations. Linear stability is analyzed about uniform or nonuniform steady sliding, invoking a frozen-time analysis for relevant time-dependent configurations. For unlocked faults, the perturbations follow a universal trajectory in the complex plane, parametrized by the patch half-length and eigenstiffness spectrum, with the critical angular frequency depending solely on the rate-weakening friction ratio. Further, we find that the free-surface effect is characterized by the depth-to-half-length and rate-weakening friction ratios, and it reduces both the semi-analytically determined linear stability threshold and the nonlinear nucleation threshold. For locked faults, the free surface similarly reduces the linear stability threshold, but it is comparatively much more sensitive, unable to recover unbounded medium solutions until much larger normalized depths. This reduction found across all configurations indicates that faults can destabilize over shorter normalized lengths than predicted by unbounded models. For a representative unlocked mode II case, the nonlinear threshold and frustrated-instability interval width each decrease by about $43\%$, shifting the patch-size range supporting aseismic transients. These results are verified using quasi-dynamic boundary-element simulations and provide a mechanical framework for understanding depth-dependent slip behavior.

\end{abstract}

% ----------------------------------------------------------------------
\section{Introduction}

Over the past thirty years, advances in geophysical observation, laboratory experiments, and numerical models have helped improve our understanding of the large spectrum of slip behavior found on faults worldwide. Among these various slip phenomena are slow slip events (SSEs), which were first widely observed via continuous Global Positioning System (cGPS) data in northeast Japan (e.g., \citet{Hekietal1997}), the Boso Peninsula in central Japan (e.g., \citet{Ozawaetal2003}), the Nankai Trough in southeast Japan (e.g., \citet{Ozawaetal2001}), and the Cascadia subduction zone (e.g., \citet{Dragertetal2001,SchwartzRokosky2007}). SSEs possess distinctively long periods, cumulatively slipping centimeters over days to months \citep{SchwartzRokosky2007, SafferWallace2015}. SSEs are also thought to modulate stress and energy along a fault, accounting for a significant portion of the energy budget with moment magnitudes around $M_W\approx6$ and as high as $M_W\approx8$ \citep{Burgmann2018}. Detecting SSEs, however, is notably challenging due to their characteristic silence on seismograms \citep{Dragertetal2001, SchwartzRokosky2007}. Early observations predominantly identified SSEs at depths of approximately $30$--$50$ km, downdip of the seismogenic zone. With more advanced and accessible observational techniques, however, SSEs have recently been identified to nucleate at depths much shallower (< 15 km) than previously thought, updip of the seismogenic zone where frictional processes and brittle, elastic deformation dominate; In addition to cGPS measurements, this includes data from strainmeters, creepmeters, accelerometers, interferometric synthetic-aperture radars (InSAR), and absolute pressure gauges (APG) in boreholes from off-shore drilling projects (e.g., \citet{Thomasetal2014,Wallaceetal2016,ObaraKato2016,Mildonetal2024,DiMonteetal2025}). Most commonly, shallow SSEs have been observed in subduction zones and reverse faults around the world, notably in the Nankai Trough (e.g., \citet{ObaraKato2016,Arakietal2017}), the Hikurangi Margin in New Zealand (e.g., \citet{WallaceBeavan2010,Wallaceetal2016}), the Nicoya and Osa Peninsulas in Costa Rica (e.g., \citet{Jiangetal2017,Perryetal2023}), central Ecuador (e.g., \citet{Valleeetal2013}), and the Longitudinal Valley Fault (LVF) in east Taiwan (e.g., \citet{Thomasetal2014}). Shallow SSEs have also been detected in strike-slip faults, including the Izmit segment of the North Anatolian Fault (NAF) (e.g., \citet{Neyrincketal2024}) and the Southern San Andreas Fault (SSAF) in California (e.g., \citet{DiMonteetal2025}). Recently, a shallow SSE was found on the Pisia-Skinos fault in the Gulf of Corinth, Greece, extending the possibility of shallow SSEs to normal fault settings \citep{Mildonetal2024}.

Although the specific link is not entirely understood, the role of SSEs is important for understanding the seismic cycle. SSEs have been shown to correlate spatiotemporally with other transient slip phenomena: slow earthquakes (SEQs), very-low frequency earthquakes (VLFEs) and non-volcanic tremor (e.g., \citet{RogersDragert2003,Obaraetal2004,ObaraHirose2006,SchwartzRokosky2007}), which in turn has helped researchers locate possible sources of shallow SSEs \citep{Arakietal2017}. The interpretation of SSEs with respect to seismic hazard is twofold. Some argue that SSEs reduce the accumulated slip deficit, thereby decreasing the seismic hazard (e.g., \citet{Burgmann2018}). Conversely, others observe that SSEs increase in activity during the preseismic period (e.g., \citet{Vossetal2017}), possessing the ability to trigger seismic tremor \citep{NieBarbot2021}. This makes shallow SSEs particularly important to investigate given the potential of near-trench fault segments to host shallow and tsunamigenic earthquakes \citep{SafferWallace2015,Wallaceetal2016,Jiangetal2017,Perryetal2023}.

\subsection{Mechanical framework for slip stability}

The formulation of the rate-and-state friction (RSF) laws by \citet{Dieterich1979} and \citet{Ruina1983} marked a major advance in the study of fault slip and earthquake mechanics. Unlike some earlier friction laws, RSF captured both frictional weakening and time-dependent healing, allowing for periodic stick-slip instabilities. Since then, many studies have aimed to understand the character and controls of fault slip instabilities, developing models that couple elastic deformation with RSF. Slipping interfaces were initially represented as single- and multiple-degree-of-freedom spring-block models (e.g., \citet{Guetal1984,RiceTse1986,CaoAki1986}), which eventually evolved into models with planar faults embedded in continuous elastic bodies (e.g., \citet{Rice1993,Lapustaetal2000,UenishiRice2003,LapustaRice2003,LapustaLiu2009}).

For steady sliding on an elasto-frictional interface, the constitutive character of the friction is one of the primary controls on slip stability. Frictional interfaces that are rate-weakening (RW) promote spontaneous instabilities, whereas rate-strengthening (RS) friction dampens all accelerations and steady sliding is maintained \citep{Riceetal2001}. The earliest investigations of slip stability with RSF used a single-degree-of-freedom spring-block slider with RW friction to define a quasi-static critical stiffness \citep{Ruina1983}:
\begin{equation}
    k_\text{c}=\frac{\sigma_N(b-a)}{D_c},
    \label{eq:kRSF}
\end{equation}
where $a$, $b$, and $D_c$ are RSF parameters and $\sigma_N$ is the normal stress. It was found that when the stiffness $k$ of a spring-block slider was greater than $k_c$ and the system was perturbed with tiny perturbations, the frictional shear stress would stabilize with slip. Conversely, if $k<k_c$, then the frictional shear stress would drop, leading to large amplitude stick-slip motion.

The stability of the spring--slider system was examined further by \citet{Guetal1984}, who investigated the nonlinear quasi-static dynamics for the coupled slip state-state evolution law (using the Ruina-Dieterich slip law). Their analysis showed that the linear stability threshold \eqref{eq:kRSF} does not necessarily imply global stability: even for $k>k_c$, where sufficiently small perturbations decay, sufficiently large perturbations can trigger unstable slip. At $k=k_c$, both periodic and unstable trajectories may occur depending on the initial perturbation.

\citet{ranjith_stability_1999} subsequently performed a corresponding nonlinear stability analysis for the Dieterich-Ruina aging law. In this case, the critical stiffness provides a sharp stability boundary under constant loading velocity: steady sliding is stable for $k>k_c$, unstable for $k<k_c$, and periodic at $k=k_c$. These results demonstrated that the nonlinear stability of rate-and-state systems depends fundamentally on the choice of state-evolution law, even though the two laws share the same linear stability threshold.

With increasing computational capabilities, fault models evolved from idealized spring--slider systems to continuum formulations capable of representing quasi-static, quasi-dynamic, and fully dynamic deformation in two and three dimensions \citep[e.g.,][]{Rice1993,Lapustaetal2000,LapustaRice2003,RubinAmpuero2005,LapustaLiu2009}. These models reproduced a broader range of slip behaviors observed on natural faults, including steady creep, recurrent aseismic transients, and earthquake cycles \citep[e.g.,][]{LiuRice2007,Rubin2008,NieBarbot2021}. \citet{LiuRice2007} were among the first to interpret spontaneous SSEs within a mechanical framework as frustrated slip instabilities. These studies helped reinforce the idea that aseismic transients lie within an intermediate slip stability phase, representing the transition from stable creep to dynamic rupture \citep{ViescaGaragash2026}. More specifically, aseismic transients are linearly unstable but nonlinearly stable, bounded in the phase space by a linear stability regime and a nonlinear instability regime; In the former, perturbations from steady state decay over time, whereas in the latter, they grow into large dynamic ruptures. 

This mechanical interpretation of spontaneous SSEs as frustrated instabilities has since motivated an abundance of parametric studies aimed at identifying the conditions for which SSEs emerge. SSEs have been argued to be the result of transitional friction properties (e.g., \citet{LiuRice2007, SafferWallace2015}), heterogeneities in friction (e.g., \citet{SchwartzRokosky2007, Skarbeketal2012}), dilatant strengthening (e.g., \citet{Segalletal2010}), elevated pore pressure (e.g., \citet{LiuRice2007,Rubin2008,SafferWallace2015}), fluctuations in pore pressure (e.g., \citet{PerezSilvaetal2023,Ozawaetal2024}), and geometric complexity (e.g., \citet{Romanetetal2018}).

Evident from the stability analysis of a spring-block slider, an important mechanical control on slip behavior is the stiffness of the fault, which, for a finite interface, is inversely proportional to its length. Slip stability as a function of normalized fault length has been previously investigated by, e.g., \citet{LiuRice2007,Rubin2008,Viesca2016a,Viesca2016b}. More recently, \citet{CiardoViesca2025} clarified the linear stability of a uniformly sliding, finite planar fault with rate-weakening friction embedded in an unbounded elastic medium, while \citet{ViescaGaragash2026} further examined the dependence of linear and nonlinear stability on fault size and loading conditions in the same unbounded-medium setting.

For a uniformly sliding fault in an unbounded two-dimensional medium, the critical half-length for linear instability is \citep{CiardoViesca2025,ViescaGaragash2026}:
\begin{equation}
    \frac{L_c}{L_b} \simeq \frac{0.578886941\ldots}{1-a/b},
\label{eq:unlocked_deep}
\end{equation}
$L_b$ being a scaling factor that emerges from the elasto-frictional coupling, defined as:
\begin{gather}
    L_b = \frac{\mu^\prime D_c}{b\sigma^\prime_N} \quad \text{with} \quad  \mu^\prime=
    \begin{cases}
        \dfrac{\mu}{1-\nu} & \text{Mode II}\\
        \mu & \text{Mode III}
    \end{cases}
\end{gather}
where $\sigma^\prime_N$ is the effective normal stress and $\mu^\prime$ is the slip-mode-dependent effective shear modulus with Poisson's ratio $\nu$. Because $\sigma_N^\prime$ can vary widely with fault pressurization and geometric setting relative to the free surface, and $D_c$ depends on the frictional properties and characteristic length scales of the fault interface, the resulting elasto-frictional length $L_b$ can range from meters to tens of kilometers.

In Eq. \eqref{eq:unlocked_deep}, $L_c$ marks the loss of linear stability of steady sliding, rather than the onset of a seismic, inertia-driven event. At $L=L_c$, a complex-conjugate pair of eigenvalues crosses the imaginary axis on a complex plane through a Hopf bifurcation, and for $L>L_c$ small perturbation can grow into finite-amplitude oscillations \citep{Putelatetal2010,Viesca2016b}. The prefactor $0.578886941\ldots$ is closely related to the eigenvalue problem of \citet{UenishiRice2003}, although the two studies address different instability problems. \citet{UenishiRice2003} obtained the same minimum elastic eigenvalue in the context of slip-weakening rupture nucleation, whereas \citet{CiardoViesca2025} showed that it governs the linear stability of a finite rate-and-state fault. Importantly, this value is smaller than the classical prefactor $2/\pi\simeq0.63662$ of \citet{Rice1993}, implying that instability can occur on patches that would otherwise be predicted to remain stable.

Continuing with the unbounded medium reference problem, linear stability alone does not determine whether the subsequent acceleration remains bounded or develops into runaway rupture. At this stage, the choice of the state evolution becomes important. For the aging law, nonlinear stability analysis for finite faults in a continuum identify a second critical half-length $L_{c,\mathrm{nl}}>L_c$, corresponding to the minimum patch size capable of supporting self-similar blow-up acceleration \citep{RubinAmpuero2005,Viesca2016b}:
\begin{equation}
    \frac{L_{c,\mathrm{nl}}}{L_b}\simeq
    \begin{cases}
       1.3774\ldots & 0<a/b\leq 0.3781\ldots\\
       \dfrac{1}{\pi(1-a/b)^2} & a/b\rightarrow1
    \end{cases}\end{equation}

The two critical half-lengths therefore delimit distinct stability regimes. For $L<L_c$, sufficiently small perturbations to steady sliding decay. For $L_c<L<L_{c,\mathrm{nl}}$, steady sliding is linearly unstable, but the patch is too small to support a self-sustained nonlinear acceleration toward blow-up. This intermediate range provides a mechanical framework for frustrated instabilities and aseismic transients. For $L>L_{c,\mathrm{nl}}$, this size limitation is removed and accelerating solutions can formally approach finite-time blow-up, at which point inertial and elastodynamic effects become important.

Both critical lengths reported above, however, are obtained for faults embedded in unbounded elastic media. It therefore remain unclear how proximity to the Earth's free-surface modifies these critical thresholds and at what burial depth the unbounded medium approximation stop to be adequate. This question is particularly relevant to shallow slow slip phenomena because a free-surface-induced change in either $L_c$ or $L_{c,\mathrm{nl}}$ can alter the range of fault patches capable of supporting frustrated instabilities.

Several earthquake-cycle and fault slip studies have incorporated a traction-free surface for particular geometries \citep[e.g.,]{Rice1993,Lapustaetal2000,LiuRice2007,Rubin2008, Kanekoetal2013,Viesca2016b}, but these contributions were not aimed at developing a free-surface stability framework. To our knowledge, the only previous study addressing the influence of a traction-free surface on the linear stability of finite rate-and-state faults is by \citet{skarbek_stability_2025}, who considered dip-slip and vertical strike-slip geometries. That analysis, however, assumes a spatially uniform sliding state, and therefore does not address a locked configuration in which the background slip rate itself is spatially nonuniform. Moreover, for a buried vertical strike-slip fault whose up-dip boundary remains below the free surface, \cite{skarbek_stability_2025} uses the full-space elastic kernel directly to the half-space problem. This omits the image contribution required to satisfy the traction-free boundary and therefore remove the finite-depth dependence of that configuration, except in the deep limit. A stability framework that consistently accounts for the half-space elastic response, fault depth and orientation, deformation mode, and different shallow boundary conditions therefore remains lacking.

Here, we develop such a framework to quantify how the free surface modifies the linear stability of both surface-breaking (unlocked) and buried (locked) rate-and-state fault patches under mode II and mode III deformation. For the unlocked configuration, we additionally extend the nonlinear stability analysis to determine how proximity to the free surface modifies the minimum patch size capable of supporting accelerating slip. Together, these results allow us to assess how fault geometry, burial depth, and shallow boundary condition modify the range of patch sizes compatible with frustrated slip instabilities.

\section{Conceptual models}
\label{sec:conceptual_models}

\begin{figure}[t!]
    \centering
    \includegraphics[width=1.0\linewidth]{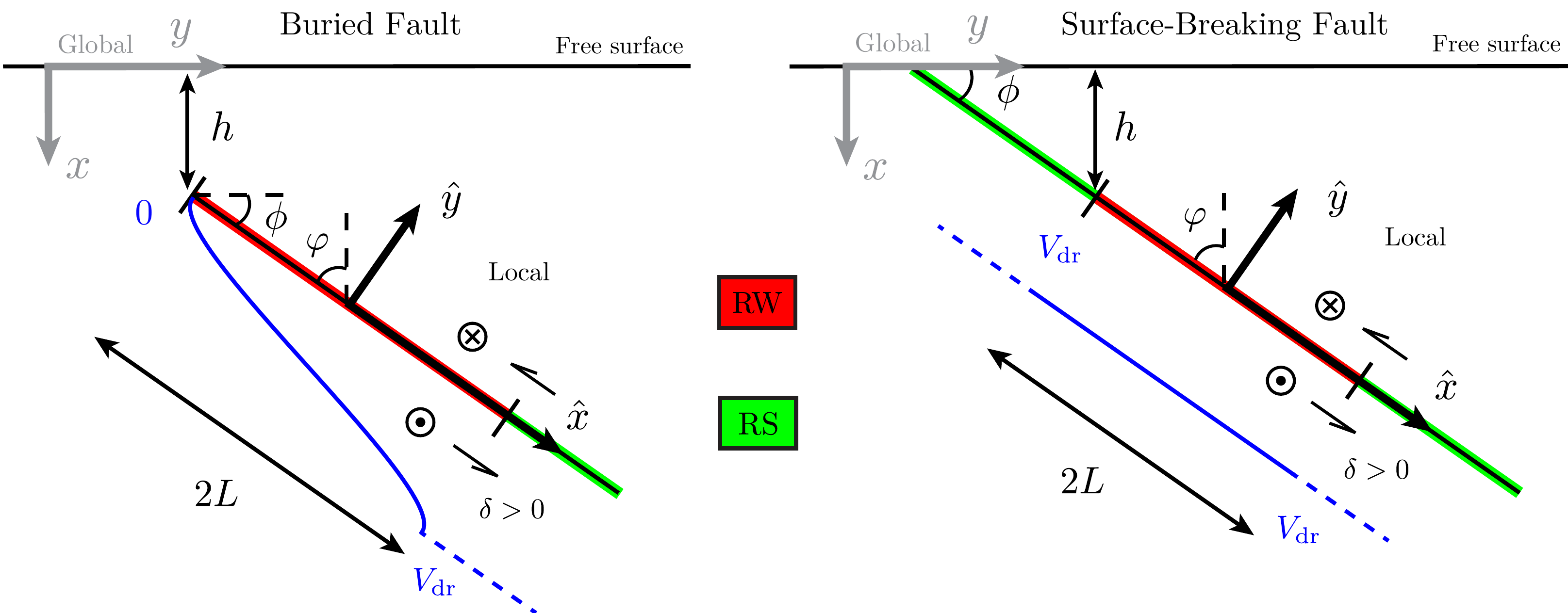}
    \caption{Schematics of buried (left) and surface-breaking (right) RSF fault models.}
    \label{fig:ModelSchematic}
\end{figure}

We consider two idealized configurations of a planar fault embedded in a homogeneous, linear-elastic half-space and subject to either in-plane (mode II) or anti-plane (mode III) shear (see Fig.~\ref{fig:ModelSchematic}). We restrict attention to two-dimensional deformation: Mode II is considered under plane-strain conditions, whereas mode III corresponds to anti-plane shear, with displacement in the out-of-plane direction and all fields invariant along that direction. In both configurations, a finite rate-weakening (RW) segment of length $2L$ represents the portion of the fault that has the potential to develop a slip instability. The shallow edge of the RW fault segment is located at a vertical depth $h$ below the traction-free surface.

The fault orientation is specified by the dip angle $\phi$, measured clockwise from the horizontal toward the downdip direction, as shown in Fig.~\ref{fig:ModelSchematic}. We introduce a right-handed local Cartesian coordinate system $(\hat{x},\hat{y},\hat{z})$, with $\hat{x}$ tangent to the fault and directed downdip, from the shallow toward the deep end of the RW segment, and $\hat{z}$ directed out of the two-dimensional cross section. The fault-normal direction $\hat{y}$ is determined by $\hat{\mathbf{x}}\times\hat{\mathbf{y}}=\hat{\mathbf{z}}$. The origin is located at the midpoint of the RW segment, such that $-L\leq\hat{x}\leq L$, with $\hat{x}=-L$ and $\hat{x}=+L$ corresponding to the shallow and deep ends, respectively.

We adopt the displacement-discontinuity convention of Hills et al. (1996): for an observer moving along the fault in the positive $\hat{x}$ direction, the side of the cut to the right is denoted by $+$ and the side to the left by $-$. With the local coordinate system defined above, the $+$ side therefore corresponds to $\hat{y}<0$, whereas the $-$ side corresponds to $\hat{y}>0$. Accordingly, we define $\mathbf{u}^{+}(\hat{x},t) = \lim_{\hat y\to0^-}\mathbf{u}(\hat{x},\hat y,t)$, $\mathbf{u}^{-}(\hat{x},t) = \lim_{\hat y\to0^+}\mathbf{u}(\hat{x},\hat y,t)$.
The superscripts $+$ and $-$ thus identify the positive and negative sides of the cut and should not be confused with the signs of the fault-normal coordinate $\hat y$.

The signed slip is defined as the displacement discontinuity
\begin{equation}
    \delta(\hat{x},t)
    =
    \begin{cases}
        u_{\hat{x}}^{+}(\hat{x},t)-u_{\hat{x}}^{-}(\hat{x},t),
        & \text{Mode II},\\[4pt]
        u_{\hat{z}}^{+}(\hat{x},t)-u_{\hat{z}}^{-}(\hat{x},t),
        & \text{Mode III}.
    \end{cases}
\end{equation}
For mode II, positive slip corresponds to motion of the $\hat y<0$ side in the $+\hat{x}$ direction relative to the $\hat y>0$ side. Equivalently, the $\hat y>0$ side moves in the $-\hat{x}$ direction relative to the $\hat y<0$ side. Thus, for $0^\circ<\phi<90^\circ$, positive slip corresponds to reverse fault motion, as shown in Fig.~\ref{fig:ModelSchematic}. For mode III, positive slip corresponds to motion of the $\hat y<0$ side in the $+\hat{z}$ direction relative to the $\hat y>0$ side, consistent with the strike-slip sense indicated by the $\odot$ and $\otimes$ symbols. The signed slip rate is $V(\hat{x},t)=\partial\delta(\hat{x},t)/\partial t$,
and throughout this work we consider sliding with $V>0$.

Mode II deformation therefore represents dip-slip faulting. With our convention, positive slip corresponds to reverse faulting for $0^\circ<\phi<90^\circ$ and to normal faulting for $90^\circ<\phi<180^\circ$. In the latter case, the conventional geological dip is $180^\circ-\phi$. By contrast, mode III deformation represents strike-slip faulting for $0^\circ<\phi<90^\circ$. Under an Andersonian stress state and a representative rock friction coefficient of approximately $0.6$, optimally oriented reverse and normal faults have conventional dips of roughly $30^\circ$ and $60^\circ$, respectively; These correspond approximately to $\phi\simeq30^\circ$ for reverse faulting and $\phi\simeq120^\circ$ for normal faulting in the convention adopted here. Conversely, (within the two-dimensional anti-plane reduction considered for mode III deformation) strike-slip faults are associated with approximately vertical ($\phi=90^\circ$) fault planes. Although these orientations provide useful reference geometries for reverse, normal, and strike-slip faulting, we retain the more general range of $\phi$ needed to characterize the geometric dependence of the free-surface effect, invoking the representative fault orientations for certain cases throughout.

With these geometric and slip conventions defined, we now introduce the two idealized fault configurations considered in this study. Both configurations are examined under mode II and mode III deformation. In each case, the potentially unstable region is represented by the same finite RW segment of length $2L$, whose shallow edge remains buried at a vertical depth $h>0$. The two configurations differ in the mechanical condition imposed updip of the RW segment and, consequently, in their background sliding state. We refer to them as the \emph{buried} (or \emph{locked}) and \emph{surface-breaking} (or \emph{unlocked}) configurations.

\paragraph{Buried fault}
In the first conceptual model, the shallow edge of the RW segment, located at $\hat{x}=-L$ and depth $h$, is constrained against slip (see Fig.~\ref{fig:ModelSchematic}-left). We refer to this configuration as the \emph{buried} or \emph{locked} model. This represents an idealized case in which the fault immediately updip of the RW segment is effectively locked over the timescale of a slip instability. Similar configurations, with a potentially unstable region bounded by a locked edge and driven from the opposite side, have been considered in previous rate-and-state models \citep[e.g.,][]{LiuRice2007,Rubin2008}. In those models, however, the imposed slip rate at the downdip boundary represents the steadily deforming deeper portion of a subduction interface, toward the transition to ductile deformation. Here, $V_{\rm dr}$ represents a prescribed loading rate applied at the deep edge of the RW segment. It may be interpreted, for example, as the approximately steady slip rate of an adjacent creeping region during a period of postseismic afterslip, which progressively loads the RW patch.

Accordingly, the background slip rate satisfies $V_0(-L)=0$ and $V_0(+L)=V_{\rm dr}$. The resulting background slip-rate distribution $V_0(\hat{x})$ is spatially nonuniform and is determined by the steady elasto-frictional balance. Because the endpoint rates are held fixed, slip-rate perturbations vanish at both ends of the RW segment.

\paragraph{Surface-breaking fault}
In the second conceptual model, the fault extends continuously updip from the RW segment to the free surface (Fig.~\ref{fig:ModelSchematic}-right), while the RW segment itself remains buried at depth $h>0$. The RW segment is surrounded by more stable rate-strengthening portions of the fault, representing an unstable region embedded within stably creeping surroundings. Such spatial variations in frictional stability have been widely used in models of slow slip \citep[e.g.,][]{Rubin2008,SafferWallace2015} and may also arise from geological or frictional heterogeneity \citep[e.g.,][]{Skarbeketal2012}.

We prescribe the surrounding RS regions to slide at the background loading rate and neglect their response to infinitesimal perturbations within the RW segment. Perturbations are therefore confined to the RW region and vanish at its two ends, while background creep remains allowed. This provides a limiting approximation to the pinned-nucleation configuration discussed by \citet{ViescaGaragash2026}. The background slip rate within the RW segment is consequently uniform, $V_0(\hat{x})=V_{\rm dr}$.

The shallow RS region accommodates aseismic creep between the RW segment and the free surface. Such creep may be maintained by different mechanisms during the seismic cycle. For example, \citet{WangEtAl2026} proposed that prolonged postseismic afterslip and interseismic stress transfer through a leaky stress shadow can sustain shallow creep along the Nankai megathrust. Similar stress leakage has been invoked for shallow creep along strike-slip faults \citep[e.g.,][]{Kanekoetal2013}.

The two models therefore differ primarily in their updip boundary condition and background sliding state. In the locked model, the shallow edge of the RW segment does not slide and $V_0(\hat{x})$ is spatially nonuniform. In the unlocked model, the fault continues through a creeping RS region to the free surface and $V_0(\hat{x})=V_{\rm dr}$. The terms \emph{locked} and \emph{unlocked} refer to these background conditions; in both cases, slip-rate perturbations vanish at the ends of the RW segment.

To isolate the elastic effect of the free surface, we consider a controlled reference problem in which the background effective normal stress and the material and frictional properties are spatially uniform and are held fixed as the burial depth is varied. This simplified assumption is not intended to represent natural depth variations in effective stress, but rather to isolate the effect of the free surface on fault stability. In natural settings, variations in lithostatic stress and pore-fluid pressure would introduce an additional depth dependence through the effective normal stress and the associated elasto-frictional length scale $L_b$, and may further modify the stability boundaries considered here. These effects are left outside the scope of the present analysis.

We likewise neglect depth-dependent thermal effects. Although shallow and deep SSEs occur over different temperature ranges \citep{SafferWallace2015}, our objective here is to first characterize the mechanical contribution of the free surface under otherwise controlled conditions.

\section{Governing equations}
\label{sec:governing_equation}

Here we formulate the elasto-frictional equations governing slip on the finite RW segment. These equations provide the common mechanical framework for both the buried and surface-breaking configurations introduced in Section~\ref{sec:conceptual_models}, and for both mode II and mode III deformation. We denote by $\sigma_{\hat{\imath}\hat{\jmath}}$, the stress components expressed in the local coordinate system $(\hat{x},\hat{y},\hat{z})$, adopting the convention that normal stress is positive in compression. The first index identifies the traction direction and the second the normal to the plane on which the traction acts. Thus, $\sigma_{\hat{x}\hat{y}}$ and $\sigma_{\hat{z}\hat{y}}$ denote the shear tractions for mode II and mode III deformation, respectively, whereas $\sigma_{\hat{y}\hat{y}}$ denotes the normal traction. The signs of the shear components follow the fault orientation and displacement-jump conventions.

The total traction is decomposed into a prescribed time-independent background contribution and an elastic contribution associated with slip within the RW segment:
\begin{equation}
\sigma_{\hat{\imath}\hat{\jmath}}(\hat{x},t)=\sigma_{\hat{\imath}\hat{\jmath}}^b(\hat{x})+\sigma_{\hat{\imath}\hat{\jmath}}^\text{el}(\hat{x},t).
\label{eq:traction_decomposition}
\end{equation}

For the finite segment $-L\leq\hat{x}\leq L$, the elastic traction induced by slip can be expressed using a boundary-integral representation \citep[e.g.,][]{Hillsetal1996},
\begin{equation}
\sigma_{\hat{\imath}\hat{\jmath}}^\text{el}(\hat{x},t)=-\frac{\mu'}{2\pi}\int_{-L}^{L}\frac{\partial\delta(\hat{\xi},t)}{\partial\hat{\xi}} K_{\hat{\imath}\hat{\jmath}}(\hat{x},\hat{\xi}) \,d\hat{\xi} \equiv \mathcal{L}_{\hat{\imath}\hat{\jmath}}[\delta(\hat x,t)],
\label{eq:elastic_operator}
\end{equation}
where $\hat{\xi}$ denotes the source coordinate along the fault, that is the position of the point dislocation on the fault. The elastic kernel $K_{\hat{\imath}\hat{\jmath}}(\hat{x},\hat{\xi})$ can be decomposed into an unbounded-medium contribution and a free-surface correction:
\begin{equation}
K_{\hat{\imath}\hat{\jmath}}(\hat{x},\hat{\xi})=K_{\hat{\imath}\hat{\jmath}}^{\infty}(\hat{x},\hat{\xi})+
K_{\hat{\imath}\hat{\jmath}}^\text{FS}(\hat{x},\hat{\xi},h,\phi).
\label{eq:kernel_decomposition}
\end{equation}
For mode II deformation, $(\hat{\imath},\hat{\jmath})=(\hat{x},\hat{y})$ for the shear traction and $(\hat{\imath},\hat{\jmath})=(\hat{y},\hat{y})$ for the normal traction. For mode III deformation, $(\hat{\imath},\hat{\jmath})=(\hat{z},\hat{y})$ for the shear traction.

For the shear traction, the unbounded-medium kernel contains the Cauchy singularity associated with a point dislocation in an unbounded elastic medium. Its contribution therefore takes the form of a finite Hilbert transform of the slip gradient $\partial\delta(\hat \xi,t)/\partial\hat{\xi}$. For the mode II normal traction, $K_{\hat{y}\hat{y}}^{\infty}=0$, such that slip-induced changes in normal traction arise entirely from the free-surface contribution. Because the RW segment remains buried at $h>0$ in both conceptual models, the free-surface correction is non-singular throughout the integration domain, and depends on the fault depth and orientation, the mode of deformation, and the traction component considered (see more details in Appendix~\ref{app:elastic_kernels}).

Unless otherwise stated, spatial coordinates entering the elastic operators are normalized by the half-length $L$ of the RW segment. We define
\begin{equation}
\bar{x}=\frac{\hat{x}}{L}, \qquad \bar{\xi}=\frac{\hat{\xi}}{L}, \qquad \bar{h}=\frac{h}{L},
\label{eq:geometric_scaling}
\end{equation}
such that the RW segment lies in the interval $-1\leq\bar{x}\leq1$, with its shallow end at $\bar{x}=-1$ and its deep end at $\bar{x}=+1$. Correspondingly,
\begin{equation}
K_{\hat{\imath}\hat{\jmath}}(\hat{x},\hat{\xi}) = \frac{1}{L} \bar{K}_{\hat{\imath}\hat{\jmath}}(\bar{x},\bar{\xi};\bar{h},\phi),
\label{eq:kernel_scaling}
\end{equation}
and the elastic nonlocal operator becomes
\begin{equation}
\mathcal{L}_{\hat{\imath}\hat{\jmath}}[\delta(\bar x,t)]\equiv-\frac{\mu'}{2\pi}\frac{1}{L}\int_{-1}^{1}\frac{\partial\delta(\bar{\xi},t)}{\partial\bar{\xi}}\bar{K}_{\hat{\imath}\hat{\jmath}}(\bar{x},\bar{\xi};\bar{h},\phi)\,d\bar{\xi}.
\label{eq:dimensionless_elastic_operator}
\end{equation}
This transformation rescales the spatial coordinates and kernels; slip and the resulting elastic traction remain dimensional. Explicit kernel expressions are given in Appendix~\ref{app:elastic_kernels}.

A radiation-damping contribution, $\sigma_{\hat{\imath}\hat{y}}^\text{rad}(\hat x,t)= -\dfrac{\mu^\prime V(\bar x,t)}{2c_s}$, $\hat{\imath}=\hat{x}$ or $\hat{z}$, may be added to the shear traction for mode II or mode III, respectively, to  approximate the local stress reduction associated with seismic-wave radiation \citep{Rice1993}, where $c_s$ is the shear-wave speed. With the adopted positive slip direction, this contribution opposes sliding. We adopt a quasi-static approximation for the stability analyses developed below and therefore omit radiation damping. Radiation damping is however retained in the quasi-dynamic numerical simulations used for validation in Appendix~\ref{app:QD_simulations}.

The effective normal stress is denoted by $\sigma_{\hat y \hat y}^\prime(\bar x,t)=\sigma_{\hat{y}\hat{y}}(\bar x,t)-P_f(\bar{x})$ and is taken positive in compression. Pore pressure $P_f(\bar{x})$ is prescribed, time-independent, and unperturbed by slip. For mode II deformation,
\begin{equation}
\sigma_{\hat y\hat y}^\prime(\bar{x},t)=\sigma_{\hat y\hat y}^{b\,\prime}(\bar{x})+\mathcal{L}_{\hat{y}\hat{y}}[\delta(\bar x,t)],
\label{eq:effective_normal_stress}
\end{equation}
where $\sigma_{\hat y\hat y}^{b\,\prime}(\bar x)$ denotes the prescribed, time-independent background effective normal stress, including the effect of pore-fluid pressure. The total effective normal stress may nevertheless evolve through slip-induced changes in normal traction. For mode III deformation, anti-plane slip does not induce changes in normal traction, so that $\mathcal{L}_{\hat{y}\hat{y}}=0$ and $\sigma_{\hat y\hat y}^{\prime}(\bar x)=\sigma_{\hat y\hat y}^{b\,\prime}(\bar x)$ remains time-independent.\\

The frictional strength of the RW segment is governed by rate-and-state friction \citep{Dieterich1979,Ruina1983}:
\begin{equation}
f(V,\theta)= f_* + a\ln\left(\frac{V(\bar x,t)}{V_*}\right)+b\ln\left(\frac{\theta(\bar x,t)}{\theta_*}\right),
\label{eq:rsf}
\end{equation}
where $V_*$ and $\theta_*$ are reference values of slip rate and state, $f_*$ is the corresponding reference friction coefficient, and $a$ and $b$ are the direct- and state-effect parameters. We choose $\theta_*=D_c/V_*$, where $D_c$ is the characteristic state-evolution distance. At steady state, the frictional response is rate-weakening (RW) for $a/b<1$ and rate-strengthening (RS) for $a/b>1$.

The state variable $\theta$ may evolve according to either the aging law,
\begin{equation}
\frac{\partial\theta(\bar x,t)}{\partial t}=1-\frac{V(\bar x,t)\theta(\bar x,t)}{D_c},
\label{eq:aging_law}
\end{equation}
or the slip law,
\begin{equation}
\frac{\partial\theta(\bar x,t)}{\partial t} =-\frac{V(\bar x,t)\theta(\bar x,t)}{D_c} \ln\left(\frac{V(\bar x,t)\theta(\bar x,t)}{D_c}\right).
\label{eq:slip_law}
\end{equation}
Both laws recover the steady-state relation $\theta_{\rm ss}=D_c/V$ and have the same linearization about steady sliding. Consequently, the linear stability analysis developed in Sections~\ref{sec:linear_stability} is independent of the choice between these two state-evolution laws. The nonlinear evolution, however, depends on the state law; in Section~\ref{sec:non_linear_stability}, we specialize to the aging law to derive the nonlinear stability condition.

We neglect the Linker--Dieterich correction describing the direct response of the state variable to changes in normal stress \citep{LinkerDieterich1992}. Slip-induced changes in effective normal stress are nevertheless retained in the frictional resistance for mode II deformation.
Balancing the shear traction with the frictional resistance gives the elasto-frictional equilibrium condition. For mode II deformation,
\begin{equation}
\sigma_{\hat{x}\hat{y}}^{b}(\bar{x})+\mathcal{L}_{\hat{x}\hat{y}}[\delta(\bar x,t)]=f(V,\theta)\cdot\sigma_{\hat y\hat y}^\prime(\bar{x},t).
\label{eq:elastofrictional_balance}
\end{equation}
For mode III deformation, slip does not induce changes in the normal traction, so the effective normal stress remains equal to its prescribed background value. The corresponding balance is
\begin{equation}
\sigma_{\hat{z}\hat{y}}^b(\bar{x})+\mathcal{L}_{\hat{z}\hat{y}}[\delta(\bar x,t)]=f(V,\theta)\cdot\sigma_{\hat y\hat y}^{b\,\prime}(\bar{x}).
\label{eq:elastofrictional_balance_modeIII}
\end{equation}

For mode II deformation, proximity to the free surface generally couples shear and normal tractions: slip modifies both $\mathcal{L}_{\hat{x}\hat{y}}[\delta]$ and $\mathcal{L}_{\hat{y}\hat{y}}[\delta]$. This coupling vanishes exactly or becomes asymptotically negligible in particular geometric limits. For a fault perpendicular to the free surface, symmetry gives $\mathcal{L}_{\hat{y}\hat{y}}=0$, whereas for a fault parallel to the free surface the slip-induced normal-stress change vanishes to leading order in the shallow-depth limit \citep{Viesca2016a}. Mode III deformation is uncoupled for all geometries, with $\mathcal{L}_{\hat{y}\hat{y}}=0$. Explicit expressions and limiting forms of the elastic kernels are given in Appendices~\ref{app:elastic_kernels} and~\ref{app:verification_kernels}.

The equations above form the basis for both stability analyses developed below.

%%%%%%%%%%%%%%%%%%%%%%%%%%%%%%%%%%%%%%%%%%%%%%%%%%%%%%%%%%%%%%%%%%%%%%%%%%%%%%%%%%%%%%%%%%%%%%%%%%%%%%%%%%%%%%%%%%%%%%%%%%%%%%%%%%
\section{Generalized linear stability analysis}
\label{sec:linear_stability} 

We investigate the conditions for which small perturbations to steady sliding either decay or grow with time. The base state has a time-independent slip rate distribution $V_0(\bar{x})$ and a corresponding state variable $\theta_0(\bar{x})=D_c/V_0(\bar{x})$.
For the surface-breaking (unlocked) configuration, the background slip rate is uniform and equal to the prescribed driving loading rate, $V_0(\bar x)=V_{\rm dr}$. For the buried (locked) configuration, the background slip rate varies spatially between $V_0(-1)=0$ and $V_0(+1)=V_\text{dr}$.

We present the formulation for mode II deformation. The mode III equations follow by replacing the shear operator $\mathcal{L}_{\hat{x}\hat{y}}$ with $\mathcal{L}_{\hat{z}\hat{y}}$ and setting the normal stress operator $\mathcal{L}_{\hat{y}\hat{y}}$ to zero.

Differentiating the elasto-frictional equilibrium equation \eqref{eq:elastofrictional_balance} in time gives
\begin{equation}
\mathcal{L}_{\hat{x}\hat{y}}[V(\bar x,t)]=\frac{\partial f(V,\theta)}{\partial t}\cdot\sigma_{\hat y\hat y}^\prime(\bar x,t)+ f(V,\theta)\cdot\mathcal{L}_{\hat{y}\hat{y}}[V(\bar x,t)].
\label{eq:traction_rate_balance}
\end{equation}
The second term on the right accounts for the change in frictional resistance caused by slip-induced normal stress changes. Using
\begin{equation}
\frac{\partial f(V,\theta)}{\partial t}=\frac{a}{V(\bar x,t)}\frac{\partial V(\bar x,t)}{\partial t}+\frac{b}{\theta(\bar x,t)}\frac{\partial\theta(\bar x,t)}{\partial t},
\end{equation}
we obtain a $3\times 3$ dynamical system of nonlinear equations
\begin{align}
    \frac{\partial V}{\partial t}
    &=
    \frac{V}{a}
    \left[
        \frac{
            \mathcal{L}_{\hat{x}\hat{y}}[V]
            -
            f(V,\theta)\cdot\mathcal{L}_{\hat{y}\hat{y}}[V]
        }{\sigma_{\hat y\hat y}^{b\,\prime}+\mathcal{L}_{\hat y \hat y}[\delta]}
        -
        \frac{b}{\theta}
        \frac{\partial\theta}{\partial t}
    \right],
    \label{eq:dynamic_V}
    \\
    \frac{\partial\theta}{\partial t}&=1-\frac{V\theta}{D_c}, \quad \text{or} \quad \frac{\partial\theta}{\partial t}=-\frac{V\theta}{D_c}\ln\left(\frac{V \theta}{D_c}\right),
    \label{eq:dynamic_theta}
    \\
    \frac{\partial\delta}{\partial t}&=V,
    \label{eq:dynamic_delta}
\end{align}
where the spatial and temporal dependency of the variables is omitted for compactness. Additionally, although this analysis can be easily extended to a spatially varying $\sigma^{b\,\prime}_{\hat y\hat y}$, from this point onward we assume the background effective normal stress to be uniform and treat the quantity as a constant.

For the time-independent background loading and material and frictional properties considered here, Eqs.~\eqref{eq:dynamic_V}--\eqref{eq:dynamic_delta} form an autonomous nonlinear dynamical system: time enters only through the evolving fields $V$, $\theta$, and $\delta$, and does not appear explicitly in the governing equations.

We now consider a steady-sliding solution of this system. By steady sliding, we mean that the slip rate and state remain constant in time, i.e. $\partial V_0(\bar x)/\partial t =0,\partial\theta_0(\bar x)/\partial t=0$, while slip continues to accumulate at the steady rate, $\delta_0(\bar x,t)=V_0(\bar x) \cdot t$. Thus, the steady-sliding solution is not time independent in $\delta$, even though $V_0$ and $\theta_0$ are stationary.

The friction coefficient evaluated along this base solution is $f_0(\bar{x})=f\bigl(V_0(\bar{x}),\theta_0(\bar{x})\bigr)$.
With spatially uniform $f_*$, $a$, and $b$,
\begin{equation}
f_0(\bar{x}) = f_*+(a-b)\ln\left(\frac{V_0(\bar{x})}{V_*}\right).
\label{eq:base_friction_reference}
\end{equation}
We retain $f_0(\bar x)$ in the derivation to account for a potentially nonuniform base slip rate. When $V_0(\bar x)=V_*$, the base-state friction coefficient reduces to $f_0(\bar x)=f_*$. In particular, choosing $V_*=V_{\rm dr}$ gives $f_0=f_*$ throughout the unlocked configuration, for which $V_0(\bar x)=V_{\rm dr}$.

Substitution of the steady-sliding solution into Eq.~\eqref{eq:dynamic_V} gives
\begin{equation}
\mathcal{L}_{\hat{x}\hat{y}}[V_0(\bar x)] = f_0(\bar x)\, \mathcal{L}_{\hat{y}\hat{y}}[V_0(\bar x)].
\label{eq:base_state_condition}
\end{equation}
For the unlocked configuration, the uniform slip rate $V_0(\bar x)=V_{\rm dr}$ satisfies this condition because its spatial gradient vanishes. For the locked configuration, the base-state profile $V_0(\bar x)$ is instead determined from Eq.~\eqref{eq:base_state_condition} together with the prescribed endpoint conditions $V_0(-1)=0$ and $V_0(+1)=V_{\rm dr}$.

We introduce the dimensionless perturbation variables
\begin{equation}
\begin{aligned}
    \bar{V}
    &=
    \frac{V-V_0}{V_{\rm dr}},
    &\qquad
    \bar{\theta}
    &=
    \frac{\theta-\theta_0}{D_c/V_{\rm dr}},
    \\[4pt]
    \bar{\delta}
    &=
    \frac{\delta-V_0t}{D_c},
    &\qquad
    \bar{t}
    &=
    \frac{t}{D_c/V_{\rm dr}}.
\end{aligned}
\label{eq:perturbation_scaling}
\end{equation}
Thus, $\bar{V}$, $\bar{\theta}$, and $\bar{\delta}$ vanish at the steady-sliding base state.
We further define
\begin{equation}
\bar{V}_0(\bar{x})=\frac{V_0(\bar{x})}{V_{\rm dr}}, \qquad \beta=\frac{b}{a}.
\end{equation}
Choosing the arbitrary reference velocity as $V_*=V_{\rm dr}$, the base-state friction coefficient can be written as
\begin{equation}
f_0(\bar{x})=f_*+(a-b)\ln \left(\bar{V}_0(\bar{x})\right).
\label{eq:base_friction_dimensionless}
\end{equation}
For the unlocked configuration, $\bar V_0(\bar x)=1$ throughout the RW segment and therefore $f_0(\bar x)=f_*$. For the locked configuration, $\bar V_0(\bar x)$ varies spatially from the prescribed boundary value $\bar V_0(-1)=0$ to $\bar V_0(+1)=1$. The steady-state constitutive relations above are understood in the interior of the RW segment, $-1<\bar x<1$, while the endpoint slip rates are imposed as boundary conditions.

Under the uniform background effective normal stress and frictional properties assumed above, we use the elasto-frictional length $L_b=\dfrac{\mu' D_c}{b\sigma_{\hat y\hat y}^{b\,\prime}}$ to nondimensionalize the elastic response. For a generic dimensionless function $g(\bar x)$, we define
\begin{equation}
\bar{\mathcal{L}}_{\hat{\imath}\hat{\jmath}}[g(\bar x)]
\equiv
\frac{\mathcal{L}_{\hat{\imath}\hat{\jmath}}[D_cg(\bar x)]}
{b\sigma_{\hat y\hat y}^{b\,\prime}}
=
-\frac{1}{2\pi}\frac{1}{L/L_b}
\int_{-1}^{1}
\frac{\partial g(\bar{\xi})}{\partial\bar{\xi}}
\bar{K}_{\hat{\imath}\hat{\jmath}}
(\bar{x},\bar{\xi};\bar{h},\phi)\,d\bar{\xi}.
\label{eq:dimensionless_operator_stability}
\end{equation}

In terms of the perturbation variables introduced above, the friction coefficient becomes
\begin{equation}
f(\bar V,\bar\theta) = f_0 + a\ln\left(1+\bar V/\bar V_0\right) + b\ln\left(1+\bar V_0\bar\theta\right).
\label{eq:dimensionless_friction}
\end{equation}
We further define $G_0(\bar{x}) \equiv \bar{\mathcal{L}}_{\hat{y}\hat{y}}[\bar{V}_0]$,
which measures the dimensionless normal-stress rate generated by the base sliding profile. Since the base slip accumulates as $\delta_0=V_0t$, the effective normal stress can be written as
\begin{equation}
\frac{\sigma_{\hat y\hat y}'(\bar x,t)} {\sigma_{\hat y\hat y}^{b\,\prime}} = 1 + bG_0(\bar x)\bar t + b\bar{\mathcal{L}}_{\hat{y}\hat{y}}[\bar{\delta}].
\label{eq:dimensionless_normal_stress}
\end{equation}
The second term represents the normal-stress change accumulated by the base sliding motion, whereas the third is the additional change associated with the slip perturbation.

Substituting these expressions into the governing equations using, for instance, the aging law for state evolution and the base-state condition \eqref{eq:base_state_condition}, we obtain
\begin{align}
    \frac{\partial\bar{V}}{\partial\bar{t}} &=\beta(\bar{V}+\bar{V}_0) \Bigg[\frac{\bar{\mathcal{L}}_{\hat{x}\hat{y}}[\bar{V}] - f(\bar V,\bar\theta)\, \bar{\mathcal{L}}_{\hat{y}\hat{y}}[\bar{V}] - \left(f(\bar V,\bar\theta)-f_0\right)G_0}{1+bG_0\bar{t} + b\bar{\mathcal{L}}_{\hat{y}\hat{y}}[\bar{\delta}]}- \frac{1}{\bar{\theta}+1/\bar{V}_0}
        \frac{\partial\bar{\theta}}{\partial\bar{t}} \Bigg],
    \label{eq:dimensionless_V}
    \\
    \frac{\partial\bar{\theta}}{\partial\bar{t}} &= -\bar{V}\bar{\theta} - \bar{V}_0\bar{\theta} - \frac{\bar{V}}{\bar{V}_0},
    \label{eq:dimensionless_theta}
    \\
    \frac{\partial\bar{\delta}}{\partial\bar{t}} &= \bar{V}.
    \label{eq:dimensionless_delta}
\end{align}

The steady-sliding solution corresponds to $(\bar V,\bar\theta,\bar\delta)=(0,0,0)$ in these perturbation variables. An important distinction arises depending on $G_0$. If $G_0(\bar x)=0$, the transformed system remains autonomous and the origin is a fixed point. If $G_0(\bar x)\neq0$, however, the base sliding motion continuously changes the normal stress through the accumulated slip $\delta_0=V_0t$. This produces the explicit term $bG_0\bar t$ in Eq.~\eqref{eq:dimensionless_V}, so that the equations governing perturbations become non-autonomous even though the original nonlinear system is autonomous.

%%%
We introduce infinitesimal perturbations $(\widetilde{V},\widetilde{\theta},\widetilde{\delta})$ about the steady-sliding state $(\bar{V},\bar{\theta},\bar{\delta})=(0,0,0)$. Linearizing Eqs.~\eqref{eq:dimensionless_V}--\eqref{eq:dimensionless_delta} gives
\begin{equation}
\frac{\partial}{\partial\bar{t}}
\begin{bmatrix}
\widetilde{V}\\
\widetilde{\theta}\\
\widetilde{\delta}
\end{bmatrix}
=
\begin{bmatrix}
\mathcal{A}_{11}(\bar{t}) & \mathcal{A}_{12}(\bar{t}) & 0\\
-\bar{V}_0^{-1}\mathcal{I}
& -\bar{V}_0\mathcal{I} & 0\\
\mathcal{I} & 0 & 0
\end{bmatrix}
\begin{bmatrix}
\widetilde{V}\\
\widetilde{\theta}\\
\widetilde{\delta}
\end{bmatrix},
\label{eq:time_dependent_linear_system}
\end{equation}
where $\mathcal{I}$ is the identity operator,
\begin{equation}
\mathcal{A}_{11}(\bar{t})=\beta\bar{V}_0\left[\mathcal{I}+\frac{\bar{\mathcal{L}}_{\hat{x}\hat{y}}-f_0\bar{\mathcal{L}}_{\hat{y}\hat{y}}-\dfrac{aG_0}{\bar{V}_0}\mathcal{I}}{1+bG_0\bar{t}}\right],
\label{eq:A11_time}
\end{equation}
and
\begin{equation}
\mathcal{A}_{12}(\bar{t})=\beta\bar{V}_0^2\left[\bar{V}_0-\frac{bG_0}{1+bG_0\bar{t}}\right]\mathcal{I}.
\label{eq:A12_time}
\end{equation}

Since when $G_0(\bar x)\neq0$ the linearized system is non-autonomous, we characterize its instantaneous stability at the reference time $\bar t=0$ using a \textit{frozen-time approximation}, in which the time-dependent coefficients are replaced by their values at that instant. This approximation is valid provided that the base normal stress changes negligibly over the characteristic timescale of the perturbation.
%For the oscillatory instability considered here, taking this timescale to be the period of the critical mode, $2\pi/\omega_c$, gives
%\begin{equation}
%\frac{2\pi b}{\omega_c}\,\|G_0\|_\infty \ll 1,
%\label{eq:frozen_time_condition}
%\end{equation}
%where $\|G_0\|_\infty$ denotes the maximum absolute value of $G_0$ over the RW segment.

Proceeding with this frozen-time approximation, at the reference time $\bar{t}=0$, $\mathcal{A}_{11}(\bar{t})$ and $\mathcal{A}_{12}(\bar{t})$ reduce to respectively
\begin{equation}
\mathcal{A}_{11} = \beta\bar{V}_0 \left[ \mathcal{I} + \bar{\mathcal{L}}_{\hat{x}\hat{y}} - f_0\bar{\mathcal{L}}_{\hat{y}\hat{y}} - \frac{aG_0}{\bar{V}_0}\mathcal{I} \right],
\label{eq:A11}
\end{equation}
and
\begin{equation}
\mathcal{A}_{12} = \beta\bar{V}_0^2 \left( \bar{V}_0-bG_0 \right)\mathcal{I}.
\label{eq:A12}
\end{equation}

For the frozen-time system, we assume that the perturbations can be separated into spatial and temporal parts,
\begin{equation}
\begin{bmatrix}
\widetilde{V}(\bar{x},\bar{t})\\
\widetilde{\theta}(\bar{x},\bar{t})\\
\widetilde{\delta}(\bar{x},\bar{t})
\end{bmatrix}
=
e^{\lambda\bar{t}}
\begin{bmatrix}
\widetilde{V}(\bar{x})\\
\widetilde{\theta}(\bar{x})\\
\widetilde{\delta}(\bar{x})
\end{bmatrix}.
\label{eq:normal_mode_ansatz}
\end{equation}
The spatial eigenfunctions describe the perturbation profiles; in particular, $\widetilde{V}(\bar{x})$ is the slip rate perturbation eigenfunction. The real part of $\lambda$ determines exponential growth or decay of the perturbations with time, while its imaginary part determines the dimensionless angular frequency.

Substitution of Eq.~\eqref{eq:normal_mode_ansatz} into the frozen-time system gives the linear eigenvalue problem
\begin{equation}
\begin{bmatrix}
\mathcal{A}_{11} & \mathcal{A}_{12} & 0\\
-\bar{V}_0^{-1}\mathcal{I}
& -\bar{V}_0\mathcal{I} & 0\\
\mathcal{I} & 0 & 0
\end{bmatrix}
\begin{bmatrix}
\widetilde{V}\\
\widetilde{\theta}\\
\widetilde{\delta}
\end{bmatrix}
=
\lambda
\begin{bmatrix}
\widetilde{V}\\
\widetilde{\theta}\\
\widetilde{\delta}
\end{bmatrix}.
\label{eq:full_linear_eigenproblem}
\end{equation}

The accumulated-slip perturbation $\widetilde{\delta}$ does not enter the first two equations and therefore does not affect the evolution of $\widetilde V$ and $\widetilde\theta$. Its only contribution is a zero eigenvalue associated with an arbitrary perturbation in accumulated slip. For any nonzero eigenvalue, the third row simply gives $\widetilde{\delta}=\widetilde V/\lambda$. Thus, the nonzero eigenvalues that determine the linear stability are obtained entirely from the reduced eigenvalue problem
\begin{equation}
\begin{bmatrix}
\mathcal{A}_{11} & \mathcal{A}_{12}\\
-\bar{V}_0^{-1}\mathcal{I}
& -\bar{V}_0\mathcal{I}
\end{bmatrix}
\begin{bmatrix}
\widetilde{V}\\
\widetilde{\theta}
\end{bmatrix}
=
\lambda
\begin{bmatrix}
\widetilde{V}\\
\widetilde{\theta}
\end{bmatrix}.
\label{eq:reduced_linear_eigenproblem}
\end{equation}

The stability threshold is identified when the leading complex-conjugate eigenvalue pair crosses the imaginary axis, $\lambda_c=\pm i\omega_c$, where $\omega_c=|\operatorname{Im}(\lambda_c)|>0$ is the dimensionless angular frequency of the critical mode. When $G_0(\bar x)=0$, this criterion gives the linear stability threshold of the steady-sliding state. When $G_0(\bar x)\neq0$, the same criterion gives the instantaneous stability threshold of the system frozen at $\bar t=0$, while the subsequent perturbation evolution is governed by the full time-dependent linear system in Eq.~\eqref{eq:time_dependent_linear_system}.

We note that when slip does not induce normal stress changes, $\bar{\mathcal{L}}_{\hat{y}\hat{y}}=0$, and hence $G_0(\bar x)=0$. The eigenvalue problem \eqref{eq:reduced_linear_eigenproblem} then reduces to
\begin{equation}
\begin{bmatrix}
\beta\bar{V}_0
\left(
\mathcal{I}
+
\bar{\mathcal{L}}_{\hat{x}\hat{y}}
\right)
&
\beta\bar{V}_0^3\mathcal{I}
\\
-\bar{V}_0^{-1}\mathcal{I}
&
-\bar{V}_0\mathcal{I}
\end{bmatrix}
\begin{bmatrix}
\widetilde{V}\\
\widetilde{\theta}
\end{bmatrix}
=
\lambda
\begin{bmatrix}
\widetilde{V}\\
\widetilde{\theta}
\end{bmatrix},
\label{eq:decoupled_eigenproblem}
\end{equation}
recovering the form obtained by \citet{ViescaGaragash2026}. This reduction applies exactly to mode II faults perpendicular to the free surface and to mode III deformation, with $\bar{\mathcal{L}}_{\hat{x}\hat{y}}$ replaced by $\bar{\mathcal{L}}_{\hat{z}\hat{y}}$ in the latter case. It is also recovered in the deep limit, $\bar h\to\infty$, for mode II faults of any orientation, because the free-surface contribution vanishes and slip-induced normal-stress changes disappear. For mode II faults parallel to the free surface, the same reduction is recovered to leading order in the shallow-depth limit \citep{Viesca2016a}.

We now briefly describe the boundary conditions and numerical procedure used to solve the general eigenvalue problem; more details can be found in Appendix~\ref{app:numerical_scheme}. For both fault configurations, the prescribed endpoint slip rates require the perturbation to vanish at the two ends of the RW segment, $\widetilde{V}(-1)=\widetilde{V}(+1)=0$.
We discretize the elastic operators using Gauss--Chebyshev quadrature of the first kind. This choice naturally incorporates the square-root endpoint behavior associated with the pinned RW segment \citep{ViescaGaragash2018}.

For each prescribed geometry and set of frictional parameters, we vary $L/L_b$ and use a bisection algorithm to locate the first oscillatory stability threshold to a tolerance of $10^{-8}$. At the threshold, the leading complex-conjugate eigenvalue pair satisfies $\operatorname{Re}(\lambda_c)=0$, $\omega_c=|\operatorname{Im}(\lambda_c)|>0$.
The discretization yields a finite spectrum of the continuous fault problem, which contains an infinite sequence of spatial modes. As the bifurcation parameter, such as $L/L_b$ or $a/b$, is increased, successive complex-conjugate eigenvalue pairs may cross the imaginary axis, introducing additional unstable oscillatory modes \citep{CiardoViesca2025,Viesca2016b,ViescaGaragash2026}.

%%%%%%%%%%%%%%%%%%%%%%%%%%%%%%%%%%%%%%%%%%%%%%%%%%%%%%%%%%%%%%%%%%%%%%%%%%%%%%%%%%%%%%%%%%%%%%%%%%%%%%%%%%%%%%%%%%%%%%%%%%%%%%%%%%%%%%%%%%%%%%%%%%%%%%%%%%%%%%%%%%%%%%%%%%%%%%%
\section{Surface-breaking fault -- unlocked scenario}
\label{sec:unlocked}

We first apply the generalized stability analysis described above to the surface-breaking, or unlocked, configuration. In this scenario, the uniform base slip rate gives $\bar V_0(\bar x)=1$, $f_0(\bar x)=f_*$, and $G_0(\bar x)=0$. The linearized operator is therefore time independent, and its eigenvalues characterize the stability without invoking the frozen-time approximation. Substitution into Eq.~\eqref{eq:reduced_linear_eigenproblem} gives
\begin{equation}
\begin{bmatrix}
\beta \left( \mathcal{I} + \bar{\mathcal{L}}_{\hat{x}\hat{y}} - f_*\bar{\mathcal{L}}_{\hat{y}\hat{y}} \right)
&
\beta\mathcal{I}
\\
-\mathcal{I}
&
-\mathcal{I}
\end{bmatrix}
\begin{bmatrix}
\widetilde{V}\\
\widetilde{\theta}
\end{bmatrix}
=
\lambda
\begin{bmatrix}
\widetilde{V}\\
\widetilde{\theta}
\end{bmatrix}.
\label{eq:unlocked_eigenproblem}
\end{equation}

The second row gives $\widetilde{\theta}=-\widetilde{V}/(1+\lambda)$. Eliminating $\widetilde{\theta}$ from the first row yields
\begin{equation}
\left(\bar{\mathcal{L}}_{\hat{x}\hat{y}}
-f_*\bar{\mathcal{L}}_{\hat{y}\hat{y}}\right)
[\widetilde{V}(\bar x)]
=
-\frac{\lambda(\beta-1-\lambda)}
{\beta(1+\lambda)}
\widetilde{V}(\bar x).
\label{eq:unlocked_reduced_V}
\end{equation}

Both elastic operators scale with the common factor $L_b/L$ (see Eq.~\eqref{eq:dimensionless_operator_stability}). We therefore remove this factor and define the dimensionless effective stiffness operator
\begin{equation}
\mathcal{K}_f[g(\bar x)] \equiv -\frac{L}{L_b} \left( \bar{\mathcal{L}}_{\hat{x}\hat{y}}
-f_*\bar{\mathcal{L}}_{\hat{y}\hat{y}} \right)[g(\bar x)].
\label{eq:elastic_stiffness_operator}
\end{equation}
For fixed fault orientation, deformation mode, and $f_*$, $\mathcal{K}_f$ depends on the geometry through $\bar h=h/L$, but is independent of $L/L_b$. For mode III deformation, the normal-stress contribution vanishes and $\bar{\mathcal{L}}_{\hat{x}\hat{y}}$ is replaced by $\bar{\mathcal{L}}_{\hat{z}\hat{y}}$.

We then consider the elastic eigenvalue problem, similar to what was done by \cite{CiardoViesca2025}:
\begin{equation}
\mathcal{K}_f[\widetilde{V}_i(\bar x)] = \kappa_i\widetilde{V}_i(\bar x),
\label{eq:elastic_eigenstiffness}
\end{equation}
where $\kappa_i$ is a dimensionless eigenstiffness of the $i$-th spatial mode. Equivalently, if $k_i$ denotes the corresponding dimensional stiffness,
\begin{equation}
\kappa_i=\frac{k_i}{k_*},
\qquad
k_*=\frac{\mu'}{L},
\end{equation}
where $k_*$ is a characteristic stiffness.

For mode III, the stiffness operator is self-adjoint and positive definite, so its eigenstiffnesses are real and positive and its eigenfunctions are orthogonal. For mode II, the shear--normal coupling makes a general proof of self-adjointness less straightforward; nevertheless, the eigenstiffnesses are found to be real and positive for all configurations considered here (see Appendix~\ref{app:proof_eigenstiffness}). The spectrum of eigenvalues may therefore be ordered as $0<\kappa_1<\kappa_2<\cdots$.
At a prescribed $\bar h$, the spectrum $\{\kappa_i\}$ is determined entirely by the elastic geometry and can be computed independently of the elasto-frictional ratio $L/L_b$.

Combining Eq.~\eqref{eq:unlocked_reduced_V} with Eq.~\eqref{eq:elastic_eigenstiffness}, and taking into account Eq.~\eqref{eq:elastic_stiffness_operator}, gives
\begin{equation}
\kappa_i = \frac{\lambda_i(\beta-1-\lambda_i)}{\beta(1+\lambda_i)} \frac{L}{L_b},
\label{eq:eigenvalue_stiffness_relation}
\end{equation}
which can be rearranged as
\begin{equation}
\lambda_i^2-\left(\beta-1-\frac{\beta\kappa_i}{L/L_b}\right)\lambda_i+\frac{\beta\kappa_i}{L/L_b}=0,
\label{eq:unlocked_temporal_quadratic}
\end{equation}
The roots of this second-order non-linear equation are:
\begin{equation}
\lambda_{i,\pm} = \frac{1}{2}\left(\beta-1-\frac{\beta\kappa_i}{L/L_b}\right) \pm \frac{1}{2} \sqrt{\left(\beta-1-\frac{\beta\kappa_i}{L/L_b}\right)^2-\frac{4\beta\kappa_i}{L/L_b}}.
\label{eq:unlocked_temporal_roots}
\end{equation}

\begin{figure}[t!]
    \centering
    \includegraphics[width=0.99\linewidth]{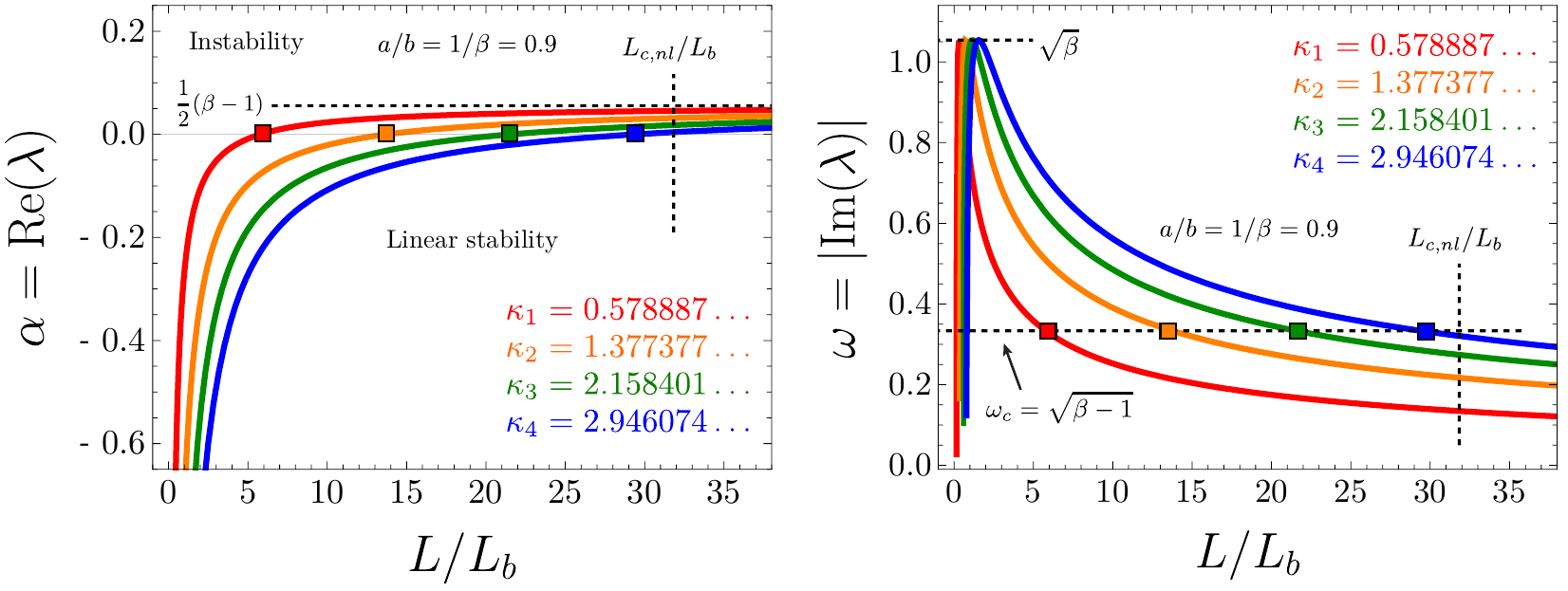}
    \caption{The real and imaginary parts of the complex eigenvalue as a function of $L/L_b$ with fixed $a/b=1/\beta=0.9$. What is plotted is for the unbounded medium with eigenvalues given by \citet{UenishiRice2003}. For this value of $a/b=0.9$, four modes become unstable before $L$ reaches the nonlinear critical length $L_{c,\mathrm{nl}}/L_b =(\pi(1-a/b)^2)^{-1}$ \citep{Viesca2016b}. The bifurcations (squares) are evenly spaced out, which follows from $\kappa_i$. For some $L$ between $L_c$ and $L_{c,\mathrm{nl}}$, the nonlinearities in the system begin to be non-negligible and the linear analysis breaks down. These plots are qualitatively the same for all fault configurations, independent of $\bar{h}$, orientation, deformation mode and $f_*$. Changing these parameters would simply modify the eigenstiffness spectrum $\kappa_i$.}
    \label{fig:AlphaOmega}
\end{figure}

We note that the eigenvalues form a complex-conjugate pair $\lambda_{i,\pm}=\alpha_i\pm i\omega_i$ when the discriminant in Eq.~\eqref{eq:unlocked_temporal_roots} is negative, namely
\begin{equation}
(\sqrt{\beta}-1)^2 < \frac{\beta\kappa_i}{L/L_b} < (\sqrt{\beta}+1)^2,
\label{eq:unlocked_complex_condition}
\end{equation}
or equivalently when
\begin{equation}
\frac{\kappa_i} {1+1/\beta+2/\sqrt{\beta}} < \frac{L}{L_b} < \frac{\kappa_i}
{1+1/\beta-2/\sqrt{\beta}}.
\label{eq:LLb_imaginary}
\end{equation}
Therefore, when $L/L_b$ lies within the interval above, the perturbation associated with the $i$-th spatial mode oscillates with dimensionless angular frequency $\omega_i$ while its amplitude either decays or grows exponentially, depending on the sign of $\alpha_i=\operatorname{Re}(\lambda_i)$. The general linear perturbation is a superposition of these modes, each with its own spatial profile, amplitude, and frequency. When several modes (even and odd) become linearly unstable, their superposition may produce more complex oscillatory behavior. For $\alpha_i<0$, the $i$-th mode is transient and decays on the characteristic timescale $1/|\alpha_i|$.
Comparing Eq. (\ref{eq:unlocked_temporal_roots}) with $\lambda_{i,\pm}=\alpha_i\pm i\omega_i$, it follows that
\begin{gather}
    \text{Re}(\lambda_i)\equiv\alpha_i=\frac{1}{2}\left(\beta-1-\frac{\beta\kappa_i}{L/L_b}\right)
    \label{eq:alpha_LLb}
    \\
    |\text{Im}(\lambda_i)|\equiv\omega_i=\sqrt{\beta-\frac{1}{4}\left(\beta+1-\frac{\beta\kappa_i}{L/L_b}\right)^2}
    \label{eq:omega_LLb}
\end{gather}

Before proceeding further with the linear stability analysis for the surface-breaking fault, we briefly pause to illustrate the implications of these analytical results. To do so, we consider the unbounded-medium limit, for which the elastic eigenstiffness spectrum is well established from the semi-analytical solution of \citet{UenishiRice2003}. Fig.~\ref{fig:AlphaOmega} shows the resulting evolution of the real and imaginary parts of the temporal eigenvalues with $L/L_b$ for $a/b=1/\beta=0.9$.

For sufficiently small $L/L_b$, each spatial mode is associated with two real and negative eigenvalues. From Eq.~\eqref{eq:unlocked_temporal_roots}, $\lim_{L/L_b\rightarrow0^+}\lambda_{i,+}=-1$, and $\lim_{L/L_b\rightarrow0^+}\lambda_{i,-}=-\infty$. As $L/L_b$ increases, the two real eigenvalues approach one another and merge at the lower bound in Eq.~\eqref{eq:LLb_imaginary}. Beyond this point, they form a complex-conjugate pair, $\lambda_{i,\pm}=\alpha_i\pm i\omega_i$. The perturbation therefore becomes oscillatory: $\omega_i$ determines its angular frequency, while $\alpha_i$ determines whether its amplitude decays or grows.

With further increase in $L/L_b$, $\alpha_i$ increases and eventually crosses zero. This marks a Hopf bifurcation and the loss of linear stability of the corresponding spatial mode. The sequence is repeated for each mode, but at progressively larger values of $L/L_b$. In the unbounded-medium example of Fig.~\ref{fig:AlphaOmega}, these bifurcations, the first four of which are denoted by colored squares, are equally spaced in $L/L_b$. This is consistent with the uniform spacing of the Uenishi--Rice eigenstiffness spectrum (see their Fig.~B1), since the critical value of $L/L_b$ for each mode is proportional to $\kappa_i$, as shown below. 

For completeness, the large $L/L_b$ limits of the two real branches are $\lim_{L/L_b\rightarrow\infty}\lambda_{i,+}=\beta-1$, $\lim_{L/L_b\rightarrow\infty}\lambda_{i,-}=0$.
Between the two real-eigenvalue regimes, however, the complex pair has a real part dictated by \eqref{eq:alpha_LLb},
so that for sufficiently large $L/L_b$ within the complex-eigenvalue regime, $\alpha_i$ approaches $(\beta-1)/2$ (see Fig.~\ref{fig:AlphaOmega}-left panel).

\begin{figure}[t!]
    \centering
    \includegraphics[width=0.99\linewidth]{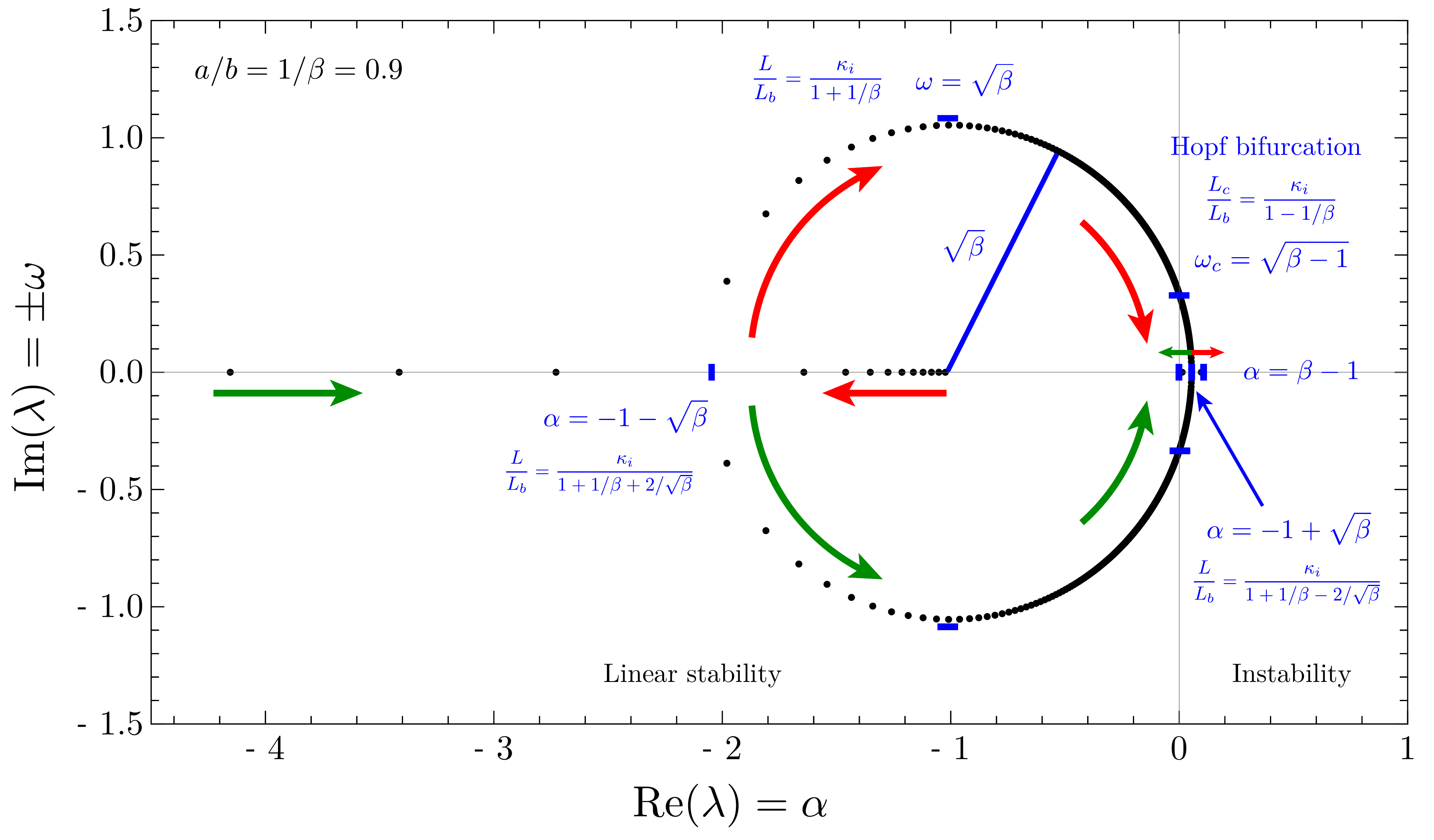}
    \caption{Trajectory of eigenvalues (black dots) in the complex plane parametrized by $L/L_b$ with fixed $a/b=1/\beta$. This is valid for all $\bar{h}$, orientations, deformation modes, and $f_*$. Red and green arrows denote different paths the eigenvalues follow.}
    \label{fig:ComplexTrajectory}
\end{figure}

For the representative case $a/b=0.9$ shown in Fig.~\ref{fig:AlphaOmega}, the upper boundary of the interval \eqref{eq:LLb_imaginary} occurs at a value of $L/L_b$ well beyond the regime in which the linearized dynamics remain physically relevant. The system therefore feels the nonlinear elasto-frictional coupling and transition to the nonlinear instability regime (see \citep{Viesca2016b}) before the complex-conjugate eigenvalues can return to the real axis. Fig.~\ref{fig:AlphaOmega} accordingly emphasizes this sequence of oscillatory instabilities that develops as progressively higher spatial modes become unstable. Although the unbounded-medium spectrum is used here for illustration, the same analytical evolution applies to the unlocked fault at finite depth; the free surface modifies the eigenstiffnesses $\{\kappa_i\}$ and hence shifts the corresponding transitions along the $L/L_b$ axis.

The same eigenvalue evolution can be viewed more compactly in the complex plane; see Fig.~\ref{fig:ComplexTrajectory}. Substituting $\lambda_{i,\pm}=\alpha_i\pm i\omega_i$ into Eq.~\eqref{eq:eigenvalue_stiffness_relation}, and recalling that the eigenstiffness $\kappa_i$ is real, requires the imaginary part of the right-hand side to vanish. This gives
\begin{equation}
\frac{1}{\beta}\frac{\omega_i\left[\beta-(1+\alpha_i)^2-\omega_i^2\right]}{(1+\alpha_i)^2+\omega_i^2} \frac{L}{L_b}=0.
\label{eq:kappa_imaginary_part}
\end{equation}
For a complex eigenvalue pair, $\omega_i>0$, and therefore the above equation is satisfied if and only if
\begin{equation}
(1+\alpha_i)^2+\omega_i^2=\beta.
\label{eq:circle}
\end{equation}
Thus, while the eigenvalues are complex, they lie on a circle in the complex plane centered at $(-1,0)$ with radius $\sqrt{\beta}$; see Fig.~\ref{fig:ComplexTrajectory}. Starting from the small $L/L_b$ limit, the two real eigenvalues approach one another along the real axis and merge at the lower bound of Eq.~\eqref{eq:LLb_imaginary}. They then leave the real axis as a complex-conjugate pair and follow the circular trajectory defined by Eq.~\eqref{eq:circle}. As $L/L_b$ increases further, the pair crosses the imaginary axis, marking the Hopf bifurcation identified in Fig.~\ref{fig:AlphaOmega}. Theoretically, the eigenvalues continue along the circle until the upper bound of Eq.~\eqref{eq:LLb_imaginary}, where they return to the real axis and subsequently approach the large $L/L_b$ asymptotic values given above.

An important consequence of Eq.~\eqref{eq:circle} is that the shape of the eigenvalue trajectory depends only on $\beta=b/a$. Fault depth, orientation, deformation mode, and $f_*$ enter through the eigenstiffness $\kappa_i$ and therefore determine how this universal trajectory is parameterized by $L/L_b$, but not its shape. 
Furthermore, $\alpha_i$ and $\omega_i$ are defined with respect to the dimensionless time $\bar t=V_{\rm dr}t/D_c$. The dimensional angular frequency and oscillation period of the $i$-th mode are therefore
\begin{equation}
\Omega_i=\frac{V_{\rm dr}}{D_c}\omega_i,
\qquad
T_i=\frac{2\pi}{\Omega_i}
=\frac{2\pi D_c}{V_{\rm dr}\omega_i}.
\label{eq:unlocked_mode_period}
\end{equation}

Returning now to the linear stability analysis, the stability boundary of the $i$-th mode is reached when the real part of the complex-conjugate eigenvalue pair crosses zero, i.e., $\alpha_i=\operatorname{Re}(\lambda_i)=0$ (Hopf bifurcation). We denote the corresponding fault half-length by $L=L_{c,i}$. Using Eq.~\eqref{eq:alpha_LLb}, the condition $\alpha_i=0$ gives
\begin{equation}
\frac{\beta\kappa_i}{L_{c,i}/L_b}=\beta-1.
\label{eq:marginal_condition}
\end{equation}
Substituting this result into Eq.~\eqref{eq:omega_LLb} gives the angular frequency at marginal stability
\begin{equation}
\omega_{c,i}=\sqrt{\beta-1},
\label{eq:unlocked_critical_frequency}
\end{equation}
which requires $\beta>1$, or equivalently $a/b<1$. Remarkably, the critical angular frequency is independent of the spatial mode $i$, and therefore we denote it simply by $\omega_c=\sqrt{\beta-1}$.

Equation~\eqref{eq:marginal_condition} can be rearranged to give the critical half-length associated with the $i$th spatial mode,
\begin{equation}
\frac{L_{c,i}}{L_b} = \frac{\kappa_i}{1-1/\beta} = \frac{\kappa_i}{1-a/b},
\label{eq:critical_length_mode_i}
\end{equation}
or equivalently
\begin{equation}
\kappa_i = \left(1-\frac{a}{b}\right)
\frac{L_{c,i}}{L_b}.
\label{eq:critical_stiffness_relation}
\end{equation}

\begin{figure}[t!]
    \centering
    \includegraphics[width=0.56\linewidth]{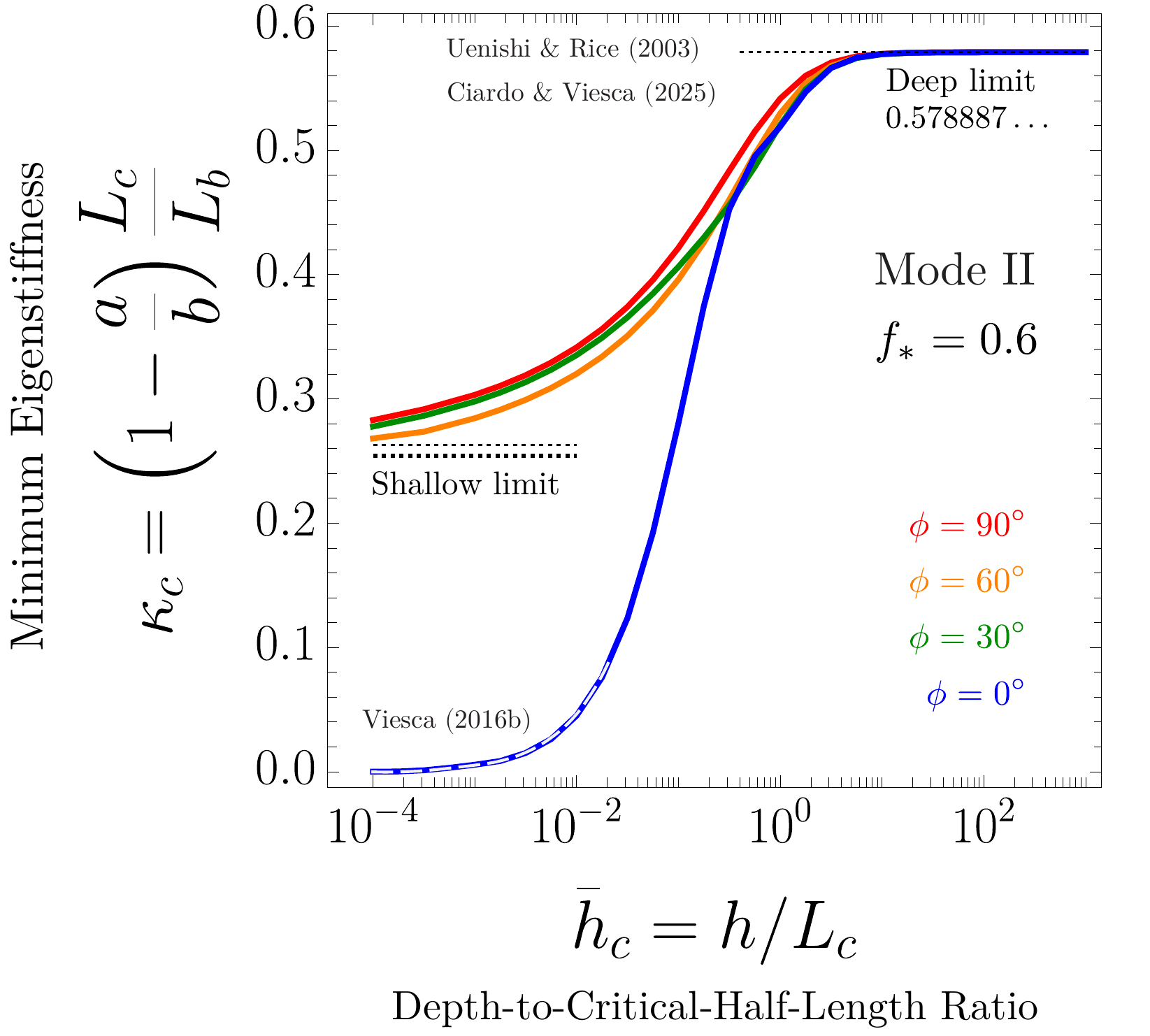}
    \includegraphics[width=0.42\linewidth]{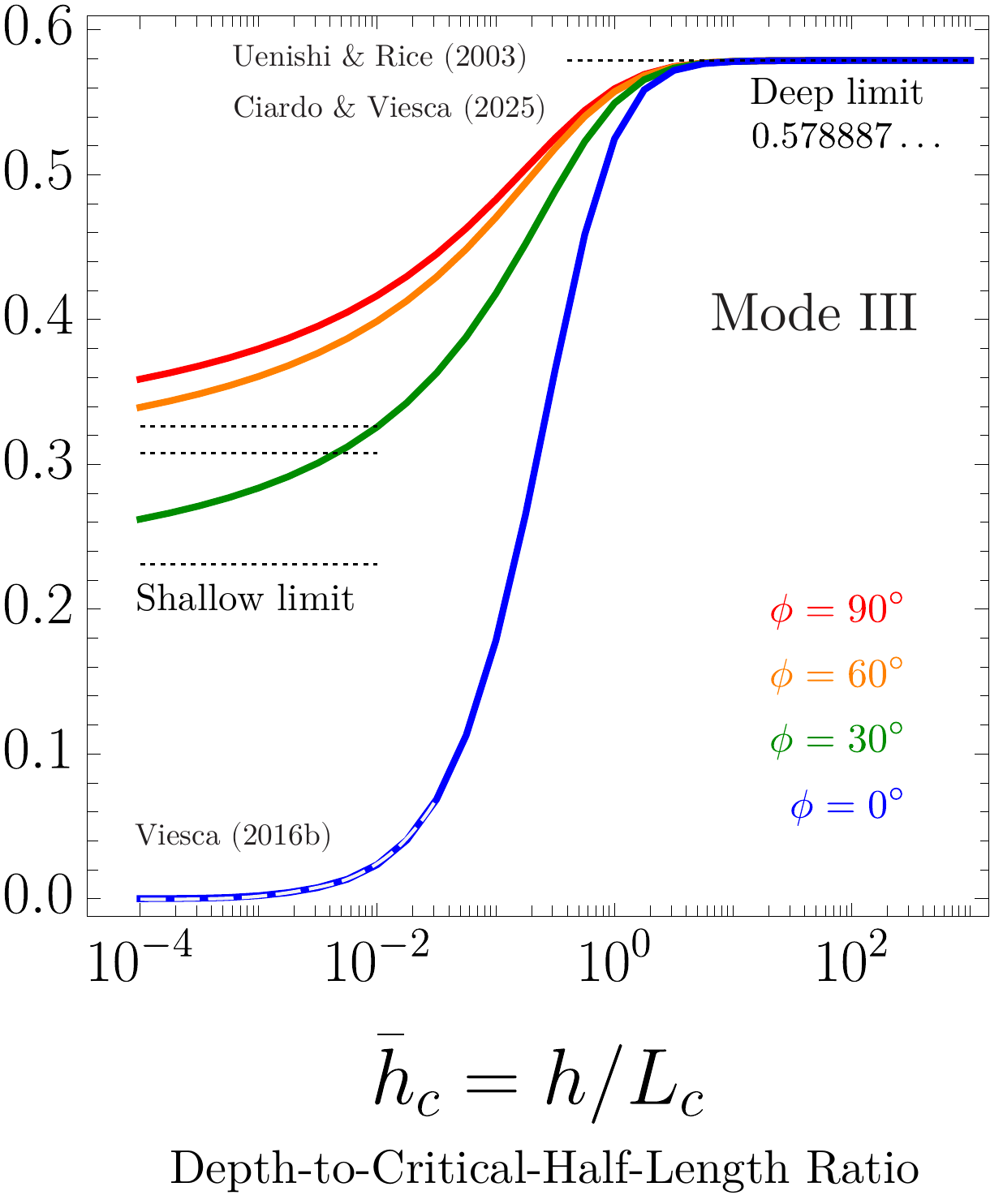}
    \caption{Minimum eigenstiffness $\kappa_c$ as a function of $\bar h_c$ for surface-breaking fault: mode II reverse (left) and mode III (right) at various dip angles $\phi$.}
    \label{fig:UnlockedEigenstiffness}
\end{figure}

Using $k_i=\kappa_i\mu'/L_{c,i}$ and $L_b=\mu'D_c/(b\sigma_{\hat y\hat y}^{b\,\prime})$, Eq.~\eqref{eq:critical_stiffness_relation} becomes
\begin{equation}
k_i = \frac{(b-a)\sigma_{\hat y\hat y}^{b\,\prime}}{D_c},
\label{eq:classical_critical_stiffness}
\end{equation}
showing that the critical linear stability is reached when the elastic stiffness of the spatial mode equals the classical rate-and-state critical stiffness \citep{Ruina1983}. This is not surprising, and actually could have been expected based on the previous contribution of \citet{CiardoViesca2025}.

Because the eigenstiffnesses satisfy $0<\kappa_1<\kappa_2<\dots$, the mode with the smallest eigenstiffness reaches marginal stability first as $L/L_b$ increases. Defining $\kappa_c(\bar h_c)\equiv\min_i\kappa_i(\bar h_c)$,
the critical half-length for the first loss of stability is therefore
\begin{equation}
\frac{L_c}{L_b} = \frac{\kappa_c(\bar h_c)}{1-a/b}, \qquad \bar h_c = \frac{h}{L_c}.
\label{eq:unlocked_critical_length}
\end{equation}

We compute $\kappa_c(\bar h_c)$ by discretizing Eq.~\eqref{eq:elastic_eigenstiffness} with the Gauss--Chebyshev quadrature scheme reported in Appendix \ref{app:numerical_scheme}. For each fault orientation, deformation mode, and prescribed $f_*$ (only for mode II), this calculation provides the elastic eigenstiffness governing the onset of instability as function of the depth-to-critical-half-length ratio $\bar{h}_c$. The corresponding critical half-length then follows from Eq.~\eqref{eq:unlocked_critical_length}, without requiring a numerical search in $L/L_b$ to locate the Hopf bifurcation in the complex plane. For this reason, we refer to these results as semi-analytical: while the relation between $\kappa_c$ and $L_c/L_b$ is analytical, the eigenvalue problem is solved numerically. However, since the known endpoint singular behavior of slip rate perturbation is incorporated into the Gauss--Chebyshev quadrature scheme, the elastic eigenvalue problem is solved with spectral accuracy \citep{ViescaGaragash2018}.\\

We examine the resulting stability boundary for mode II and mode III using two complementary representations. We  first consider the minimum eigenstiffness $\kappa_c$ as a function of the key geometrical parameter $\bar{h}_c$. 

\begin{figure}[t!]
    \centering
    \includegraphics[width=0.52\linewidth]{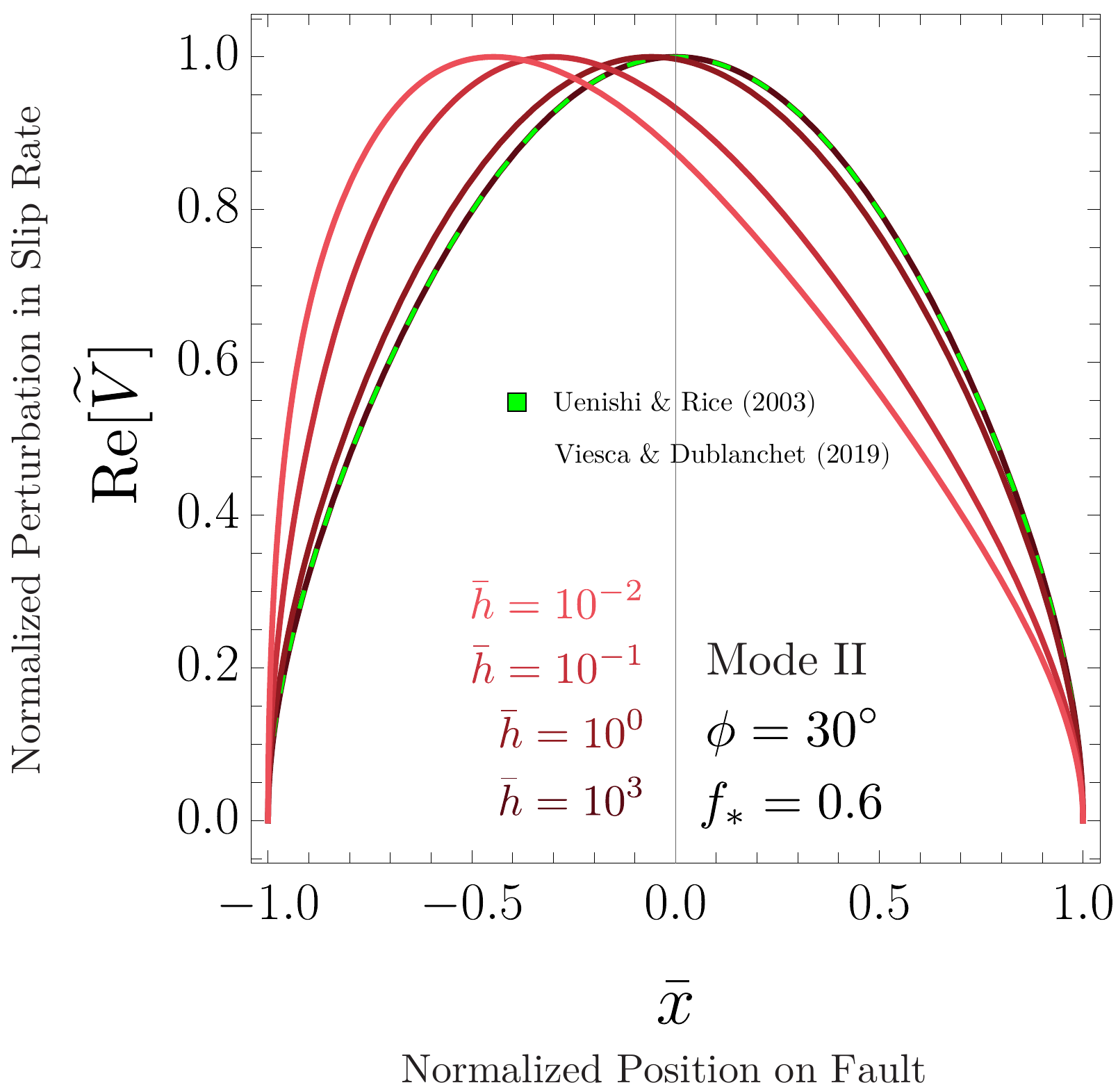}
    \includegraphics[width=0.46\linewidth]{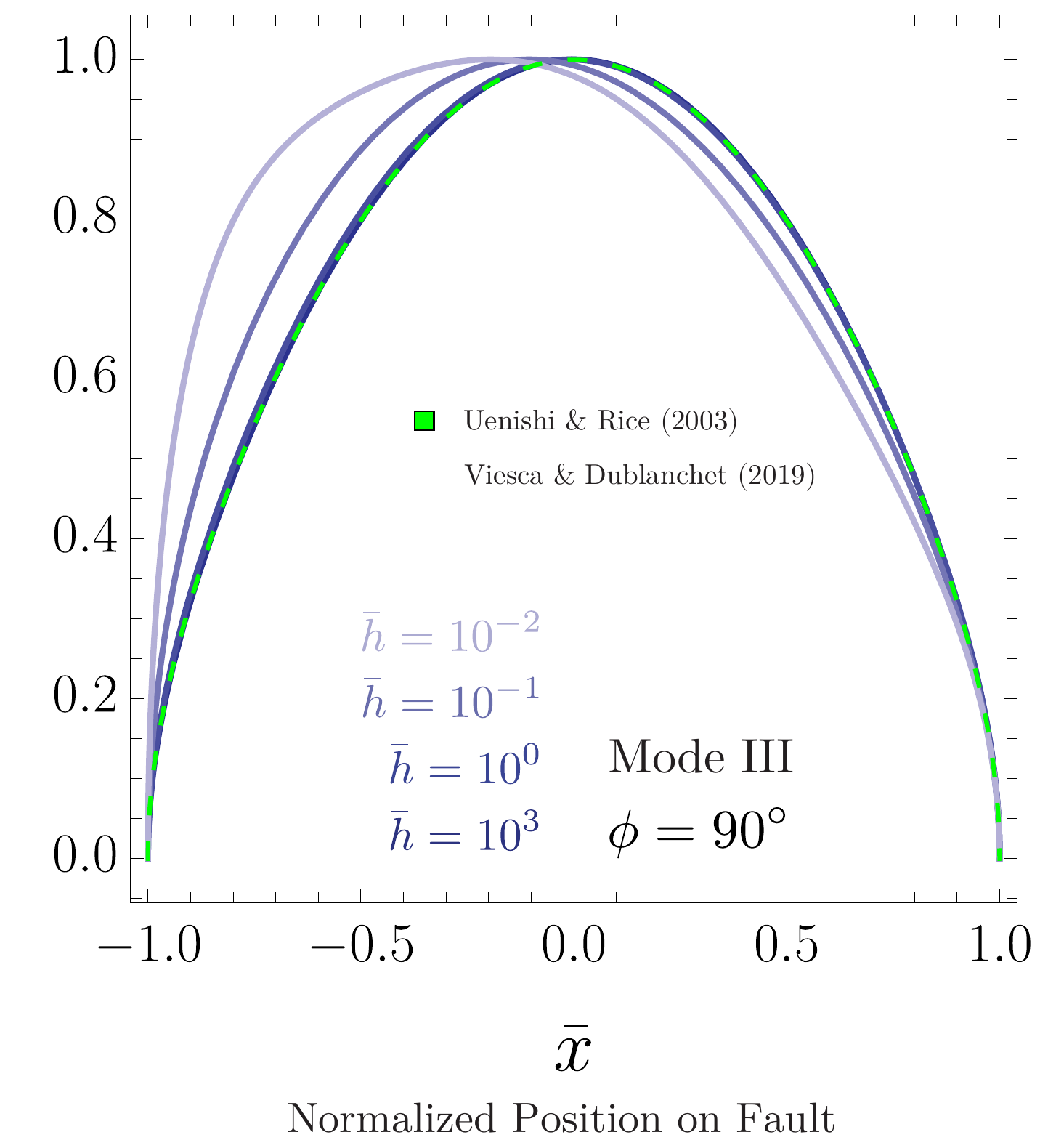}
    \caption{Normalized perturbation slip-rate profile for unlocked fault: Left: mode II reverse fault with $\phi=30^\circ$ and $f_*=0.6$;  Right: mode III vertical strike-slip fault.}
    \label{fig:UnlockedPerturbation}
\end{figure}

Fig. \ref{fig:UnlockedEigenstiffness} shows how the minimum eigenstiffness $\kappa_c$ varies with $\bar{h}_c$, the depth-to-critical-half-length ratio, for different values of dip angles. At large $\bar{h}_c$, i.e. for $\bar{h}_c \gtrsim 10$, the influence of the free surface becomes negligible and $\kappa_c$ approaches the expected unbounded-medium value 
\begin{equation}
    \kappa_c \rightarrow \kappa_{\infty} = 0.578886941\dots,
    \label{eq:deep_limit}
\end{equation}
corresponding to the results of \citet{UenishiRice2003}. With the mode-dependent elastic modulus embedded into $\mu^\prime$, this deep limit is common to mode II (left panel) and mode III (right panel) and is independent of fault orientation. At smaller $\bar{h}_c$, more specifically when $\bar h_c \sim \mathcal{O}(1)$, departures from $\kappa_{\infty}$ quantify the change of the effective elastic stiffness produced by the free surface. As $\bar{h}_c$ decreases, $\kappa_c$ decreases nonlinearly; through the marginal-stability relation \eqref{eq:unlocked_critical_length}, this corresponds directly to a nonlinear reduction in the critical fault half-length $L_c/L_b$.

For faults with non-zero dip angles, $\kappa_c$ approaches a finite, positive asymptote as $\bar{h}_c \rightarrow 0$. The horizontal configuration ($\phi=0^\circ$, blue curve) however is qualitatively different: its minimum eigenstiffness tends to zero linearly with $\bar{h}_c$. As shown below, this linear shallow-limit behavior of $\kappa_c$ leads to a square-root dependency of $L_c/L_b$ on $h/L_b$. The variation among fault orientation and deformation modes therefore reflects how the free surface modifies the elastic response, including slip-induced normal-stress coupling in mode II. The results shown in Fig. \ref{fig:UnlockedEigenstiffness} are validated with quasi-dynamic numerical simulations in Appendix \ref{app:QD_simulations_unlocked}.

The corresponding critical eigenfunction $\widetilde V(\bar x)$ describes the spatial distribution of the slip-rate perturbation. Fig.~\ref{fig:UnlockedPerturbation} shows the normalized critical eigenfunction for two representative configurations: a mode II reverse fault with $\phi=30^\circ$ and $f_*=0.6$ (left), and a vertical mode III strike-slip fault with $\phi=90^\circ$ (right). In the deep limit, both configurations approach the unbounded-medium profile of \citet{UenishiRice2003,ViescaDublanchet2019},
\begin{equation}
\widetilde V(\bar{x}) \simeq \sqrt{1-\bar{x}^2} \left(1-\frac{\bar{x}^2}{3}\right).
\end{equation}
As $\bar h_c$ decreases, the free surface breaks the symmetry of the critical eigenfunction and shifts its maximum toward the shallow end of the fault, $\bar x=-1$. The departure from the unbounded-medium profile becomes increasingly pronounced as the critical patch approaches the free surface. The differences between the mode II and mode III profiles reflect both their different fault orientations and the additional slip-induced normal-stress coupling present in mode II.

\begin{figure}[t!]
    \centering
    \includegraphics[width=0.52\linewidth]{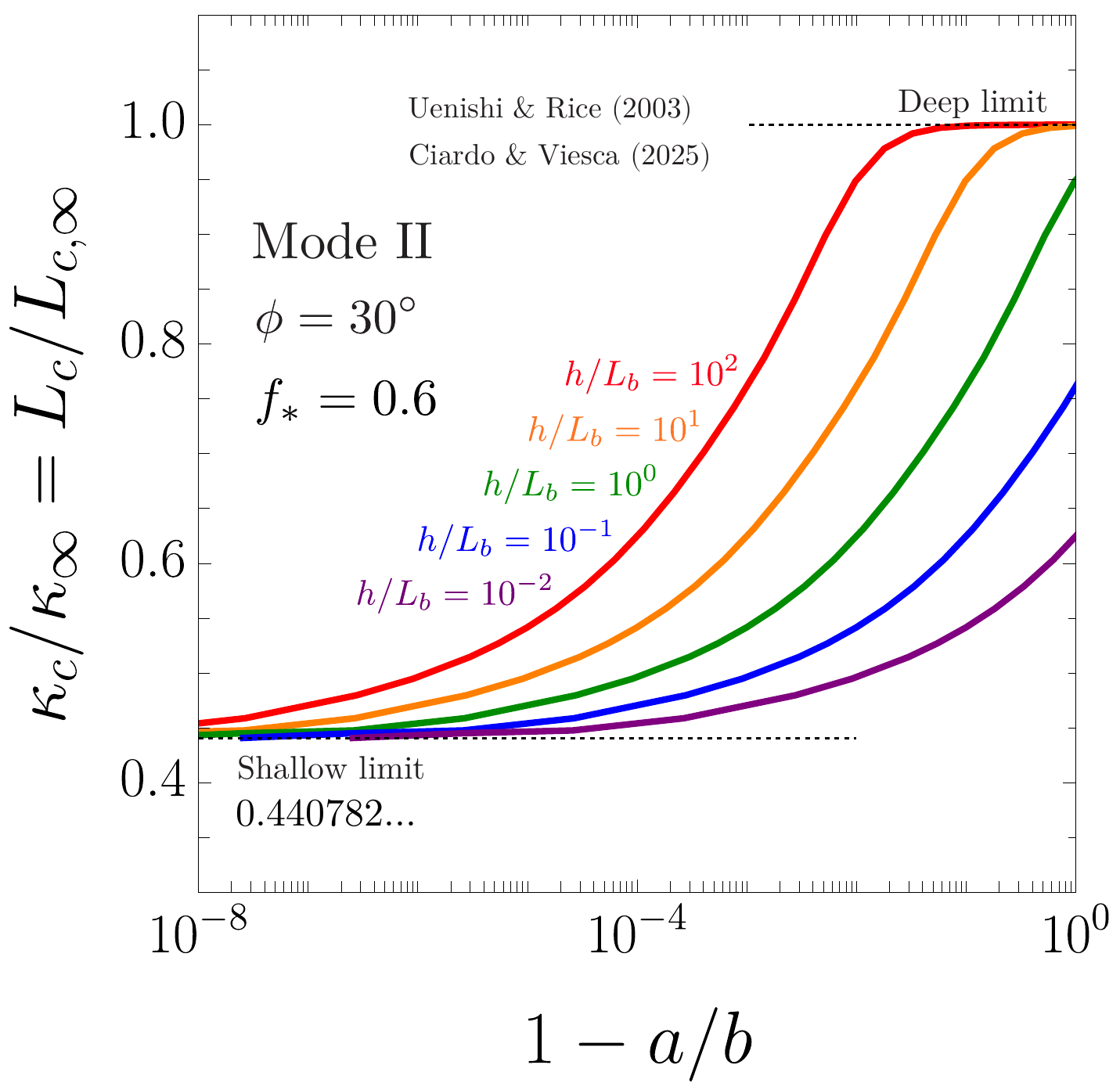}
    \includegraphics[width=0.465\linewidth]{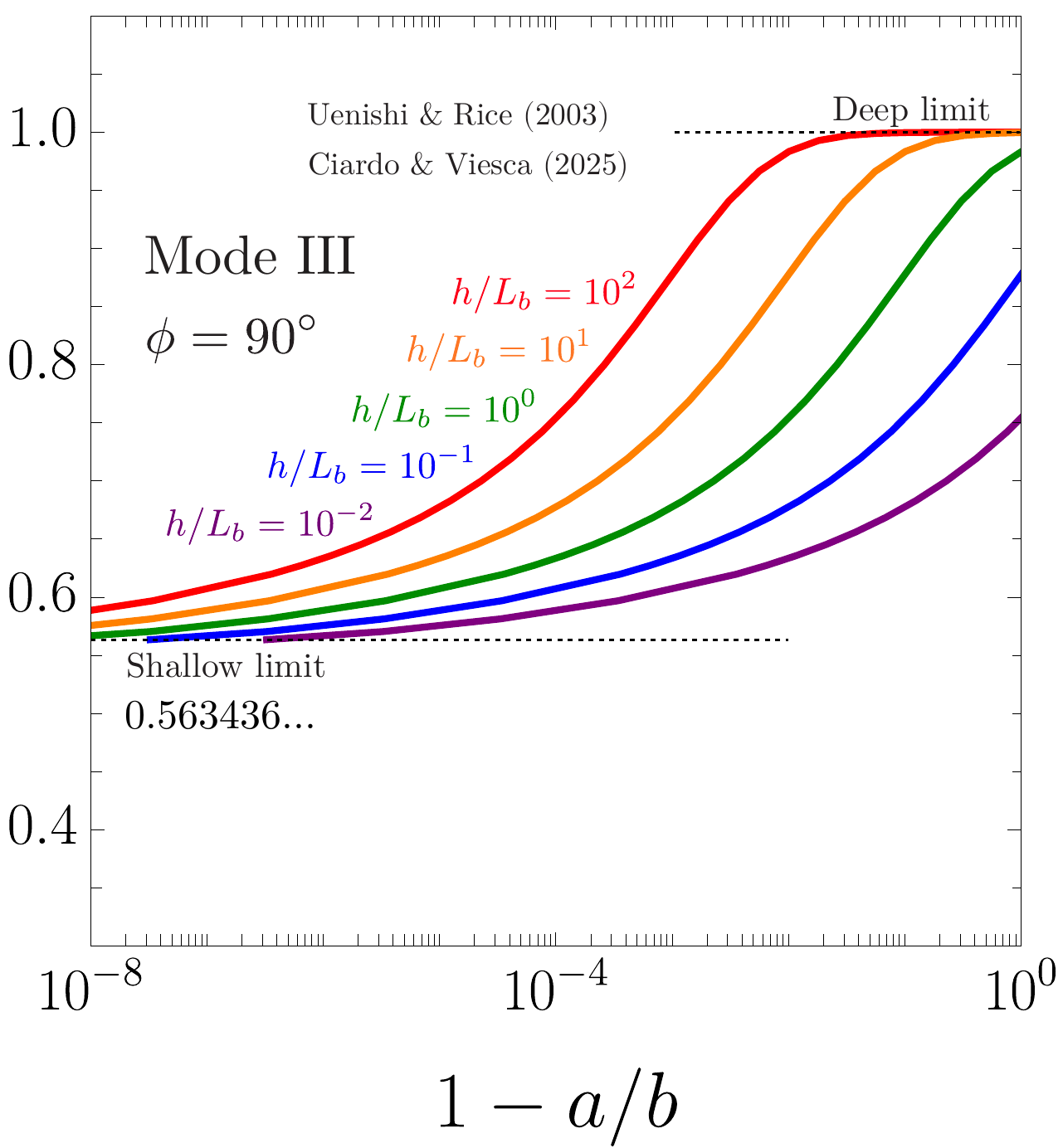}
    \caption{Normalized minimum eigenstiffness $\kappa_c/\kappa_\infty$ as a function of $1-a/b$ for unlocked fault perpendicular to free surface: mode II reverse (left) and mode III (right) at various values of $h/L_b$.}
    \label{fig:kappa_friction}
\end{figure}

We next use the same eigenstiffness results to examine how the rate-weakening contrast $1-a/b$ modifies the influence of the free surface. Using Eq. \eqref{eq:critical_stiffness_relation} together with $\bar{h}_c =(h/L_b)/(L_c/L_b)$, we obtain
\begin{equation}
    1-a/b = \frac{\bar{h}_c}{h/L_b}\kappa_c(\bar{h}_c).
\end{equation}
Thus, for a prescribed value of $h/L_b$, one can determine $1-a/b$ from $\bar{h}_c$ and $\kappa_c$, holding fault orientation, deformation mode, and $f_*$ fixed. Fig. \ref{fig:kappa_friction} shows the normalized minimum eigenstiffness $\kappa_c/\kappa_\infty$ as function of $1-a/b$ for prescribed values of $h/L_b$. 

The vertical axis of this figure has a direct critical-length interpretation. Indeed, $\kappa_c/\kappa_\infty = L_c / L_{c,\infty}$, where $L_{c,\infty} = \kappa_\infty /(1-a/b)$. Hence, values approaching unity indicate recovery of the unbounded-medium stability threshold, whereas values below unity indicate that the free surface reduces the critical half-length. 

An important feature of this representation is that $h/L_b$ is fixed along each curve, whereas $\bar{h}_c$ is not. Indeed, as $a/b\rightarrow 1$, the rate-weakening contrast $1-a/b$ decreases and the absolute critical half-length increases. Consequently, $\bar{h}_c$ decreases, and the critical patch becomes larger relative to its burial depth, interacting more strongly with the free surface. Thus, changing the frictional properties at fixed $h/L_b$ can move the critical configuration from the deep asymptotic limit toward the shallow asymptotic limit (see black dashed lines in Fig. \ref{fig:kappa_friction}). This observation motivates the analysis of these two limits below. 

\subsection{Asymptotic analyses}
\label{sec:unlocked_asymptotics}

We now characterize these limiting regimes by examining the asymptotic behavior of the elastic kernels and the resulting minimum eigenstiffness $\kappa_c$.
We consider the vertical mode II configuration as an explicit example. The free-surface contribution to the shear kernel is (Appendix~\ref{app:Integral_kernels})
\begin{equation}
\bar{K}_{\hat{x}\hat{y}}^{\rm FS}(\bar{x},\bar{\xi}) = -\frac{1}{\bar{x}+\bar{\xi}+2(1+\bar h)} -\frac{2(\bar{\xi}+1+\bar h)}{(\bar{x}+\bar{\xi}+2(1+\bar h))^2} +\frac{4(\bar{\xi}+1+\bar h)^2}{(\bar{x}+\bar{\xi}+2(1+\bar h))^3}.
\label{eq:unlocked_vertical_fs_kernel}
\end{equation}
The complete shear kernel also contains the Cauchy contribution associated with the corresponding unbounded medium.

\subsubsection{Deep limit}

Expanding Eq.~\eqref{eq:unlocked_vertical_fs_kernel} for $\bar h\gg1$ gives
\begin{equation}
\bar{K}_{\hat{x}\hat{y}}^{\rm FS}(\bar{x},\bar\xi) = -\frac{1}{2}\bar{h}^{-1} + \frac{1+\bar{\xi}}{2}\bar{h}^{-2} + \mathcal{O}(\bar h^{-3}).
\label{eq:unlocked_deep_kernel}
\end{equation}
We note that the leading-order term (first term on the right-hand side) is independent of the source coordinate $\bar{\xi}$, so its contribution to the elastic operator is proportional to
\begin{equation}
\int_{-1}^1 \frac{\partial g}{\partial \bar{\xi}}\,d\bar\xi = g(1)-g(-1).
\end{equation}
For perturbation eigenfunctions satisfying the zero cumulative relative displacement condition, $g(-1)=g(+1)=0$. Consequently, the leading-order contribution vanishes and the first nonzero free-surface correction appears at order $\bar{h}^{-2}$. Thus, as $\bar h$ increases, $K_{\hat{x}\hat{y}}^{\rm FS}(\bar{x},\bar{\xi}) \rightarrow 0$ quadratically and the effective stiffness operator approaches rapidly its unbounded-medium value (Cauchy singular term). We recover the established minimum eigenstiffness associated with the continuum nucleation problem of \citet{UenishiRice2003} and the rate-and-state stability analysis of \citet{CiardoViesca2025}; see Equation~\eqref{eq:deep_limit}.
With the mode-dependent elastic modulus incorporated into $\mu'$, this limit is common to mode II and mode III and is independent of fault orientation. Substituting \eqref{eq:deep_limit} into $L_c/L_b=\kappa_c(1-a/b)^{-1}$ recovers the corresponding rate-and-state critical half-length, as expressed in Eq. (\ref{eq:unlocked_deep}).
\begin{comment}
\begin{equation}
\frac{L_c}{L_b} \simeq \frac{\kappa_\infty}{1-a/b} = \frac{0.578886941\dots}{1-a/b}.
\label{eq:unlocked_deep_length}
\end{equation}
\end{comment}

The applicability of this approximation is controlled by the burial depth of the critical patch relative to its own half-length. The deep regime requires $\bar{h}_c \gg 1$. Using Eq.~\eqref{eq:unlocked_deep}, this condition becomes
\begin{equation}
\left(1-\frac{a}{b}\right)\frac{h}{L_b} \gg\kappa_\infty
\label{eq:unlocked_deep_validity}
\end{equation}
Thus, $h/L_b\gg1$ alone does not guarantee that the critical configuration behaves as an unbounded-medium fault. The relevant scale separation is between the burial depth $h$ and the critical half-length $L_c$.

This distinction becomes particularly important as $a/b \rightarrow 1$. As the rate-weakening contrast $(1-a/b)$ decreases, the critical half-length increases, and increasingly large values of $h/L_b$ are
required to maintain $\bar{h}_c\gg1$. The deep-limit condition may be written simply as
\begin{equation}
h\gg L_{c,\infty}, \qquad L_{c,\infty} = \frac{\kappa_\infty L_b}{1-a/b} = \frac{\kappa_\infty\mu'D_c} {(b-a)\sigma_{\hat y\hat y}^{b\,\prime}}.
\label{eq:unlocked_deep_dimensional_validity}
\end{equation}
The depth required for the free surface to become negligible therefore increases with $\mu^\prime$ and $D_c$, and decreases with effective normal stress and the rate-weakening contrast $(1-a/b)$.

As an example, consider $\mu'=30\,\mathrm{GPa}$, $b=0.01$, $a/b=0.99$, $D_c=100\,\mu\mathrm{m}$, and $\sigma_{\hat y\hat y}^{b\,\prime}=10\,\mathrm{MPa}$. These values give $L_b=30\,\mathrm{m}$ and $L_{c,\infty}\simeq1.74\,\mathrm{km}$. At a burial depth $h=1\,\mathrm{km}$, the normalized depth is $h/L_b\simeq33$, but $h/L_{c,\infty}\simeq0.58$. Hence, although the fault lies more that 30 elasto-frictional lengths below the free surface, it is not deep relative to the critical nucleation length. The unbounded-medium approximation is therefore not accurate for this configuration. 

By contrast, keeping the same elastic and frictional coefficients but taking $D_c=10\,\mu\mathrm{m}$ and $\sigma_{\hat y\hat y}^{b\,\prime}=50\,\mathrm{MPa}$ gives $L_b=0.6\,\mathrm{m}$ and $L_{c,\infty}\simeq34.7\,\mathrm{m}$. At the same depth of $1\,\mathrm{km}$, the ratio $h/L_{c,\infty}\simeq28.8$ provides substantially greater scale separation and therefore a more accurate unbounded-medium approximation.

\subsubsection{Shallow limit for dipping, buried faults}

For a fixed nonzero dip angle $\phi$, the limit $\bar h\rightarrow0^+$ brings the shallow endpoint relatively near the free surface while the rest of the fault continues to extend into the elastic half-space. Unlike the deep limit, the free-surface correction remains part of the leading-order elastic response. 

For the same vertical mode II configuration, expansion of Eq.~\eqref{eq:unlocked_vertical_fs_kernel} for $\bar{h}\ll 1$ at fixed $\bar{x}+\bar{\xi}>-2$ gives
\begin{equation}
\bar{K}_{\hat{x}\hat{y}}^{\rm FS}(\bar{x},\bar{\xi}) = -\frac{1}{\bar{x}+\bar{\xi}+2} -\frac{2(1+\bar{\xi})}{(\bar{x}+\bar{\xi}+2)^2} +\frac{4(1+\bar{\xi})^2}{(\bar{x}+\bar{\xi}+2)^3} + \left[ \frac{16(1+\bar{\xi})}{(\bar{x}+\bar{\xi}+2)^3} - \frac{24(1+\bar{\xi})^2}{(\bar{x}+\bar{\xi}+2)^4} \right]\bar{h} + \mathcal{O}\!\left(\bar{h}^2\right).
\label{eq:unlocked_shallow_kernel}
\end{equation}
The leading-order terms, together with the unbounded-medium Cauchy contribution, define the shallow elastic operator. It is worth mentioning that this expansion becomes singular near the shallow crack tip, with $\bar{x}=\bar{\xi}=-1$. It is therefore valid away from the endpoint, where $\bar{h} \ll \bar{x}+\bar{\xi}+2$.

For each nonzero dip angle, the minimum eigenstiffness approaches a finite value in the shallow limit,
\begin{equation}
\kappa_0(\phi,f_*) \equiv \lim_{\bar h_c\rightarrow0^+}\kappa_c(\bar h_c;\phi,f_*).
\label{eq:unlocked_shallow_eigenstiffness}
\end{equation}
For mode III, the dependence on $f_*$ is absent. For $\kappa_0>0$, the critical half-length satisfies
\begin{equation}
\frac{L_c}{L_b}
\simeq
\frac{\kappa_0(\phi,f_*)}{1-a/b}.
\label{eq:unlocked_shallow_length}
\end{equation}
Thus, for dipping fault, the shallow critical half-length retains the same $(1-a/b)^{-1}$ scaling as the unbounded-medium solution, but with the deep eigenstiffness $\kappa_{\infty}$ replaced by the orientation- and mode-dependent shallow value $\kappa_0$.

In the shallow limit, $\kappa_c/\kappa_\infty = L_c/L_{c,\infty} \rightarrow \kappa_0/\kappa_\infty$ as $\bar{h}_c\rightarrow0^+$. Thus, the shallow asymptote in Fig. \ref{fig:kappa_friction} is the finite plateau $\kappa_0/\kappa_\infty$, which directly measures the reduction in critical half-length relative to the unbounded-medium prediction.
Table \ref{tab:unlocked_shallow_eigenstiffness} reports the shallow-limit values of $\kappa_0$ for various fault dip angles, both for mode II and mode III deformation.
\begin{table}[t]
    \centering
    \begin{tabular}{ccc}
        \hline
        $\phi$ & $\kappa_0$ (Mode II, $f_*=0.6$) & $\kappa_0$ (Mode III) \\
        \hline
        $15^\circ$   & 0.221442$\dots$ & 0.149008$\dots$ \\
        $30^\circ$   & 0.255163$\dots$ & 0.231014$\dots$ \\
        $45^\circ$   & 0.267639$\dots$ & 0.279413$\dots$ \\
        $60^\circ$   & 0.263102$\dots$ & 0.307859$\dots$ \\
        $75^\circ$   & 0.252639$\dots$ & 0.322950$\dots$ \\
        $90^\circ$   & 0.253321$\dots$ & 0.326165$\dots$ \\
        \hline
    \end{tabular}
     \caption{Shallow-limit minimum eigenstiffness $\kappa_0$ for the unlocked configuration as a function of fault dip angle $\phi$, for mode II and mode III deformation. Values correspond to the limit $h/L_c\rightarrow0$ and $f_*=0.6$; the mode III results are independent of $f_*$.}
    \label{tab:unlocked_shallow_eigenstiffness}
\end{table}

Finally, the shallow asymptotic regime is reached naturally as the friction approaches velocity-neutral behavior. At fixed finite $h/L_b$, Eq.~\eqref{eq:unlocked_shallow_length} gives
\begin{equation}
\bar{h}_c
\simeq
\frac{(1-a/b)(h/L_b)}{\kappa_0}
\rightarrow0^+
\qquad
\text{as}
\qquad
a/b\rightarrow1.
\label{eq:unlocked_shallow_consistency}
\end{equation}
Thus, as $a/b$ approaches unity, the critical patch becomes increasingly large relative to its burial depth and the system necessarily approaches the shallow free surface regime. The transition between the deep and shallow plateaus in Fig.~\ref{fig:kappa_friction} reflects the continuous variation of $\kappa_c(\bar{h}_c)$ between $\kappa_\infty$ and $\kappa_0$.

\subsubsection{Fault parallel to the free surface}

The horizontal configuration, $\phi=0^\circ$, has a qualitatively different shallow limit because the entire rate-weakening fault segment lies at the same depth $h$. In the thin-layer limit identified by \citet{Viesca2016b}, $\bar h\ll1$, deformation is accommodated primarily by the overlying elastic layer. In our normalization, the minimum eigenstiffness satisfies
\begin{equation}
\kappa_c \simeq \bar{h}_c
\begin{cases}
\pi^2/2, & \text{Mode II},\\
\pi^2/4, & \text{Mode III}.
\end{cases}
\label{eq:unlocked_horizontal_eigenstiffness}
\end{equation}
Thus, unlike dipping faults, for which $\kappa_c$ approaches a finite value $\kappa_0$ as $\bar{h}_c \rightarrow 0$, the minimum eigenstiffness of a horizontal fault vanishes linearly with depth. 

Substituting Eq.~\eqref{eq:unlocked_horizontal_eigenstiffness} into Eq.~\eqref{eq:unlocked_critical_length} gives
\begin{equation}
\frac{L_c}{L_b}
\simeq
\frac{\sqrt{h/L_b}}{\sqrt{1-a/b}}
\begin{cases}
\pi/\sqrt{2}, & \text{Mode II},\\
\pi/2, & \text{Mode III}.
\end{cases}
\label{eq:unlocked_horizontal_length}
\end{equation}
As expected, the shallow critical half-length therefore scales as $\sqrt{h/L_b}$ at fixed friction and as $(1-a/b)^{-1/2}$ at fixed $h/L_b$ (see dashed white lines in Fig.~\ref{fig:UnlockedEigenstiffness}).

The distinction from dipping faults is particularly clear in the normalized representation of Fig.~\ref{fig:kappa_friction}. Using $\kappa_c/\kappa_\infty=L_c/L_{c,\infty}$, Eq.~\eqref{eq:unlocked_horizontal_length} gives
\begin{equation}
\frac{\kappa_c}{\kappa_\infty} = \frac{L_c}{L_{c,\infty}} \simeq \frac{\sqrt{(h/L_b)(1-a/b)}}{\kappa_\infty}
\begin{cases}
\pi/\sqrt{2}, & \text{Mode II},\\
\pi/2, & \text{Mode III}.
\end{cases}
\end{equation}
Hence, at fixed $h/L_b$,
$\kappa_c/\kappa_\infty = L_c/L_{c,\infty} \rightarrow0$ as $a/b\rightarrow1$. The free-surface reduction of the critical half-length therefore becomes increasingly pronounced for nearly velocity-neutral horizontal faults, in contrast to dipping faults, for which the normalized critical length approaches the finite shallow plateau $\kappa_0/\kappa_\infty$.

\section{Buried fault -- locked scenario}
\label{sec:locked}

We now apply the generalized stability analysis of Eq.~\eqref{eq:reduced_linear_eigenproblem} to the buried, or locked, configuration. Here, the shallow endpoint ($\bar x=-1$) is locked, whereas the deep endpoint ($\bar x=+1$) is driven at the prescribed rate $V_{\rm dr}$. The corresponding base-state slip rate is therefore nonuniform and satisfies $\bar V_0(-1)=0$ and $\bar V_0(+1)=1$. The profile $\bar V_0(\bar x)$ is obtained by solving Eq.~\eqref{eq:base_state_condition} together with the unit cumulative relative-slip-rate constraint. Because $\bar V_0$ is spatially varying, $f_0(\bar x)$ is generally nonuniform. For mode II configurations in which slip induces normal-stress changes, $G_0(\bar x)$ is also generally nonzero, making the linearized operator time dependent; we therefore use the frozen-time approximation introduced in Section~\ref{sec:linear_stability}. When slip does not induce normal-stress changes, $G_0=0$ and the stability problem reduces to Eq.~\eqref{eq:decoupled_eigenproblem}.

\begin{figure}[t!]
    \centering
    \includegraphics[width=0.535\linewidth]{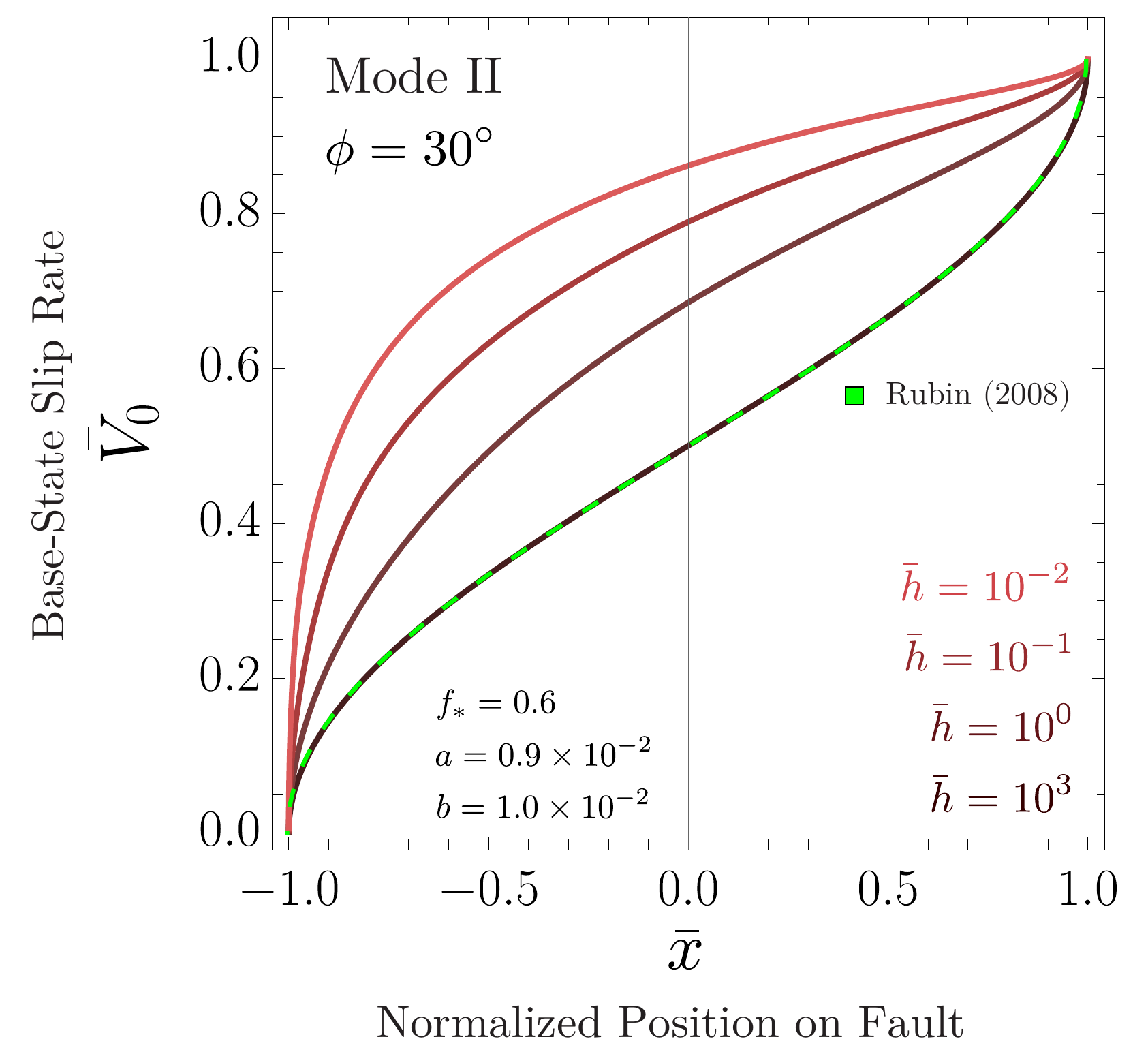}
    \includegraphics[width=0.455\linewidth]{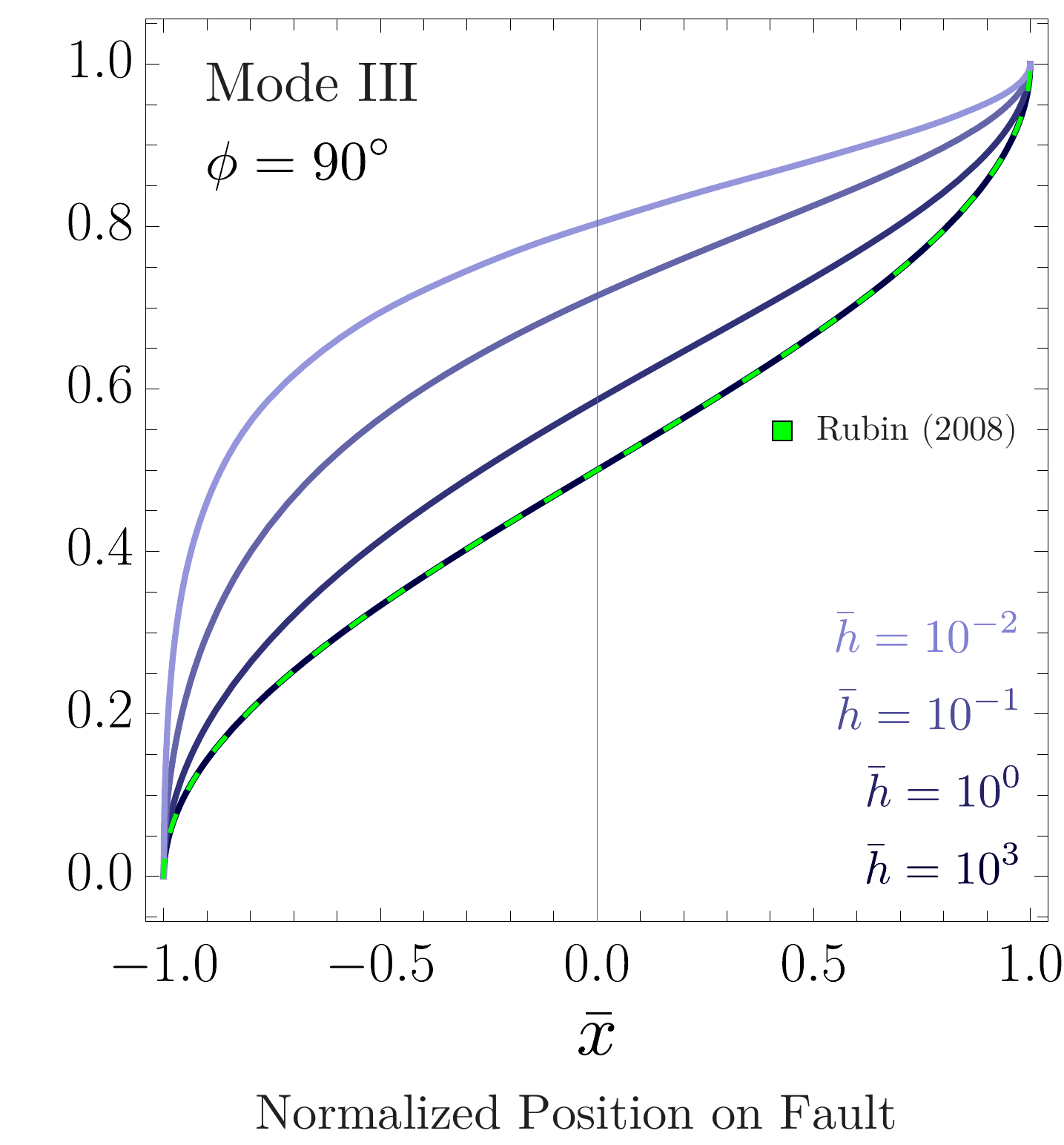}
    \caption{Base-state slip rate $\bar{V}_0$ for buried fault: mode II reverse at dip $\phi=30^\circ$ (left) and mode III at dip $\phi=90^\circ$(right).}
    \label{fig:base_state}
\end{figure}

In the deep limit, where the influence of the free surface becomes negligible, the base-state profile approaches the unbounded-medium solution of \citet{Rubin2008},
\begin{equation}
\bar V_0(\bar{x}) = \frac{1}{\pi}\arccos(-\bar{x}).
\label{eq:arccos}
\end{equation}

At finite $\bar h$, where the free-surface effect becomes significant, $\bar V_0(\bar x)$ is computed using Gauss--Chebyshev quadrature of the first kind. In the absence of slip-induced normal-stress changes, the base state follows from the elastic relation alone. When normal-stress coupling is present, however, the spatially varying friction coefficient $f_0(\bar x)$ enters the base-state equation. Because $f_0$ itself depends on $\bar V_0$, the resulting problem is nonlinear and is solved using a Newton--Raphson method. As $\bar h$ decreases, $\bar V_0(\bar x)$ departs from the unbounded-medium profile in Eq.~\eqref{eq:arccos} and becomes increasingly asymmetric, with its variation concentrated more strongly toward the shallow endpoint $\bar x=-1$ and becoming more gradual toward the deep endpoint $\bar x=+1$ (see Figure~\ref{fig:base_state} for the two representative reverse and strike-slip faults).

\begin{figure}[t!]
    \centering
    \includegraphics[width=0.5\linewidth]{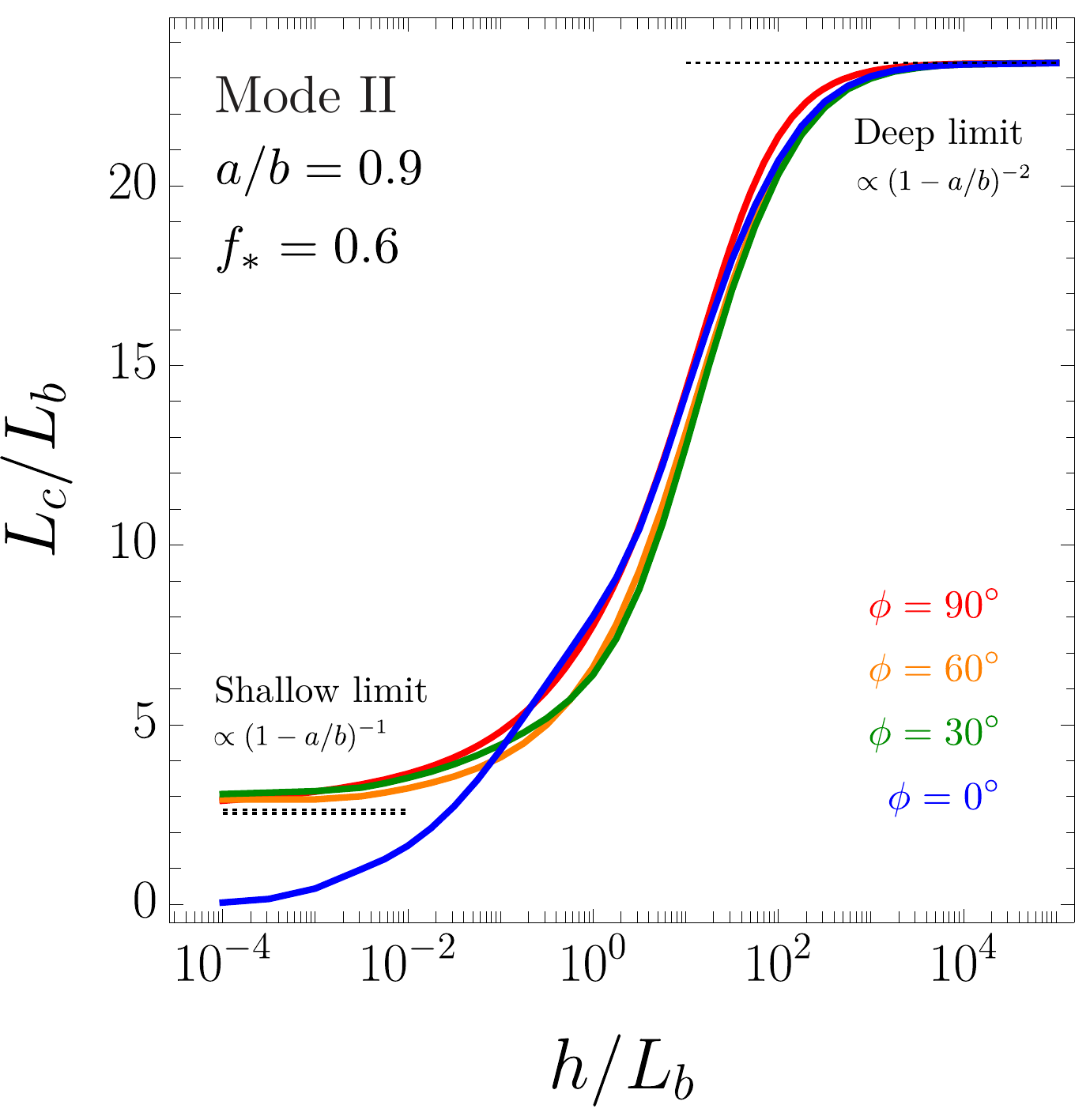}
    \includegraphics[width=0.485\linewidth]{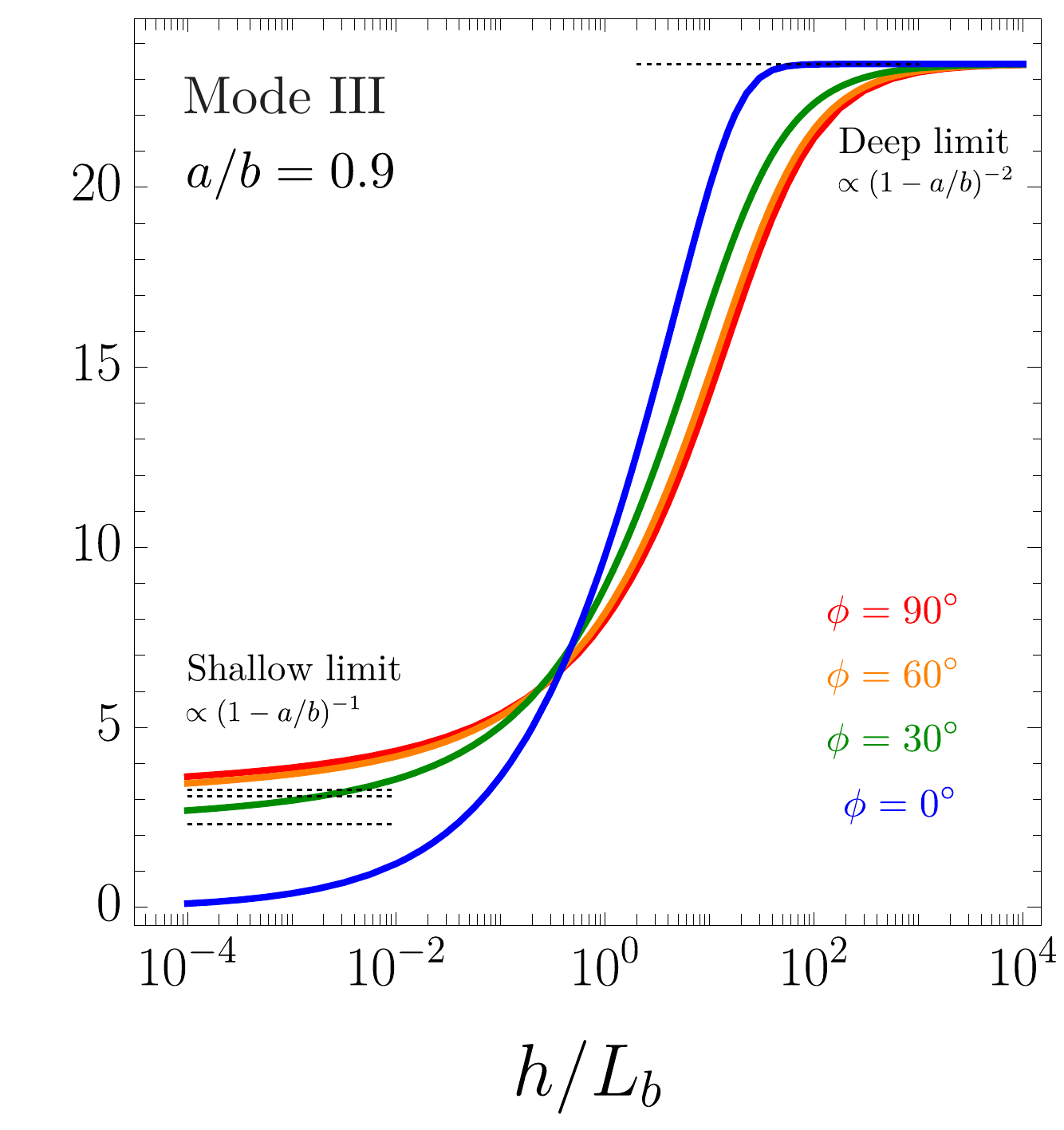}
    \caption{Normalized critical half-length $L_c/L_b$ as a function of normalized depth $h/L_b$ for buried fault: mode II (left) and mode III (right) at various dip angles $\phi$.}
    \label{fig:locked_results}
\end{figure}

Unlike in the case of the surface-breaking fault, the eigenstiffness analogy does not hold for the buried fault because of the nonuniformity in $\bar{V}_0(\bar x)$. The normalized critical half-length is therefore determined numerically as described in Section \ref{sec:linear_stability}, iterating for a range of normalized depths $h/L_b$. The results are reported in Fig. \ref{fig:locked_results}, using $a=0.9\times10^{-2}$ and $b=1.0\times10^{-2}$.
Similar to the surface-breaking fault, $L_c/L_b$ decreases nonlinearly with decreasing $h/L_b$, transitioning from a deep to a shallow depth asymptotic solution. The deep asymptotic solution here, however, follows an inverse-square relationship
\begin{equation}
    \frac{L_c}{L_b}\simeq\frac{0.23422251\dots}{(1-a/b)^2}\quad a/b\rightarrow1
    \label{eq:locked_deep}
\end{equation}
in contrast to the inverse dependence found in Eq. (\ref{eq:unlocked_deep}). Thus, as $a/b\rightarrow 1$, the critical length of the locked fault increases much more rapidly than that of the unlocked fault. In the shallow depth limit, by contrast, the locked and unlocked faults possess the same solution, exhibiting an inverse dependence on $(1-a/b)$. Consequently, the difference between the deep and shallow limits is considerably more pronounced in the locked fault than it is for the unlocked fault for near velocity-neutral friction. For example, for $a/b=0.9$, the deep asymptotic solution for the unlocked fault is $L_c/L_b\approx5.79$, whereas for the locked fault, it is $L_c/L_b\approx23.4$, already four times as large. The shallow asymptotic solution for a mode II fault at dip $\phi=30^\circ$ and $f_*=0.6$ is $L_c/L_b\approx2.55$ and for a mode III fault at dip $\phi=90^\circ$ is $L_c/L_b\approx3.26$. The difference between the deep and shallow solutions for the mode II and III unlocked faults are 3.24 and 2.53, respectively. For the locked fault, these differences are respectively 20.85 and 20.14, seven or eight times as large.

Another feature of the locked fault is that it recovers its deep solution at higher orders of $h/L_b$ than that of the unlocked fault. Here, the deep solution is only recovered when $h/L_b\sim\mathcal{O}(3)$, two orders higher than the unlocked fault where it is recovered at $h/L_b\sim\mathcal{O}(1)$ when $a/b=0.9$. This further highlights the locked fault's relative sensitivity to the free surface, extending the range of depths for which free-surface effects are nontrivial. Common to both fault configurations, as $a/b\rightarrow 1$, the normalized depth at which the deep solution is recovered further increases. In other words, as the friction approaches velocity-neutral, the deep solutions diverge and the range of $h/L_b$ where free-surface effects are relevant increases. This is consistent with the notion that free-surface effects are determined by both $\bar{h}=h/L$ and $a/b$, as explained in the previous section.

The results shown in Fig. \ref{fig:locked_results} are validated with quasi-dynamic numerical simulations in Appendix \ref{app:QD_simulations_locked}.

\section{Leading-order nonlinear stability analysis with shear--normal coupling}
\label{sec:non_linear_stability}

Unlike the linear stability problem, the nonlinear evolution depends on the particular state-evolution law. We consider the aging law (or Dieterich--Ruina slowness law) and extend the self-similar non-linear blow-up formulation of \citet{Viesca2016b,RayViesca2017} to account, at leading order, for changes in frictional strength caused by slip-induced variations in normal stress.

We restrict the nonlinear analysis to the surface-breaking, or unlocked, configuration. This configuration in fact admits a spatially uniform steady-sliding reference state, with $\bar V_0=1$, $f_0=f_*$, and $G_0=0$, allowing the accelerating dynamics to be reduced to a stationary self-similar profile problem. The buried, or locked, configuration is more complicated: its base slip rate and friction coefficient are spatially nonuniform and, for mode II configurations with shear--normal coupling, the background sliding motion also produces a time-dependent normal-stress field. Extending the self-similar non-linear blow-up formulation to such a spatially varying, and potentially time-dependent, reference state requires a separate analysis and is left for future work. The unlocked configuration therefore provides the controlled setting in which the influence of the free surface on both the linear and nonlinear stability boundaries can be examined consistently.

We expand the frictional strength $f \cdot \sigma_{\hat y\hat y}'$ about the uniform steady-sliding reference state of the unlocked configuration, with reference values $f_*$ and $\sigma_{\hat y\hat y}^{b\,\prime}$. We retain the terms that are linear in the changes of friction and effective normal stress, and neglect their product. This approximation does not linearize the subsequent evolution of slip rate or state variable, and the accuracy of this approximation is quantified in Appendix~\ref{app:coupling_error}.

The current and reference frictional balances are thus 
\begin{equation}
\sigma_{\hat x\hat y}^{b}+\mathcal L_{\hat x\hat y}[\delta]=f\,\sigma_{\hat y\hat y}', \qquad \sigma_{\hat x\hat y}^{b}+\mathcal L_{\hat x\hat y}[\delta_r]=f_*\,\sigma_{\hat y\hat y}^{b\,\prime},
\label{eq:current_and_reference_balances}
\end{equation}
where $\delta_r$ is the slip at a fixed reference time. It may be set to zero by incorporating preexisting elastic stresses into the background tractions. We define the relative quantities
\begin{equation}
\Delta\delta=\delta-\delta_r, \qquad \Delta f=f-f_*, \qquad \Delta\sigma_{\hat y\hat y}'=\sigma_{\hat y\hat y}'-\sigma_{\hat y\hat y}^{b\,\prime},
\label{eq:nonlinear_reference_increments}
\end{equation}
and, upon subtracting the reference balance from the current one and noticing that $\Delta \sigma_{\hat{y}\hat{y}}^\prime=\mathcal{L}_{\hat{y}\hat{y}}[\Delta \delta]$ (normal-stress change produced by the additional slip), we arrive at
\begin{equation}
\left(\mathcal L_{\hat x\hat y} -f_*\mathcal L_{\hat y\hat y} \right)[\Delta\delta] = \sigma_{\hat y\hat y}^{b\,\prime}\Delta f +\Delta f\,\Delta\sigma_{\hat y\hat y}',
\label{eq:nonlinear_strength_increment}
\end{equation}
Retaining the terms linear in the strength increments yields
\begin{equation}
\left( \mathcal L_{\hat x\hat y} -f_*\mathcal L_{\hat y\hat y} \right)[\Delta\delta] \simeq \sigma_{\hat y\hat y}^{b\,\prime}\Delta f.
\label{eq:nonlinear_strength_increment_LO}
\end{equation}

To identify the corresponding error in the stress-rate balance, we differentiate in time equation \eqref{eq:nonlinear_strength_increment} holding the reference quantities and background tractions fixed (i.e. time-invariant), and we obtain
\begin{equation}
\left(\mathcal L_{\hat x\hat y} -f_*\mathcal L_{\hat y\hat y} \right)[V] \simeq \sigma_{\hat y\hat y}^{b\,\prime}\dot f+\mathcal R_{\mathrm{nl}},
\label{eq:exact_coupled_stress_rate}
\end{equation}
where
\begin{equation}
    \mathcal R_{\mathrm{nl}} =\frac{\partial}{\partial t}\left(\Delta f\,\Delta\sigma_{\hat y\hat y}'\right) =\Delta\sigma_{\hat y\hat y}'\,\dot f +\Delta f\,\mathcal L_{\hat y\hat y}[V].
\label{eq:omitted_coupling_rate}
\end{equation}
Neglecting $\mathcal R_{\mathrm{nl}}$ gives the leading-order stress-rate balance
\begin{equation}
\left(\mathcal L_{\hat x\hat y} -f_*\mathcal L_{\hat y\hat y} \right)[V(\hat x,t)] \simeq \sigma_{\hat{y}\hat{y}}^{b\,\prime}\times\frac{\partial f(\hat x,t)}{\partial t}.
\label{eq:nonlinear_balance_modeII}
\end{equation}
Thus, slip-induced normal-stress changes are retained through $\mathcal L_{\hat y\hat y}[V]$, while the friction coefficient and effective normal stress that multiply the two rate contributions are evaluated at their reference values, $f_*$ and $\sigma_{\hat y\hat y}^{b\,\prime}$, respectively. We quantify the error associated with the neglected nonlinear coupling term $\mathcal R_{\mathrm{nl}}$ in Appendix~\ref{app:coupling_error}.

With this leading-order approximation, we seek accelerating solutions with a fixed spatial profile \citep{Viesca2016a},
\begin{equation}
V(\hat x,t) \simeq \frac{D_c}{t_f(t)}\mathcal W(\hat x), \qquad t_f(t)=t_{\mathrm{ins}}-t,
\label{eq:self-similar_ansatz}
\end{equation}
where $t_{\mathrm{ins}}$ is the formal instability time and $\mathcal W$ is dimensionless. For this history, $\dot V/V=1/t_f$, and the aging law \eqref{eq:aging_law} becomes $\dot\theta=1-\mathcal W\theta/t_f$. At a fixed interior point with $\mathcal W>0$, its leading behavior as $t_f\to0^+$ gives \citep{RayViesca2017}
\begin{equation}
\frac{\dot\theta}{\theta} \simeq -\frac{1}{t_f}
    \begin{cases}
        \mathcal W(\hat x),
        &0<\mathcal W(\hat x)\leq1,\\
        1,
        &\mathcal W(\hat x)>1.
    \end{cases}
\qquad \text{or} \qquad 
\frac{\dot{\theta}}{\theta} \simeq - \frac{1}{t_f} \min \left[ \mathcal{W}(\bar{x}),1\right].
\label{eq:selfsimilar_state_rate}
\end{equation}
Using $\dot f=a\dot V/V+b\dot\theta/\theta$, we obtain
\begin{equation}
\frac{\partial f(\hat x,t)}{\partial t} \simeq \frac{b}{t_f} \left[ \frac{a}{b} - \min(\mathcal{W}(\bar{x}),1)\right]
\label{eq:selfsimilar_friction_rate}
\end{equation}

Substituting Eqs.~\eqref{eq:self-similar_ansatz} and~\eqref{eq:selfsimilar_friction_rate} into Eq.~\eqref{eq:nonlinear_balance_modeII}, and using the linearity of the elastic operators, eliminates the common factor $1/t_f$. The resulting leading-order profile equation is
\begin{equation}
\left(\mathcal L_{\hat x\hat y}-f_*\mathcal L_{\hat y\hat y} \right)[D_c\mathcal W(\hat x)] = \sigma_{\hat y\hat y}^{b\,\prime}
    \begin{cases}
        a-b\mathcal W(\hat x),
        &0<\mathcal W(\hat x)\leq1,\\
        a-b,
        &\mathcal W(\hat x)>1.
    \end{cases}
\label{eq:selfsimilar_full}
\end{equation}
This retains the piecewise form obtained by \citet{RayViesca2017}, who mapped the accelerating-slip problem onto a static shear crack with slip-weakening friction. Here, the effective elastic operator additionally includes the contribution of slip-induced normal-stress changes to frictional strength.

Using $L_b=\mu'D_c/(b\sigma_{\hat y\hat y}^{b\,\prime})$ and the stiffness operator $\mathcal K_f$ defined in Eq.~\eqref{eq:elastic_stiffness_operator}, the equivalent dimensionless problem is
\begin{equation}
    \mathcal K_f[\mathcal W(\bar x)] = \frac{L}{L_b}
    \begin{cases}
        \mathcal W(\bar x)-a/b,
        &0<\mathcal W(\bar x)\leq1,\\
        1-a/b,
        &\mathcal W(\bar x)>1,
    \end{cases}
\label{eq:nonlinear_coupled_profile_dimensionless}
\end{equation}
where $\bar x=\hat x/L$ and the same symbol $\mathcal W$ denotes the self-similar profile expressed in normalized coordinates.

We seek positive pinned solutions satisfying $\mathcal W(\bar x)>0$ for $-1<\bar x<1$ and $\mathcal W(\pm1)=0$. %These conditions confine the accelerating component to the rate-weakening patch while allowing bounded background slip in the surrounding regions.
We discretize Eq.~\eqref{eq:nonlinear_coupled_profile_dimensionless} using Gauss--Chebyshev quadrature of the first kind and reconstruct $\mathcal W(\bar x)$ from its gradient using the integration matrix described in Appendix~\ref{app:numerical_scheme}. Integration from $\bar x=-1$ enforces $\mathcal W(-1)=0$; requiring the integral of the gradient over $[-1,1]$ to vanish also enforces $\mathcal W(1)=0$.

The resulting nonlinear system is solved by Newton--Raphson iteration, with a tolerance of $10^{-8}$, for trial values of $L/L_b$, keeping $h/L_b$, $a/b$, fault orientation, and deformation mode fixed, together with $f_*$ for mode II. Because $h/L= (h/L_b)/(L/L_b)$, the elastic matrices are recomputed for each trial half-length. 
We denote by $L_{c,\mathrm{nl}}$ the minimum half-length that admits a positive pinned solution. 

Finally, it is worth mentioning that, for mode II, the nonlinear threshold $L_{c,\mathrm{nl}}$ is obtained within the leading-order approximation in which $\mathcal R_{\mathrm{nl}}$ is neglected. The accuracy of this approximation is assessed in Appendix~\ref{app:coupling_error}. For mode III, instead, $\mathcal L_{\hat y\hat y}=0$, so slip does not modify the effective normal stress. Hence, $\Delta\sigma_{\hat y\hat y}'=0$ and $\mathcal R_{\mathrm{nl}}=0$ exactly, and no approximation of the frictional-strength product is required. The corresponding profile equation is obtained by replacing $\mathcal L_{\hat x\hat y}$ with $\mathcal L_{\hat z\hat y}$.

\subsection{Nonlinear critical lengths}
\label{sec:nonlinear_critical_lengths}

\begin{figure}[t!]
    \centering
    \includegraphics[width=0.65\textwidth]{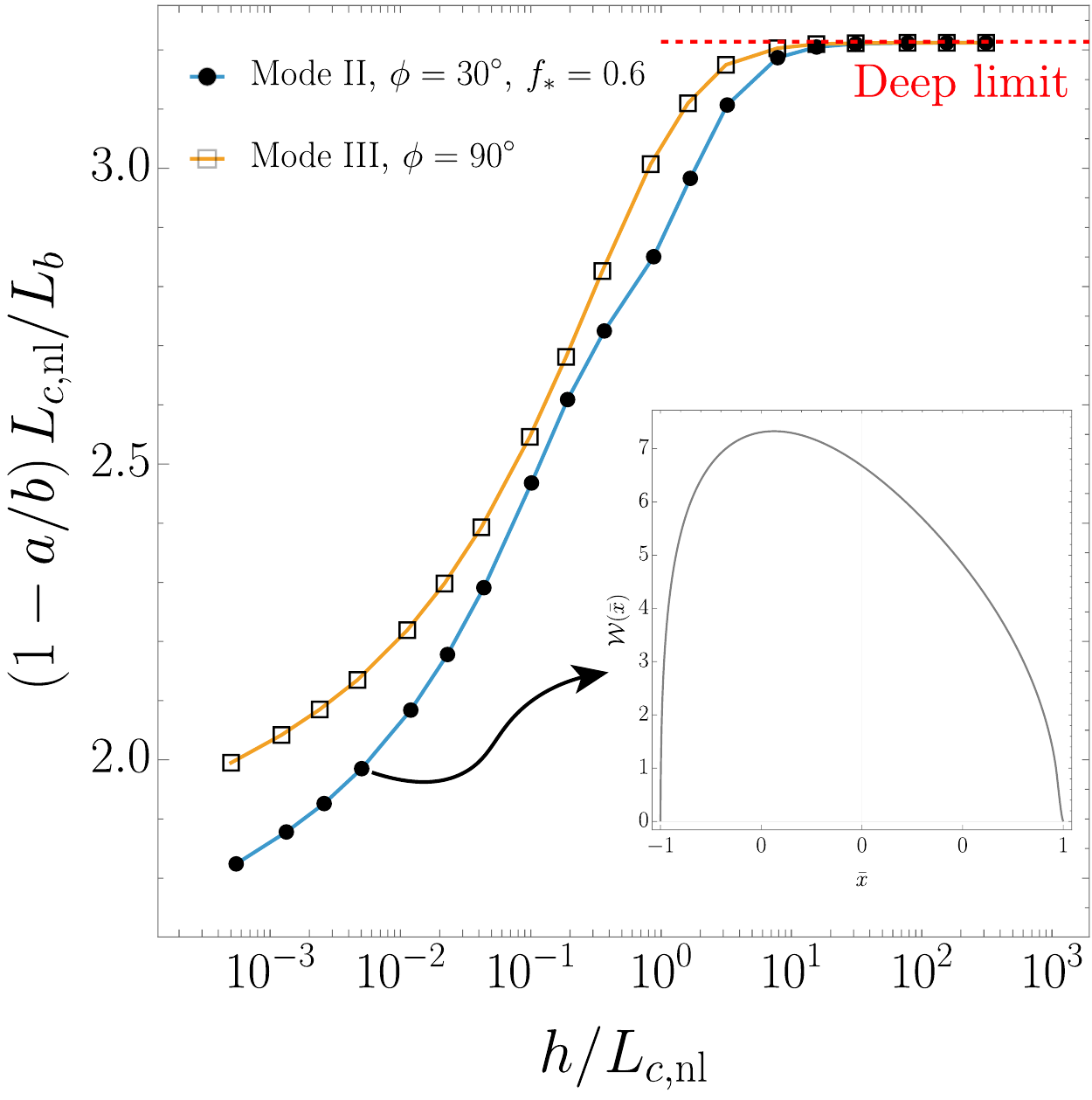}
    \caption{Scaled non-linear critical half-length $(1-a/b) L_{\mathrm{c,\mathrm{nl}}}/L_b$ as a function of the depth-to-critical-half-length ratio $h/L_{\mathrm{c,\mathrm{nl}}}$ for the surface-breaking configuration with $a/b=0.9$. Orange: mode III with $\phi=90^\circ$. Blue: mode II, with $\phi=30^\circ$ and $f_*=0.6$. Each point corresponds to the mininum half-length for which the non-linear profile equation admits a positive pinned solution. The inset shows the corresponding self-similar blow-up profile at $h/L_{\mathrm{c,\mathrm{nl}}}\simeq 5.04\cdot10^{-3}$.}
    \label{fig:non_linear}
\end{figure}

We present the nonlinear stability results in terms of the scaled critical half-length $(1-a/b)L_{c,\mathrm{nl}}/L_b$ and the depth-to-critical-half-length ratio $h/L_{c,\mathrm{nl}}$. Fig. \ref{fig:non_linear} compares a mode II fault with dip $\phi=30^\circ$ and $f_*=0.6$ with a vertical mode III fault, both for $a/b=0.9$. Each point corresponds to an estimate of the minimum positive pinned profile support at a prescribed $h/L_b$. 
This figure shows how the minimum nonlinear nucleation size changes as the critical patch becomes shallow relative to its own half-length. Note, however, that unlike the linear stability analysis, the ordinate $(1-a/b)L_{c,\mathrm{nl}}/L_b$ is not an elastic eigenstiffness. Here, $L_{c,\mathrm{nl}}$ is determined by the minimum patch half-length for which the nonlinear profile equation admits a positive pinned solution.

In the deep limit, $h/L_{c,\mathrm{nl}}\gg1$, the free-surface contribution becomes negligible and the problem approaches that of a pinned rate-weakening patch in an unbounded medium. With the mode-dependent modulus incorporated into $\mu'$, the deep reference is common to mode II and mode III. For $a/b=0.9$, the approximation of \citet{ViescaGaragash2026} gives $L_{c,\mathrm{nl},\infty}/L_b \simeq32.14$, or $\left(1-a/b\right) L_{c,\mathrm{nl},\infty}/L_b \simeq3.214$, where $L_{c,\mathrm{nl},\infty}$ denotes the unbounded-medium pinned critical half-length. This provides a benchmark for the large-depth results.

For the mode II configuration, the computed critical half-length decreases with decreasing burial depth, from approximately $32.1\times L_b$ in the deep regime to $18.2\times L_b$ at $h/L_b=10^{-2}$. The latter corresponds to $h/L_{c,\mathrm{nl}}\simeq5.5\times10^{-4}$ and a scaled ordinate of approximately $1.82$. Thus, $L_{c,\mathrm{nl}}/L_{c,\mathrm{nl},\infty} \simeq0.57$, indicating that the leading-order coupled model predicts a reduction of approximately $43\%$ in the minimum nonlinear nucleation half-length over the depth range examined.

The assessment in Appendix~\ref{app:coupling_error} and Fig. \ref{fig:Error} shows that the coupling approximation is more restrictive for shallow patches and larger slip-rate amplifications. These estimates neglect the contributions from friction and normal-stress changes already present at the start of the assessed time interval. They quantify the omitted stress-rate contribution, not the error in $L_{c,\mathrm{nl}}$.

Within the profile formulation, proximity to the free surface therefore allows positive nonlinear accelerating profiles to be supported on shorter rate-weakening segments than in an unbounded medium. For mode II, this reflects both the modified shear elastic response and the contribution of slip-induced normal-stress changes to frictional strength. For mode III, only the shear elastic response is modified.

Whether this reduction widens or narrows the interval between linear instability and nonlinear blow-up depends on the change in $L_c$. We examine this comparison in the next section by evaluating both thresholds at the same normalized burial depth $h/L_b$.

\section{Discussion}
\label{sec:Discussion}

\subsection{Effect of the free surface on the interval between linear and nonlinear instability}
\label{subsec:discussion_interval_linear_nonlinear}

The results presented above show that proximity to the free surface can reduce both the linear and nonlinear critical half-lengths. The linear reduction is demonstrated for both the locked and unlocked configurations, whereas the nonlinear reduction has been derived here only for the unlocked configuration. Given that the free surface similarly reduces the effective elastic stiffness and linear critical length of the locked fault, we expect the nonlinear critical length to exhibit the same qualitative trend, although establishing this requires extending the nonlinear stability analysis to its nonuniform base state. 
These results have different physical implications: a decrease in $L_c$ allows smaller rate-weakening patches to become unstable to infinitesimal perturbations, potentially giving rise to slow-slip events if the subsequent acceleration remains bounded, whereas a decrease in $L_{c,\mathrm{nl}}$ allows smaller patches to support nonlinear blow-up profiles associated with earthquake nucleation. A reduction in either critical half-length alone therefore does not determine whether the interval between them widens or narrows.

To compare the two stability boundaries, we express both $L_c/L_b$ and $L_{c,\mathrm{nl}}/L_b$ as function of the same normalized burial depth $h/L_b$. We consider the buried, unlocked configuration with $a/b=0.9$, using the same examples as in the nonlinear analysis: mode II reverse fault with $\phi=30^\circ$ and $f_*=0.6$, and mode III vertical strike-slip fault ($\phi=90^\circ$). Within each configuration, all material and frictional parameters are kept fixed while the burial depth is varied. A patch of prescribed depth $h$ and half-length $L$ then corresponds to a single point in the $(h/L_b,L/L_b)$ plane, allowing its size to be compared directly with both thresholds.

For $L<L_c$, the uniform steady-sliding state is stable to infinitesimal perturbations. The interval
$L_c<L<L_{c,\mathrm{nl}}$ includes patches that are linearly unstable but nonlinearly stable, and identifies a regime for frustrated instabilities: perturbations can grow, but the patch is below the size required for the sustained acceleration represented by the nonlinear solutions. Above $L_{c,\mathrm{nl}}$, this size limitation no longer applies. 

\begin{figure}[t!]
    \centering
    \includegraphics[width=0.65\textwidth]{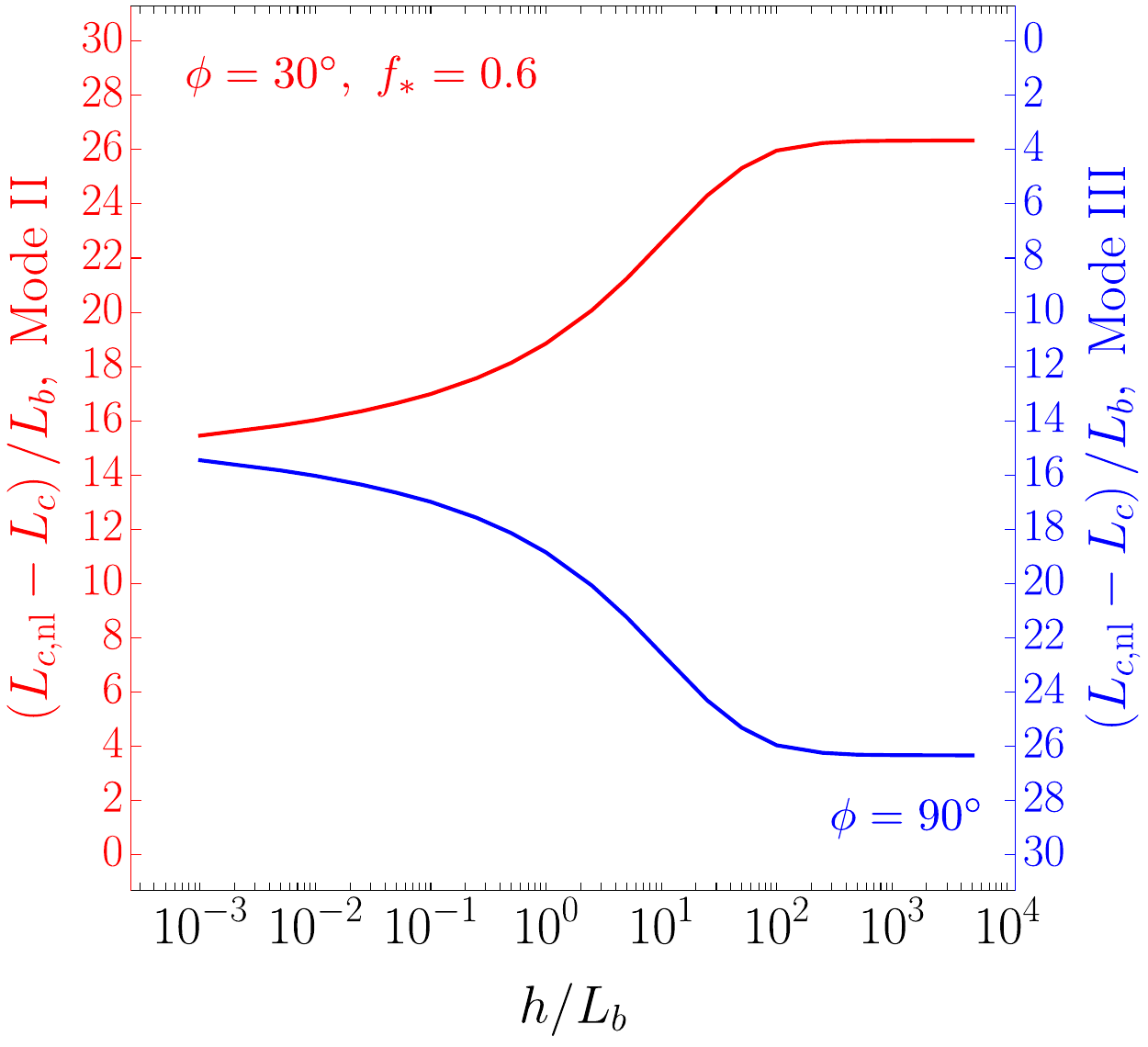}
    \caption{Normalized separation between the nonlinear and linear critical half-lengths, $(L_{c,\mathrm{nl}}-L_c)/L_b$, as a function of normalized burial depth $h/L_b$ for the unlocked configuration with $a/b=0.9$. Red: mode II with $\phi=30^\circ$ and $f_*=0.6$. Blue: mode III with $\phi=90^\circ$. Within each configuration, the two thresholds are evaluated at the same normalized burial depth and with the same material and frictional parameters.}
    \label{fig:non_linear_separation}
\end{figure}

Fig.~\ref{fig:non_linear_separation} shows the normalized separation between the two critical boundaries,
$(L_{c,\mathrm{nl}}-L_c)/L_b$, evaluated at the same $h/L_b$.
In the deep regime, the unbounded-medium predictions provide a common reference for the two deformation modes. For $a/b=0.9$, $L_{c,\infty}/L_b\simeq5.79$, and $L_{c,\mathrm{nl},\infty}/L_b\simeq32.14$, corresponding to a normalized separation of approximately $26.35$. The numerical large-depth results approach this reference value as expected.

For the mode II configuration (red), the interval narrows as the burial depth decreases over the sampled range. At $h/L_b=10^{-2}$, the critical half-lengths are approximately $L_c/L_b\simeq3.14$ and $L_{c,\mathrm{nl}}/L_b=18.24$, giving $(L_{c,\mathrm{nl}}-L_c)/L_b\simeq15.10$.
Relative to the deep reference, this represents a reduction of approximately $43\%$ in the normalized interval width. Thus, for this configuration, the free surface shifts both thresholds toward smaller patch sizes while also bringing them closer together.

The mode III results (blue) provide a complementary comparison without slip-induced normal-stress changes. In this case, changes in the critical lengths arise entirely from the modified shear elastic response. For mode II, the response additionally includes the contribution of normal-stress changes to frictional strength. However, differences between the two configurations cannot be attributed solely to shear--normal coupling, since their dip angles also differ.

\subsection{Fault patch-size-dependent implications for frustrated instabilities}
\label{subsec:discussion_patch_size}

The consequences of these changes depend on the size of the fault rate-weakening patch. To illustrate this, let us consider otherwise identical mode II patches in a deep configuration and at $h/L_b=10^{-2}$. The frustrated-instability intervals are approximately
\begin{equation}
\begin{aligned}
5.79 &< L/L_b < 32.14,
&& \text{deep configuration},\\
3.14 &< L/L_b < 18.24,
&& h/L_b=10^{-2}.
\end{aligned}
\label{eq:discussion_example_intervals}
\end{equation}
These comparisons keep the material and frictional properties fixed, so that changes in the interval reflect the influence of the free surface.

A patch with $L/L_b=4$ lies below the linear threshold in the deep configuration, where sufficiently small perturbations to steady sliding decay. At $h/L_b=10^{-2}$, the same patch lies between the linear and nonlinear thresholds. Proximity to the free surface can therefore move a small patch from linearly stable sliding into the regime for frustrated instabilities. This illustrates how smaller shallow rate-weakening regions may support slow-slip behavior that would not arise spontaneously on otherwise identical patches in a deep setting.

The opposite change occurs for a larger patch with $L/L_b=25$. This patch lies between the two thresholds in the deep configuration but above $L_{c,\mathrm{nl}}$ at $h/L_b=10^{-2}$. In this case, proximity to the free surface moves the patch out of the frustrated-instability interval and into the range capable of supporting nonlinear accelerating profiles that can turn into inertia-driven ruptures (earthquakes). 

A patch with $L/L_b=10$, by contrast, remains between the two thresholds in both configurations. Its general classification therefore remains unchanged, although its distances from the linear and nonlinear boundaries differ.

These examples show that the free surface does not simply favor or suppress frustrated instabilities. It changes which patch sizes can lie in this regime: smaller patches may enter it, whereas larger patches may move beyond the nonlinear nucleation threshold. The reduction in $(L_{c,\mathrm{nl}}-L_c)/L_b$ therefore describes a narrowing in patch-length space, not a probability of slow-slip occurrence.

This distinction is also evident when considering the relative separation of the boundaries. For the mode II example, $L_{c,\mathrm{nl}}/L_c$ changes only slightly, from about $5.55$ in the deep regime to $5.82$ at $h/L_b=10^{-2}$. Thus, while the absolute width of the interval decreases, the relative separation between the two thresholds remains similar.

Consequently, these results should not be interpreted as explaining the relative abundance of shallow and deep slow-slip events. Such an interpretation would require information about the distribution of rate-weakening patch sizes and frictional properties, as well as the subsequent time-dependent slip evolution. The mechanical implication is more specific: accounting for the free surface changes the patch sizes compatible with different instability regimes.

\subsection{Distinct geometric scales for linear and nonlinear instability}
\label{subsec:discussion_geometric_scales}

The linear and nonlinear thresholds also experience the influence of the free surface at different geometric scales. At the same burial depth, their depth-to-critical-half-length ratios satisfy
\begin{equation}
\frac{h}{L_{c,\mathrm{nl}}} = \frac{h}{L_c}\frac{L_c}{L_{c,\mathrm{nl}}} < \frac{h}{L_c}, \qquad L_{c,\mathrm{nl}}>L_c.
\label{eq:discussion_distinct_depth_ratios}
\end{equation}
The nonlinear critical patch is therefore shallower relative to its own size than the linear critical patch. A burial depth at which the unbounded-medium approximation is adequate for the linear threshold may not be adequate for nonlinear nucleation.

For example, at $h/L_b=10$, the mode II results give $L_c/L_b\simeq5.50$ and $L_{c,\mathrm{nl}}/L_b=27.25$. The corresponding geometric ratios are $h/L_c\simeq1.82$ and $h/L_{c,\mathrm{nl}}\simeq0.367$. At this depth, the linear threshold is approximately $5\%$ below its deep reference, whereas the nonlinear threshold is approximately $15\%$ below its corresponding reference. The larger nonlinear critical patch therefore exhibits a more pronounced departure from the unbounded-medium prediction in this example.

This comparison highlights the value of examining both stages of instability. The elastic eigenstiffness determines when the steady-sliding state first loses linear stability, but it does not by itself determine the minimum support of nonlinear accelerating slip. Extending the pinned-nucleation framework to finite-depth fault geometries allows these two effects to be compared under the same physical conditions. For dipping mode II faults, the leading-order effective operator additionally retains shear--normal coupling while preserving the tractable aging-law profile problem developed from the self-similar formulation \citep{Viesca2016b,RayViesca2017,ViescaGaragash2026}.

\subsection{Scope, limitations and future developments}
\label{subsec:discussion_scope}

The present calculations are designed to isolate the mechanical effect of the free surface. We therefore prescribe a spatially uniform background effective normal stress and depth-independent material and frictional properties, and keep these quantities fixed as the burial depth is varied. Slip-induced normal-stress changes are nevertheless retained for mode II deformation. Consequently, the differences obtained between depths arise from the geometric modification of the elastic response by the free surface, rather than from imposed variations in background stress or frictional properties. The free surface is also assumed to be flat; the influence of surface topography represents an additional geometric effect that is not considered here \citep{IshiiTakagi1967}.

An important geometric restriction is that the RW patch itself remains buried throughout the analysis. Its shallow endpoint is located at a strictly positive depth $h>0$, even in the surface-breaking configuration, where the surrounding fault continues through a creeping RS region to the free surface. Moreover, the instability is assumed to remain confined to the prescribed RW segment, with perturbations pinned at its two endpoints. Thus, the limit $h/L\rightarrow0^+$ describes a buried RW patch that becomes shallow relative to its own length; it does not correspond to setting $h=0$. A RW patch that intersects the free surface would require reconsidering the shallow-end boundary condition. Likewise, allowing an instability initiated within the RW region to propagate into the surrounding RS portion and ultimately reach the free surface would remove the assumption of a fixed, pinned instability support. Both cases constitute different stability problems from the one considered here.

The nonlinear stability analysis is further restricted to the surface-breaking, or unlocked, configuration. In this case, the uniform steady-sliding reference state permits the accelerating dynamics to be reduced to the self-similar profile problem developed in Section~\ref{sec:non_linear_stability}. The locked configuration instead has a spatially nonuniform base slip rate and friction coefficient and, for coupled mode II deformation, may also have a time-dependent normal-stress field associated with the background sliding motion. Extending the nonlinear self-similar formulation to this nonuniform reference state requires a separate analysis. We nevertheless expect the nonlinear critical length of the locked configuration to exhibit the same qualitative reduction with proximity to the free surface suggested by the linear results, although this remains to be established. 

For mode III deformation, the normal-stress operator vanishes and the nonlinear profile problem does not require an approximation of the frictional-strength product. For dipping mode II faults, by contrast, the nonlinear boundary remains a leading-order prediction because the product $\Delta f,\Delta\sigma_{\hat y\hat y}'$ is neglected. Its validity therefore requires both this strength increment and its contribution to the stress-rate balance to remain small over the accelerating interval considered. The coupled formulation should consequently not be interpreted as an exact description arbitrarily close to the formal blow-up time.

Finally, natural faults are expected to exhibit depth-dependent effective normal stress, elastic properties, frictional parameters, and state-evolution distance. Such variations would modify both the spatial distribution of frictional resistance and the elasto-frictional length scale $L_b$. Here these quantities are held fixed so that $L_b$ remains constant as $h$ is varied, allowing the free-surface contribution to be isolated. Incorporating realistic depth-dependent properties, together with extensions to surface-reaching RW regions, migrating instability support, and the nonlinear stability of the locked configuration, provides a natural direction for future work.

\section*{Acknowledgments}
We thank Robert C. Viesca for helpful discussions.

\section*{CRediT authorship contribution statement}

\textbf{Ari G. Silver:}
Formal analysis, Investigation, Methodology, Software, Validation, Visualization, Writing -- original draft, Writing -- review \& editing.
\textbf{Federico Ciardo:}
Conceptualization, Formal analysis, Funding acquisition, Investigation, Methodology, Project administration, Software, Supervision, Validation, Visualization, Writing -- review \& editing.

\section*{Declaration of competing interests}
The authors declare that they have no known competing financial interests or personal relationships that could have appeared to influence the work reported in this paper.

\section*{Declaration of generative AI use}

During the preparation of this work, the authors used ChatGPT (OpenAI) to improve the readability of some paragraphs and the abstract. After using this tool/service, the author(s) reviewed and edited the content as needed and take(s) full responsibility for the content of the published article.

\appendix

\section{Elastic kernels for a planar fault in an elastic half-space}
\label{app:elastic_kernels}

We report the elastic kernels used to calculate the shear and normal tractions induced by fault slip in a homogeneous, linear-elastic half-space. Inconsistencies among published half-space dislocation solutions, discussed for example by \cite{ViescaRice2011}, motivate us to explicitly report the expressions used in our calculations, together with their coordinate conventions and verification. 

For mode II deformation, we adopt the plane-strain edge dislocation solution of \cite{Hillsetal1996}. For mode III deformation, we use the corresponding screw dislocation solution obtained using the method of images by \citep{NiewiadomskiRybicki1984}. First, we present the dislocation influence functions and their transformation into the local fault coordinates. We then present the integral kernels entering the governing equations, their reductions for faults parallel and perpendicular to the free surface, as well as the checks used to verify the adopted expressions.

\subsection{Mode II: half-space dislocation solution}
\label{app:Mode_II_dislocation}

We use the global coordinates shown in Fig. \ref{fig:ModelSchematic}, with the elastic half-space occupying $x>0$ and the traction-free surface located at $x=0$. The coordinate $x$ measures depth, whereas $y$ is parallel to the free surface. We consider a straight edge dislocation located at source point $(\xi,\eta)$, with $\xi>0$, and Burgers vectors $\mathbf{b}= b_x \mathbf{e}_x + b_y \mathbf{e}_y$. 

Let $G_{\alpha ij}(x,y;\xi,\eta)$ denote the geometric influence function for the stress component $\sigma_{ij}$ associated with a Burgers vector in the $\alpha$ direction. Thus, the first index specify the Burgers-vector direction, while the last two specify the stress component. The stresses at the field/observation point $(x,y)$ are
\begin{equation}
\begin{pmatrix}
 \sigma_{xx}\\
    \sigma_{yy}\\
    \sigma_{xy}
\end{pmatrix}
=
\frac{2\mu}{\pi(\kappa_{\mathrm K}+1)} 
\begin{pmatrix}
G_{xxx} & G_{yxx}\\
G_{xyy} & G_{yyy}\\
G_{xxy} & G_{yxy}
\end{pmatrix}
\begin{pmatrix}
b_x \\
b_y
\end{pmatrix}
\label{eq:halfspace_modeII_stresses}
\end{equation}
Here $\kappa_{\mathrm K}$ is the Kolosov constant for plane strain, $\kappa_{\mathrm K}=3-4\nu$, so that $\dfrac{2\mu}{\pi(\kappa_{\mathrm K}+1)}=\dfrac{\mu}{2\pi (1-\nu)}=\dfrac{\mu^\prime}{2\pi}$. This is the same elastic prefactor used in the boundary-integral equation in the main text (see, e.g., Eq.~\eqref{eq:elastic_operator}).

To state the influence functions, we introduce
\begin{equation}
\begin{gathered}
    x_1=x-\xi  \qquad x_2 = x+\xi \qquad y_1=y-\eta,\\
    r_1=\sqrt{x_1^2+y_1^2} \qquad r_2=\sqrt{x_2^2+y_1^2}
\end{gathered}
\end{equation}
The distances $r_1$ and $r_2$ are measured from the observation point to the dislocation at $(\xi,\eta)$ and its reflected position $(-\xi,\eta)$, respectively. 

The six influence functions given by \citet{Hillsetal1996} are
\begin{align}
    G_{xxx}&= y_1 \left(-\frac{1}{r_1^2}-\frac{2 x_1^2}{r_1^4}+\frac{1}{r_2^2}+\frac{2 x_2^2}{r_2^4}-\frac{4 \xi  x_2}{r_2^4}+\frac{4 \xi ^2}{r_2^4}+\frac{16 \xi  x_2^3}{r_2^6}-\frac{16 \xi ^2 x_2^2}{r_2^6}\right)\notag\\
    G_{xyy}&=y_1 \left(-\frac{1}{r_1^2}+\frac{2 x_1^2}{r_1^4}+\frac{1}{r_2^2}-\frac{2 x_2^2}{r_2^4}+\frac{12 \xi  x_2}{r_2^4}-\frac{4 \xi ^2}{r_2^4}-\frac{16 \xi  x_2^3}{r_2^6}+\frac{16 \xi ^2 x_2^2}{r_2^6}\right)\notag\\
    G_{xxy}&=-\frac{x_1}{r_1^2}+\frac{2 x_1^3}{r_1^4}+\frac{x_2}{r_2^2}-\frac{2 \xi }{r_2^2}-\frac{2 x_2^3}{r_2^4}+\frac{16 \xi  x_2^2}{r_2^4}-\frac{12 \xi ^2 x_2}{r_2^4}-\frac{16 \xi  x_2^4}{r_2^6}+\frac{16 \xi ^2 x_2^3}{r_2^6}\notag\\
    G_{yxx}&=-\frac{x_1}{r_1^2}+\frac{2 x_1^3}{r_1^4}+\frac{x_2}{r_2^2}-\frac{2 \xi }{r_2^2}-\frac{2 x_2^3}{r_2^4}-\frac{8 \xi  x_2^2}{r_2^4}+\frac{12 \xi ^2 x_2}{r_2^4}+\frac{16 \xi  x_2^4}{r_2^6}-\frac{16 \xi ^2 x_2^3}{r_2^6}\notag\\
    G_{yyy}&=\frac{3 x_1}{r_1^2}-\frac{2 x_1^3}{r_1^4}-\frac{3 x_2}{r_2^2}-\frac{2 \xi }{r_2^2}+\frac{2 x_2^3}{r_2^4}+\frac{16 \xi  x_2^2}{r_2^4}-\frac{12 \xi ^2 x_2}{r_2^4}-\frac{16 \xi  x_2^4}{r_2^6}+\frac{16 \xi ^2 x_2^3}{r_2^6}\notag\\
    G_{yxy}&=y_1 \left(-\frac{1}{r_1^2}+\frac{2 x_1^2}{r_1^4}+\frac{1}{r_2^2}-\frac{2 x_2^2}{r_2^4}-\frac{4 \xi  x_2}{r_2^4}+\frac{4 \xi ^2}{r_2^4}+\frac{16 \xi  x_2^3}{r_2^6}-\frac{16 \xi ^2 x_2^2}{r_2^6}\right)
\end{align}
Note that the dependence on $(x,y;\xi,\eta)$ has been suppressed for compactness. 

\paragraph{Transformation into the local fault coordinates.}

The local coordinates $(\hat{x},\hat{y})$ are defined in Section (\ref{sec:governing_equation}) with $\hat{x}$ tangent to the fault and directed downdip, and $\hat{y}$ perpendicular to ${\hat{x}}$. For the transformation below, it is convenient to consider the complementary angle $\varphi=90^\circ -\phi$, where $\phi$ is the fault dip measured from the horizontal (see Fig. \ref{fig:ModelSchematic}). The vertical depth of the midpoint of the rate-weakening segment is $d = h+ L \cos(\varphi) = h+L\sin(\phi)$.

For observation and source points that lie on the fault, the global coordinates, written in terms of the local coordinate system, are
\begin{equation}
\begin{aligned}
    x&=\hat x\cos(\varphi)+d \quad & y&=\hat x\sin(\varphi) \notag \\
    \xi&=\hat \xi \cos(\varphi) +d & \eta&= \hat \xi \sin(\varphi)
\end{aligned}
\label{eq:onfault_coordinate_mapping}
\end{equation}
These substitutions evaluate the half-space influence functions $G_{\alpha ij}$ at the required source and field locations. 

We define the Burgers-vector rotation matrix
\begin{equation}
\mathsf{R}(\varphi)=
\begin{pmatrix}
        \cos(\varphi) & -\sin(\varphi)\\
        \sin(\varphi) & \cos(\varphi)\\
    \end{pmatrix},
\qquad
\begin{pmatrix}
    b_x\\ 
    b_y
\end{pmatrix}
=
\mathsf{R}(\varphi) 
\begin{pmatrix}
    b_{\hat{x}}\\ 
    b_{\hat{y}}
\end{pmatrix}
\end{equation}
and the stress-tensor rotation matrix
\begin{equation}
\mathsf{T}(\varphi)=
\begin{pmatrix}
        \cos ^2(\varphi) & \sin ^2(\varphi) & \sin (2\varphi) \\
        \sin ^2(\varphi) & \cos ^2(\varphi) & -\sin (2\varphi) \\
        -\sin (\varphi) \cos (\varphi) & \sin (\varphi) \cos (\varphi) & \cos (2\varphi) \\
\end{pmatrix}
\end{equation}
The local influence functions are then obtained from 
\begin{equation}
    \begin{pmatrix}
    G_{\hat{x}\hat{x}\hat{x}}
    & G_{\hat{y}\hat{x}\hat{x}}\\
    G_{\hat{x}\hat{y}\hat{y}}
    & G_{\hat{y}\hat{y}\hat{y}}\\
    G_{\hat{x}\hat{x}\hat{y}}
    & G_{\hat{y}\hat{x}\hat{y}}
\end{pmatrix}
=
\mathsf{T}(\varphi)
\begin{pmatrix}
    G_{xxx} & G_{yxx}\\
    G_{xyy} & G_{yyy}\\
    G_{xxy} & G_{yxy}
\end{pmatrix}
\mathsf{R}(\varphi).
\end{equation}
The matrix on the left of the global influence functions rotates the stress components into the local basis, while the matrix on the right expresses the local Burgers vector in global components.

For mode II slip, the Burgers vector is tangent to the fault, so that $b_{\hat{y}}=0$. Consequently, the influence functions required for the shear and normal traction are $G_{\hat{x} \hat{x} \hat{y}}$ and $G_{\hat{x} \hat{y} \hat{y}}$, respectively. With the coordinate substitutions in Eq.~\eqref{eq:onfault_coordinate_mapping}, the corresponding kernels are
\begin{equation}
\begin{aligned}
    K_{\hat{x}\hat{y}}(\hat{x},\hat{\xi})
    &=G_{\hat{x}\hat{x}\hat{y}},\\
    K_{\hat{y}\hat{y}}(\hat{x},\hat{\xi})
    &=G_{\hat{x}\hat{y}\hat{y}}.
\end{aligned}
\end{equation}
Their explicit dimensionless expressions are given below, after the section where the influence functions for mode III are presented. 

\subsection{Mode III: half-space dislocation solution}
\label{app:mode_III_dislocation}

For mode III deformation, the displacement is perpendicular to the $(x,y)$ plane and all the fields are invariant along $z$ direction, i.e. $\partial(\cdot)/\partial z=0$ (anti-plane deformation).
We consider a straight, screw dislocation located at the source point $(\xi,\eta)$, with $\xi>0$, and Burgers vector $\mathbf{b}=b_z \mathbf{e}_z$. The global and local out-of-place directions coincide.

The half-space solution is obtained by adding an image dislocation at $(-\xi,\eta)$ with opposite Burgers vector. The induced shear stresses are \citep{NiewiadomskiRybicki1984}
\begin{equation}
    \sigma_{zi}(x,y) = \frac{\mu b_z}{2\pi}\, G_{zi}(x,y;\xi,\eta), \qquad i = x,y,
\end{equation}
where the influence functions are
\begin{equation}
\begin{aligned}
    G_{zx}&=-\frac{y-\eta}{(x-\xi )^2+(y-\eta )^2}+\frac{y-\eta }{(x+\xi)^2+(y-\eta )^2}\\
    G_{zy}&=\frac{x-\xi}{(x-\xi )^2+(y-\eta )^2}-\frac{x+\xi}{(x+\xi)^2+(y-\eta )^2}
\end{aligned}
\end{equation}
Using the coordinate mapping and rotation introduced above, the shear kernel in the local fault coordinates is $K_{\hat{z}\hat{y}}(\hat{x},\hat{\xi}) =G_{\hat{z}\hat{y}}$, with elastic prefactor $\mu/(2\pi)$, consistent with $\mu^\prime=\mu$ for mode III. Anti-plane slip does not induce normal-traction changes, so $K_{\hat{y}\hat{y}}=0$. The explicit dimensionless kernels for both deformation modes are given next.

\subsection{Dimensionless integral kernels}
\label{app:Integral_kernels}

The dislocation influence functions introduced above provide the kernels that enter in the boundary-integral representation of fault slip. Using the spatial normalization \eqref{eq:geometric_scaling}, we write the dimensional kernels as
\begin{equation}
    K_{\hat{i}\hat{j}}(\hat{x},\hat{\xi})=\frac{1}{L}\bar{K}_{\hat{i}\hat{j}} (\bar{x},\bar{\xi};\bar{h},\varphi).
\label{eq:appendix_kernel_normalization}
\end{equation}
This is the same expression reported in Eq.~\eqref{eq:kernel_scaling} of the main manuscript. Each kernel is separated into an unbounded-medium contribution ($\bar{h}\to\infty$) and a free-surface correction ($\bar{h}>0$ and bounded). The former is $1/(\bar{x}-\bar{\xi})$ for the shear traction and zero for the normal traction. The latter is regular and non-singular throughout the integration domain. Owing to the Cauchy-like singularity, the shear-traction integrals are therefore understood in the principal-value sense.

The free-surface terms share the denominator function
\begin{equation}
D=(\bar{x}-\bar{\xi})^2\sin^2\varphi+\left[(\bar{x}+\bar{\xi}+2)\cos\varphi+2\bar{h}\right]^2.
\label{eq:kernel_denominator}
\end{equation}
Below, the dependence of $D$ and the numerator functions on $(\bar{x},\bar{\xi};\bar{h},\varphi)$ is suppressed for compactness.

\paragraph{Mode II.} The dimensionless shear and normal kernels are
\begin{equation}
\begin{aligned}
    \bar{K}_{\hat{x}\hat{y}}
    &=
    \frac{1}{\bar{x}-\bar{\xi}}
    +
    \underbrace{
        \frac{N_1^{\hat{x}\hat{y}}}{D}
        +\frac{N_2^{\hat{x}\hat{y}}}{D^2}
        +\frac{N_3^{\hat{x}\hat{y}}}{D^3}
    }_{\displaystyle \bar{K}_{\hat{x}\hat{y}}^{\mathrm{FS}}},
    \\[0.5em]
    \bar{K}_{\hat{y}\hat{y}}
    &=
    \underbrace{
        \frac{N_1^{\hat{y}\hat{y}}}{D}
        +\frac{N_2^{\hat{y}\hat{y}}}{D^2}
        +\frac{N_3^{\hat{y}\hat{y}}}{D^3}
    }_{\displaystyle \bar{K}_{\hat{y}\hat{y}}^{\mathrm{FS}}},
\end{aligned}
\label{eq:dimensionless_modeII_kernels}
\end{equation}
where the shear-traction numerators are
\begin{equation}
\begin{aligned}
    N_1^{\hat{x}\hat{y}} = (\bar{x}-\bar{\xi})\cos(2\varphi) -4\sin^2\varphi\cos\varphi
    \left[(\bar{x}+\bar{\xi}+2)\cos\varphi+2\bar{h}\right],
\end{aligned}
\label{eq:modeII_shear_N1}
\end{equation}
\begin{equation}
\begin{aligned}
    N_2^{\hat{x}\hat{y}} &= 12\bar{h}^2(\bar{x}-\bar{\xi}) + \cos\varphi
    \left[
        56\bar{h}^3
        +12\bar{h}(\bar{x}-\bar{\xi})
        (\bar{x}+\bar{\xi}+2)
    \right]
    +\cos^2\varphi
    \Big[
        8\bar{h}^2(8\bar{x}+13\bar{\xi}+21)
    \\ 
    &
    +2(\bar{x}-\bar{\xi})
        \big(
            \bar{x}(\bar{x}+6)
            +2\bar{\xi}(2\bar{x}+3)
            +\bar{\xi}^2+6
        \big)
    \Big]
    +8\bar{h}\cos^3\varphi
    \left[
        \bar{x}^2
        +2\bar{x}(7\bar{\xi}+8)
        +6\bar{\xi}^2+26\bar{\xi}+21
        -4\bar{h}^2
    \right]
    \\
    &
    -4\cos^4\varphi
    \Big[
        (\bar{x}-\bar{\xi})^3
        +12\bar{h}^2(\bar{x}+\bar{\xi}+2)
        -2(\bar{x}+1)(\bar{\xi}+1)
        (\bar{x}+6\bar{\xi}+7)
    \Big]
    \\
    &
    -16\bar{h}\cos^5\varphi
    \left[
        \bar{x}(\bar{x}+6)
        +2\bar{\xi}(2\bar{x}+3)
        +\bar{\xi}^2+6
    \right]
    -16\cos^6\varphi
    (\bar{x}+1)(\bar{\xi}+1)
    (\bar{x}+\bar{\xi}+2),
\end{aligned}
\label{eq:modeII_shear_N2}
\end{equation}
\begin{equation}
\begin{aligned}
    N_3^{\hat{x}\hat{y}} = &-16 \left[(\bar{x}+1)\cos\varphi+\bar{h}\right]
    \left[(\bar{\xi}+1)\cos\varphi+\bar{h}\right] \left[ \bar{x}+2\bar{h}\cos\varphi +(\bar{\xi}+1)\cos(2\varphi)+1 \right] \\
    &\times \left[(\bar{x}+\bar{\xi}+2)\cos\varphi+2\bar{h}\right]^2.
\end{aligned}
\label{eq:modeII_shear_N3}
\end{equation}
and the normal-traction numerators are instead 
\begin{equation}
    N_1^{\hat{y}\hat{y}}
    =
    -4\sin\varphi\cos^2\varphi
    \left[
        (\bar{x}+\bar{\xi}+2)\cos\varphi+2\bar{h}
    \right],
\label{eq:modeII_normal_N1}
\end{equation}
%
% The sign before the cos^3(varphi) term below differs from
% Eq. (107) of the current PDF. The minus sign follows from
% the stated influence functions and the rotation T G R.
\begin{equation}
\begin{aligned}
    N_2^{\hat{y}\hat{y}}
    &=
    -4\sin\varphi
    \Bigg\{
        6\bar{h}^3
        +2\bar{h}^2\cos\varphi
        (2\bar{x}+7\bar{\xi}+9)
        -2\bar{h}\cos^2\varphi
        \left[
            \bar{x}(\bar{x}-4)
            -2\bar{\xi}(3\bar{x}+7)
            -4\bar{\xi}^2-9+4\bar{h}^2
        \right]
    \\
    &\qquad
        -\cos^3\varphi
        \Big[
            (\bar{x}-\bar{\xi})^3
            +12\bar{h}^2(\bar{x}+\bar{\xi}+2)
            +2(\bar{x}+1)(\bar{\xi}+1)
            (\bar{x}-4\bar{\xi}-3)
        \Big]
    \\
    &\qquad
        -4\bar{h}\cos^4\varphi
        \left[
            \bar{x}(\bar{x}+6)
            +2\bar{\xi}(2\bar{x}+3)
            +\bar{\xi}^2+6
        \right]
        -4\cos^5\varphi
        (\bar{x}+1)(\bar{\xi}+1)
        (\bar{x}+\bar{\xi}+2)
    \Bigg\},
\end{aligned}
\label{eq:modeII_normal_N2}
\end{equation}
\begin{equation}
    N_3^{\hat{y}\hat{y}} = 32\sin\varphi \left[(\bar{x}+1)\cos\varphi+\bar{h}\right] \left[(\bar{\xi}+1)\cos\varphi+\bar{h}\right]^2 \left[ (\bar{x}+\bar{\xi}+2)\cos\varphi+2\bar{h} \right]^2.
\label{eq:modeII_normal_N3}
\end{equation}

\paragraph{Mode III.} The dimensionless mode III shear kernel, instead, reads
\begin{equation}
\bar{K}_{\hat{z}\hat{y}} = \frac{1}{\bar{x}-\bar{\xi}} + \underbrace{\frac{N^{\hat{z}\hat{y}}}{D}}_{\displaystyle \bar{K}_{\hat{z}\hat{y}}^{\mathrm{FS}}},
\label{eq:dimensionless_modeIII_kernel}
\end{equation}
where $D$ is given by Eq.~\eqref{eq:kernel_denominator} and
\begin{equation}
\begin{aligned}
    N^{\hat{z}\hat{y}} = -(\bar{x}-\bar{\xi})\sin^2\varphi - \left[(\bar{x}+\bar{\xi}+2)\cos\varphi+2\bar{h} \right]\cos\varphi.
\end{aligned}
\label{eq:modeIII_shear_numerator}
\end{equation}

\subsection{Verification of the elastic kernels}
\label{app:verification_kernels}
Given the inconsistencies and typographical errors identified in previously published solutions, we report here a series of verification tests for the integral kernels used in this contribution.

\paragraph{Traction-free boundary and field equations.}

For a source at $(\xi,\eta)$ with $\xi>0$, direct substitution of $x=0$ into the mode II influence functions gives
\begin{equation}
    G_{\alpha xx}(0,y;\xi,\eta) = G_{\alpha xy}(0,y;\xi,\eta) =0,
    \qquad \alpha=x,y.
\label{eq:modeII_surface_check}
\end{equation}
Thus, both components of the traction on the free surface vanish for either Burgers-vector orientation. For mode III, the equality $r_1=r_2$ at $x=0$ similarly gives
\begin{equation}
    G_{zx}(0,y;\xi,\eta)=0.
\label{eq:modeIII_surface_check}
\end{equation}

It can be easily shown also that, away from the dislocation, the mode II and mode III influence functions satisfy the equilibrium and compatibility equations.

\paragraph{Unbounded-medium limit.}
For fixed dimensionless source and observation coordinates and fixed fault orientation, the free-surface contributions
vanish as $\bar{h}\to\infty$:
\begin{equation}
    \bar{K}_{\hat{x}\hat{y}}^{\mathrm{FS}}\to0,
    \qquad
    \bar{K}_{\hat{y}\hat{y}}^{\mathrm{FS}}\to0,
    \qquad
    \bar{K}_{\hat{z}\hat{y}}^{\mathrm{FS}}\to0.
\label{eq:kernel_deep_limit_check}
\end{equation}
Consequently, the complete kernels recover the unbounded-medium expressions,
\begin{equation}
    \bar{K}_{\hat{x}\hat{y}}
    \to\frac{1}{\bar{x}-\bar{\xi}},
    \qquad
    \bar{K}_{\hat{z}\hat{y}}
    \to\frac{1}{\bar{x}-\bar{\xi}},
    \qquad
    \bar{K}_{\hat{y}\hat{y}}\to0.
\label{eq:kernel_unbounded_limit}
\end{equation}
%The shear-kernel limits are understood for $\bar{x}\ne\bar{\xi}$, with the corresponding integrals interpreted in the principal-value sense.

\paragraph{Limiting fault orientations.}

The general expressions also recover the kernels for faults perpendicular and parallel to the free surface. To state these reductions compactly, we define $\Delta=\bar{x}-\bar{\xi}$.

For a perpendicular fault, $\phi=90^\circ$ and $\varphi=0$. Defining $S_v=\bar{x}+\bar{\xi}+2(1+\bar{h})$, the kernels reduce to
\begin{equation}
\begin{aligned}
    \bar{K}_{\hat{x}\hat{y}}
    &=
    \frac{1}{\Delta}
    -\frac{1}{S_v}
    -\frac{2(\bar{\xi}+1+\bar{h})}{S_v^2}
    +\frac{4(\bar{\xi}+1+\bar{h})^2}{S_v^3},
    \\[0.4em]
    \bar{K}_{\hat{y}\hat{y}}
    &=0,
    \\[0.4em]
    \bar{K}_{\hat{z}\hat{y}}
    &=
    \frac{1}{\Delta}-\frac{1}{S_v}.
\end{aligned}
\label{eq:vertical_kernel_check}
\end{equation}
In particular, the mode II normal response vanishes identically, as required by the symmetry of this geometry.

For a parallel fault, $\phi=0$ and $\varphi=90^\circ$. Defining $D_h=\Delta^2+4\bar{h}^2$, we obtain
\begin{equation}
\begin{aligned}
    \bar{K}_{\hat{x}\hat{y}}
    &=
    \frac{1}{\Delta}
    -\frac{\Delta}{D_h}
    +\frac{12\bar{h}^2\Delta}{D_h^2}
    -\frac{64\bar{h}^4\Delta}{D_h^3},
    \\[0.4em]
    \bar{K}_{\hat{y}\hat{y}}
    &=
    -\frac{24\bar{h}^3}{D_h^2}
    +\frac{128\bar{h}^5}{D_h^3},
    \\[0.4em]
    \bar{K}_{\hat{z}\hat{y}}
    &=
    \frac{1}{\Delta}-\frac{\Delta}{D_h}.
\end{aligned}
\label{eq:horizontal_kernel_check}
\end{equation}
After accounting for the signed-separation, displacement-discontinuity, and stress conventions, the mode II kernels recover the surface-parallel dislocation solution reported in Appendix A of \citet{ViescaRice2011}. In particular, the free-surface contribution to $\bar K_{\hat{x}\hat{y}}$ reduces to their $K_{xx}$ kernel, whereas $\bar K_{\hat{y}\hat{y}}$ corresponds to $-K_{yx}=K_{xy}$. The latter sign difference follows from our convention that normal stress is positive in compression, whereas \citet{ViescaRice2011} adopt the tension-positive convention.

The expected reflection symmetry is also recovered. Replacing the dip angle $\phi$ by $\pi-\phi$ changes $\varphi$ to $-\varphi$: both shear kernels remain unchanged, whereas the mode II normal kernel changes sign.

\paragraph{Reciprocity and symmetry.}
\citet{ViescaRice2011} used elastic reciprocity and geometric symmetry to resolve a sign inconsistency among published half-space dislocation solutions. In the global coordinates used here, the relevant relation is
\begin{equation}
    G_{xxy}(\xi,y;\xi,\eta) = -G_{yxx}(\xi,y;\xi,\eta), \qquad y\ne\eta.
\label{eq:dislocation_reciprocity_check}
\end{equation}
Thus, along the line $x=\xi$ through the source and parallel to the free surface, the shear-stress influence of a unit Burgers vector normal to the surface is opposite to the normal-stress influence of a unit Burgers vector parallel to the surface.

\begin{figure}
    \centering
    \includegraphics[width=0.48\linewidth]{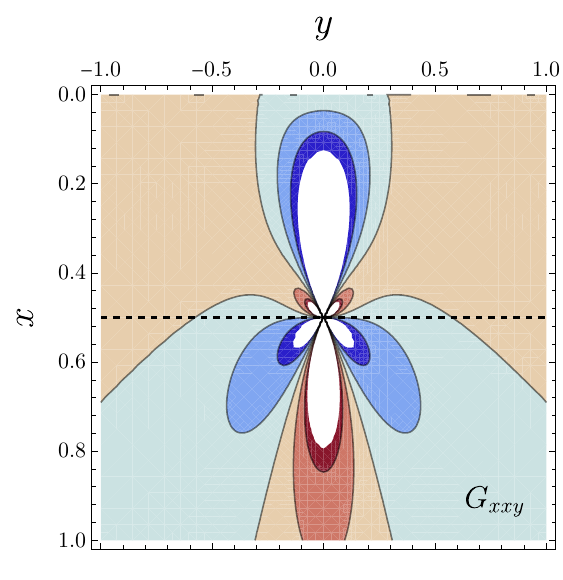}
    \includegraphics[width=0.48\linewidth]{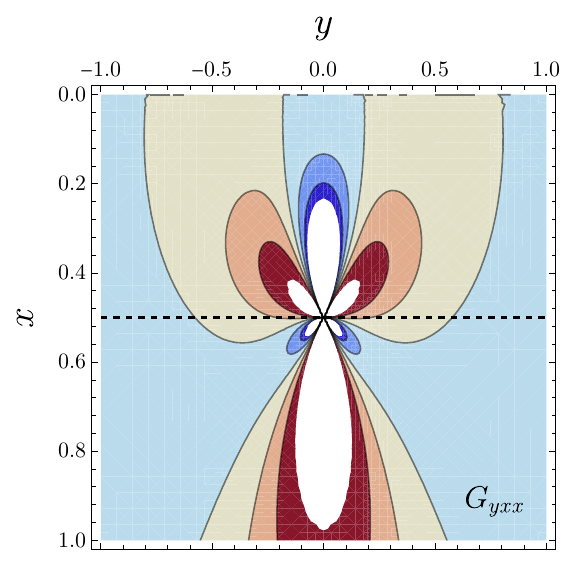}\\
    %[0.5cm]
    %\includegraphics[width=0.48\linewidth]{figures/ComparisonPlot.pdf}
    \caption{Verification of the mode II reciprocity relation. $G_{xxy}(x,y)$ (top-left) and $G_{yxx}(x,y)$ (top-right) for a dislocation $(\xi,\eta)$ at $(x,y)=(0.5,0)$. The property $G_{xxy}(\xi,y;\xi,\eta) = -G_{yxx}(\xi,y;\xi,\eta)$ is satisfied: blue and red colors have opposite sign.}
    %; Contours of $G_{xxy}$ and $G_{yxx}$ at the line of dislocation $x=0.5$ (bottom).} 
    \label{fig:DislocationSolution}
\end{figure}
Direct evaluation of our influence functions gives
\begin{equation}
G_{xxy}(\xi,y;\xi,\eta)=-G_{yxx}(\xi,y;\xi,\eta) =\frac{8\xi^3\left[3(y-\eta)^2-4\xi^2\right]}{\left[(y-\eta)^2+4\xi^2\right]^3}, \qquad y\ne\eta,
\label{eq:dislocation_reciprocity_profile}
\end{equation}
which verifies this relation analytically. Fig. \ref{fig:DislocationSolution} illustrates the two influence functions.

Together, these checks confirm that the adopted dislocation solutions satisfy the elastic field equations and traction-free boundary condition, and that the explicit integral kernels recover the required limits as well as the expected symmetries.

\section{Proof of real and positive eigenstiffnesses}
\label{app:proof_eigenstiffness}

This analysis takes after \citet{UenishiRice2003}, who consider the elastic shear operator associated with an unbounded medium.

Our effective stiffness operator for mode II deformation is defined as
\begin{equation}
    \mathcal{K}_f[\widetilde{V}(\bar{x})]=\frac{1}{2\pi}\int_{-1}^{+1}\frac{\partial \widetilde{V}(\bar{\xi})}{\partial \bar{\xi}}\left[\frac{1}{\bar{x}-\bar{\xi}}\right]d\bar{\xi}+\frac{1}{2\pi}\int_{-1}^{+1}\frac{\partial \widetilde{V}(\bar{\xi})}{\partial \bar{\xi}}\left[\bar{K}^\text{FS}_{\hat x\hat y}(\bar{x},\bar{\xi})-f_*\bar{K}^\text{FS}_{\hat y\hat y}(\bar{x},\bar{\xi})\right]d\bar{\xi}
\end{equation}
For mode III deformation, $\bar{K}^\text{FS}_{\hat x\hat y}\rightarrow \bar{K}^\text{FS}_{\hat z\hat y}$ and $\bar{K}^\text{FS}_{\hat y\hat y}\rightarrow 0$. \citet{UenishiRice2003} showed that the operator associated with the first term on the right-hand side is self-adjoint and positive-definite, yielding real and positive eigenvalues. We now focus on the second term, denoted as $\mathcal{K}_f^\text{FS}$.

Integrating the free-surface operator by parts and keeping in mind that the perturbation vanishes at the boundaries $\widetilde{V}(+1)=\widetilde{V}(-1)=0$ gives
\begin{equation}
    \mathcal{K}^\text{FS}_f[\widetilde{V}(\bar{x})]=-\frac{1}{2\pi}\int_{-1}^{+1}\widetilde{V}(\bar{\xi})\frac{\partial}{\partial \bar{\xi}}\left[\bar{K}^\text{FS}_{\hat x\hat y}(\bar{x},\bar{\xi})-f_*\bar{K}^\text{FS}_{\hat y\hat y}(\bar{x},\bar{\xi})\right]d\bar{\xi}
\end{equation}
and the inner-product is therefore
\begin{equation}
    \langle \widetilde{V}_{j}(\bar{x}),\mathcal{K}^\text{FS}_f[\widetilde{V}_{i}(\bar{x})]\rangle =-\frac{1}{2\pi}\int_{-1}^{+1}\int_{-1}^{+1}\widetilde{V}_{j}(\bar{x})\widetilde{V}_{i}(\bar{\xi})\frac{\partial}{\partial \bar{\xi}}\left[\bar{K}^\text{FS}_{\hat x\hat y}(\bar{x},\bar{\xi})-f_*\bar{K}^\text{FS}_{\hat y\hat y}(\bar{x},\bar{\xi})\right]d\bar{\xi} \;d\bar{x}
\end{equation}

For mode III, 
\begin{align}
    \bar{K}^\text{FS}_{\hat z\hat y,\bar{\xi}}(\bar{x},\bar{\xi})=\frac{-(\bar{x}-\bar{\xi})^2-4{\bar{h}}^2+4\bar{h}((\bar{x}+\bar{\xi}+2)\cos\varphi+2\bar{h})+2((\bar{x}+1)^2+(\bar{\xi}+1)^2)\cos^2\varphi}{\left((\bar{x}-\bar{\xi})^2\sin^2\varphi+((\bar{x}+\bar{\xi}+2)\cos\varphi+2\bar{h})\right)^2}
\end{align}
which possesses the symmetry $\bar{x}\leftrightarrow\bar{\xi}$. Taking advantage of this function property and switching the order of integration, the inner-product simplifies
\begin{align}
    \langle \widetilde{V}_{j}(\bar{x}),\mathcal{K}^\text{FS}_f[\widetilde{V}_{i}(\bar{x})]\rangle
    &=-\frac{1}{2\pi}\int_{-1}^{+1}\left(\int_{-1}^{+1}\widetilde{V}_{j}(\bar{x})\bar{K}^\text{FS}_{\hat z\hat y,\bar{\xi}}(\bar{\xi},\bar{x})d\bar{x}\right)\widetilde{V}_{i}(\bar{\xi})d\bar{\xi}\\
    &=\langle \mathcal{K}^\text{FS}_f[\widetilde{V}_{j}(\bar{x})],\widetilde{V}_{i}(\bar{x})\rangle
\end{align}
meaning that the mode III operator $\mathcal{K}^\text{FS}_f$ is self-adjoint, its eigenvalues are real, and its eigenfunctions are orthogonal. Additionally, as \citet{UenishiRice2003} note, for a medium with no background stress rate, the elastic strain energy induced for slip rate $\widetilde{V}(\bar x)$ along a cut is proportional to $\langle\mathcal{K}_f[\widetilde V(\bar{x})],\widetilde{V}(\bar{x})\rangle$, meaning the operator is also positive-definite and the eigenvalues are positive.

For mode II, however, proving these identities are rather difficult. Using $\phi=90^\circ$ as an example,
\begin{align}
    \bar{K}^\text{FS}_{\hat x\hat y,\bar{\xi}}(\bar{x},\bar{\xi})=-\frac{1}{(\bar{x}+\bar{\xi}+2(1+\bar{h}))^2}+\frac{12(\bar{\xi}+1+\bar{h})}{(\bar{x}+\bar{\xi}+2(1+\bar{h}))^3}-\frac{12(\bar{\xi}+1+\bar{h})^2}{(\bar{x}+\bar{\xi}+2(1+\bar{h}))^4}
\end{align}
One can immediately see that the numerators of the last two terms break the symmetry between $\bar{x}$ and $\bar{\xi}$, preventing the inner-product to be simplified like that of mode III. Nevertheless, the eigenvalues of the mode II operator are found to be real and positive a posteriori.

\section{Numerical schemes for stability analyses}
\label{app:numerical_scheme}

We discretize the elastic operators using Gauss--Chebyshev quadrature of the first kind, following \citet{ViescaGaragash2018}. This quadrature incorporates the inverse-square-root endpoint behavior of the slip-rate gradient. The slip rate itself remains bounded; its perturbation vanishes at both ends of the pinned rate-weakening segment.

\paragraph{Quadrature and elastic matrices.}

Let $g(\bar{x})$ denote a dimensionless slip-rate profile, representing either the base state or a perturbation. We introduce its gradient $dg/d\bar{\xi}= F(\bar{\xi})/\sqrt{1-\bar{\xi}^2}$. The unknown nodal values are $F_j=F(\xi_j)$, evaluated at the $n$ quadrature points
\begin{equation}
    \xi_j=
    \cos\left[\frac{\pi(j-1/2)}{n}\right],
    \qquad
    w_j=\frac{\pi}{n},
    \qquad j=1,\ldots,n.
\label{eq:GC_quadrature_points}
\end{equation}
The equations are enforced at the $n-1$ complementary collocation points
\begin{equation}
    x_i=\cos\left(\frac{\pi i}{n}\right), \qquad i=1,\ldots,n-1.
\label{eq:GC_collocation_points}
\end{equation}
Here $x_i$ and $\xi_j$ denote dimensionless coordinates on $[-1,1]$.

The elastic operators are approximated by
\begin{equation}
    \bar{\mathcal L}_{\hat{\imath}\hat{\jmath}}
    [g](x_i) =
    -\frac{1}{2\pi(L/L_b)}
    \int_{-1}^{1}
    \frac{
        F(\bar{\xi})\,
        \bar K_{\hat{\imath}\hat{\jmath}}
        (x_i,\bar{\xi};\bar h,\varphi)
    }{\sqrt{1-\bar{\xi}^2}}
    \,d\bar{\xi}
    \simeq
    \frac{L_b}{L} \sum_{j=1}^{n} \mathsf K^{\hat{\imath}\hat{\jmath}}_{ij}F_j,
\label{eq:discrete_elastic_operator}
\end{equation}
where
\begin{equation}
\mathsf K^{\hat{\imath}\hat{\jmath}}_{ij} = -\frac{w_j}{2\pi} \bar K_{\hat{\imath}\hat{\jmath}} (x_i,\xi_j;\bar h,\varphi).
\label{eq:discrete_kernel_matrix}
\end{equation}

The matrices $\mathsf K^{\hat{\imath}\hat{\jmath}}$ include both the quadrature weights and the prefactor $-1/(2\pi)$. 

\paragraph{Slip-rate reconstruction and endpoint conditions.}
The slip-rate profile is reconstructed from its gradient as
\begin{equation}
    g(x_i)-g(-1) \simeq \sum_{j=1}^{n}S_{ij}F_j,
\label{eq:slip_rate_reconstruction}
\end{equation}
where
\begin{equation}
    S_{ij} = \sum_{k=0}^{n-1} \left[\Phi_k(x_i)-\Phi_k(-1)\right]B_{kj},
\label{eq:GC_integration_matrix}
\end{equation}
with
\begin{equation}
    B_{kj}
    =
    \begin{cases}
        1/n,
        & k=0,\\[0.3em]
        2\cos\left(k\arccos\xi_j\right)/n,
        & k=1,\ldots,n-1,
    \end{cases}
\label{eq:GC_coefficient_matrix}
\end{equation}
and
\begin{equation}
    \Phi_k(x) =
    \begin{cases}
        -\arccos x,
        & k=0,\\[0.3em]
        -\sin\left(k\arccos x\right)/k,
        & k=1,\ldots,n-1.
    \end{cases}
\label{eq:GC_primitive}
\end{equation}
Thus, prescribing $g(-1)$ fixes the integration constant. The remaining endpoint condition is
\begin{equation}
g(1)-g(-1) = \int_{-1}^{1} \frac{F(\bar{\xi})}{\sqrt{1-\bar{\xi}^2}} \,d\bar{\xi} \simeq \sum_{j=1}^{n}w_jF_j = \Delta g.
\label{eq:GC_endpoint_constraint}
\end{equation}
For slip-rate perturbations, $\widetilde V(-1)=\widetilde V(1)=0$, so that $g(-1)=0$ and $\Delta g=0$. For the locked base-state profile, $\bar V_0(-1)=0$ and $\bar V_0(1)=1$, giving $g(-1)=0$ and $\Delta g=1$.

\paragraph{Base-state slip rate.}

For compactness, we define
\begin{equation}
    \mathsf K_s=
    \begin{cases}
        \mathsf K^{\hat x\hat y}, & \text{Mode II},\\
        \mathsf K^{\hat z\hat y}, & \text{Mode III},
    \end{cases}
    \qquad
    \mathsf K_n=
    \begin{cases}
        \mathsf K^{\hat y\hat y}, & \text{Mode II},\\
        \mathsf 0, & \text{Mode III}.
    \end{cases}
\label{eq:shear_normal_matrices}
\end{equation}

For the locked configuration, let $\mathbf F_0$ contain the gradient of base-state at the quadrature points. The collocation values of the base slip rate are $v_{0,i}=\bar V_0(x_i)$, or, in discretized form $\mathbf v_0=\mathsf S\mathbf F_0$, with $\mathsf{S}=S_{ij}$ being the integration matrix. The base-state equation and endpoint constraint give
\begin{equation}
    \begin{pmatrix}
        \mathsf K_s-\mathsf D_f\mathsf K_n\\
        \mathbf w^{\mathsf T}
    \end{pmatrix}
    \mathbf F_0
    =
    \begin{pmatrix}
        \mathbf 0\\
        1
    \end{pmatrix},
\label{eq:discrete_base_state}
\end{equation}
where $\mathsf D_f=\operatorname{diag}(f_{0,i})$, with $f_{0,i}=f_*+(a-b)\ln v_{0,i}$ and $\mathbf w=(w_1,\ldots,w_n)^{\mathsf T}$ is a row vector. Note that the common factor $(L_b/L)$ in the elastic operators cancels from the homogeneous base-state equation.

When $\mathsf K_n\neq\mathsf 0$ and $f_{0,i}$ depends on $v_{0,i}$, Eq.~\eqref{eq:discrete_base_state} is nonlinear in $\mathbf F_0$ and is solved by Newton--Raphson iteration. %The derivative of $f_{0,i}$ with respect to the reconstructed slip rate must be included in the Newton Jacobian.  
Note that the logarithm requires $v_{0,i}>0$ at the interior collocation points. If the normal operator vanishes, or $f_0$ is prescribed independently of the base slip rate, the system is linear.

For the unlocked configuration, the prescribed uniform base state instead gives $\mathbf v_0=\mathbf 1$, $\mathbf F_0=\mathbf 0$ and $\mathsf D_f=f_*\mathsf I$.
Its nonzero slip rate is given by the integration constant $\bar V_0(-1)=1$.

\paragraph{Eigenstiffness problem.}
For the eigenvalue problems, let $\mathbf F$ contain the nodal values of the perturbation gradient. Because the quadrature weights are equal, the endpoint constraint $\mathbf w^{\mathsf T}\mathbf F=0$ is enforced by writing
\begin{equation}
    \mathbf F=\mathsf R_0\mathbf q, \qquad \mathsf R_0=
    \begin{pmatrix}
        \mathsf I_{n-1}\\
        -\mathbf 1^{\mathsf T}
    \end{pmatrix},
    \qquad
    \mathbf q\in\mathbb C^{n-1}.
\label{eq:perturbation_constraint_elimination}
\end{equation}
Since $\widetilde V(-1)=0$, the perturbation slip rate at the collocation points is
\begin{equation}
\widetilde{\mathbf V} = \mathsf Q\mathbf q, \qquad \mathsf Q=\mathsf S\mathsf R_0.
\label{eq:reduced_integration_matrix}
\end{equation}

For the unlocked configuration, the normalized stiffness operator defined in the main text is
\begin{equation}
    \mathcal K_f=-\frac{L}{L_b}\left(\bar{\mathcal L}_{\hat x\hat y}-f_*\bar{\mathcal L}_{\hat y\hat y}\right),
\label{eq:appendix_effective_stiffness}
\end{equation}
with the shear operator replaced by $\bar{\mathcal L}_{\hat z\hat y}$ and the normal operator set to zero for mode III. The eigenvalue equation
$\mathcal K_f[\widetilde V]=\kappa\widetilde V$
becomes
\begin{equation}
-\left(\mathsf K_s-f_*\mathsf K_n\right)\mathsf R_0\mathbf q=\kappa\,\mathsf Q\mathbf q.
\label{eq:discrete_eigenstiffness_problem}
\end{equation}
Both matrices have size $(n-1)\times(n-1)$. At fixed $\bar h$, orientation, and $f_*$, this problem does not depend explicitly on $L/L_b$.

\paragraph{Linear stability problem.}
We discretize the linearized equations at the reference time $\bar t=0$. Define the base-state normal-stress-rate
vector
\begin{equation}
\mathbf G_0 = \frac{L_b}{L}\mathsf K_n\mathbf F_0,
\label{eq:discrete_base_normal_stress_rate}
\end{equation}
together with
\begin{equation}
\mathsf D_v=\operatorname{diag}(v_{0,i}), \qquad \mathsf D_G=\operatorname{diag}(G_{0,i}).
\label{eq:base_state_diagonal_matrices}
\end{equation}
Let $\widetilde{\boldsymbol\theta}$ contain the state perturbation at the $n-1$ collocation points. Substitution of $\widetilde{\mathbf V}=\mathsf Q\mathbf q$ into the linearized equations gives
\begin{equation}
    \begin{pmatrix}
        \mathsf M & \mathsf N\\
        \mathsf O & \mathsf P
    \end{pmatrix}
    \begin{pmatrix}
        \mathbf q\\
        \widetilde{\boldsymbol\theta}
    \end{pmatrix}
    =
    \lambda
    \begin{pmatrix}
        \mathsf Q & \mathsf 0\\
        \mathsf 0 & \mathsf I
    \end{pmatrix}
    \begin{pmatrix}
        \mathbf q\\
        \widetilde{\boldsymbol\theta}
    \end{pmatrix},
\label{eq:discrete_linear_stability_problem}
\end{equation}
where
\begin{align}
    \mathsf M
    &=
    \beta\, \mathsf D_v
    \left[
        \mathsf Q
        +
        \frac{L_b}{L}
        \left(
            \mathsf K_s-\mathsf D_f\mathsf K_n
        \right)\mathsf R_0
    \right]
    -
    \,b\,\mathsf D_G\mathsf Q,
\label{eq:stability_block_M}
    \\
    \mathsf N
    &=
    \beta\,\mathsf D_v^2
    \left(
        \mathsf D_v-b\,\mathsf D_G
    \right),
\label{eq:stability_block_N}
    \\
    \mathsf O
    &=
    -\mathsf D_v^{-1}\mathsf Q,
\label{eq:stability_block_O}
    \\
    \mathsf P
    &=
    -\mathsf D_v.
\label{eq:stability_block_P}
\end{align}
Here $\beta=b/a$, and $\mathsf I$ is the $(n-1)\times(n-1)$ identity matrix. The generalized eigenvalue problem therefore has total size $2(n-1)\times2(n-1)$.

This construction follows the discretization strategy of \citet{ViescaGaragash2026}, while retaining the shear--normal coupling terms of the present formulation. When $\mathbf G_0=\mathbf 0$, the linearized problem is autonomous. Otherwise, these matrices describe the frozen-time problem at $\bar t=0$.

When the stability threshold is sought at fixed $h/L_b$, changing the trial value of $L/L_b$ also changes $\bar h=(h/L_b)/(L/L_b)$. The geometry-dependent elastic matrices must therefore be re-evaluated for each trial value.

\section{Quasi-dynamic numerical simulations using the Boundary Element Method}
\label{app:QD_simulations}

We use quasi-dynamic earthquake-cycle simulations to validate the results from our linear and nonlinear stability analyses for the surface-breaking and buried faults. In the former, both the linear and nonlinear stability thresholds have been derived, whereas in the latter, only the linear critical value is found.
Details with respect to the time integration scheme, including the Runge–Kutta method with adaptive time stepping, are provided in \citet{CiardoRomanet2026}. The numerical solver used here, however, differs from that of \citet{CiardoRomanet2026} in that it replaces the spectral boundary integral formulation with a space-time boundary element method (BEM) with piecewise constant displacement discontinuities on a uniform mesh. In addition, the integral kernel used here incorporates the free-surface correction, and the elastic matrix that relates source and receiver elements is assembled using an analytically obtained integration result, similar to that of \citet{UenishiRice2003}. 

The simulations shown in Fig.~\ref{fig:Numerics} and \ref{fig:NumericsLocked} are devised to bracket the predicted critical half-lengths. The system parameters chosen are reported in Table~\ref{tab:SimulationParameters} and we perturb the initial elasto-frictional system by setting $\theta_0=1.5 D_c/V_0$, rather than its steady-state value $\theta_0=D_c/V_0$. We plot the evolution of $\log_{10} (V_{\max}/V_\mathrm{dr})$ over time $t$, which respectively corresponds to $\log_{10}(\bar{V}_0+\bar{V}_{\max})$ and $D_c \,\bar{t}/V_\mathrm{dr}$ in our non-dimensionalized analysis. We fix $h/L_b=0.1$, $a/b=0.9$ and simulate $L/L_b$ both below and above the critical values $L_c/L_b$ and $L_{c,\mathrm{nl}}/L_b$. We choose $h/L_b$ to be small to ensure nontrivial free-surface effects. We use $1000$ elements on a uniform mesh and test a discrete set of values of $L/L_b$. 

\begin{table}[t]
    \centering
    \begin{tabular}{ccc}
        \hline
        Parameter & Symbol & Value \\
        \hline
        Reference friction & $f_*$ &  0.6 \\
        RSF direct-effect coefficient & $a$ & $0.9\times 10^{-2}$ \\
        RSF state-effect coefficient & $b$ & $1.0\times 10^{-2}$ \\
        RSF characteristic slip distance & $D_c$ & $1.0\times 10^{-3}$ m\\
        Driving slip rate & $V_\text{dr}$ & $1.0\times 10^{-9}$ m/s\\
        Shear modulus & $\mu$ & $30$ GPa\\
        Poisson's ratio & $\nu$ & 0 \\
        Background normal stress & $\sigma^b_{\hat y\hat y}$ & 100 MPa \\
        Pore fluid pressure & $P_f$ & 0 MPa \\
        Shear wave speed & $c_s$ & 3000 m/s\\
        \hline
    \end{tabular}
    \caption{Input parameters for numerical simulations.}
    \label{tab:SimulationParameters}
\end{table}

\subsection{Surface-breaking fault -- unlocked scenario}
\label{app:QD_simulations_unlocked}

We load the surface-breaking fault using a back-slip method with a uniform initial slip rate. For mode II deformation and dip $\phi=30^\circ$ and $f_*=0.6$, our analysis gives $L_c/L_b\approx3.62$ and $L_{c,\mathrm{nl}}/L_b \approx 19.9$. For mode III deformation and dip $\phi=90^\circ$ our analysis gives $L_c/L_b\approx4.36$ and $L_{c,\mathrm{nl}}/L_b \approx 21.4$.

\begin{figure}[t!]
    \centering
    \includegraphics[width=0.98\linewidth]{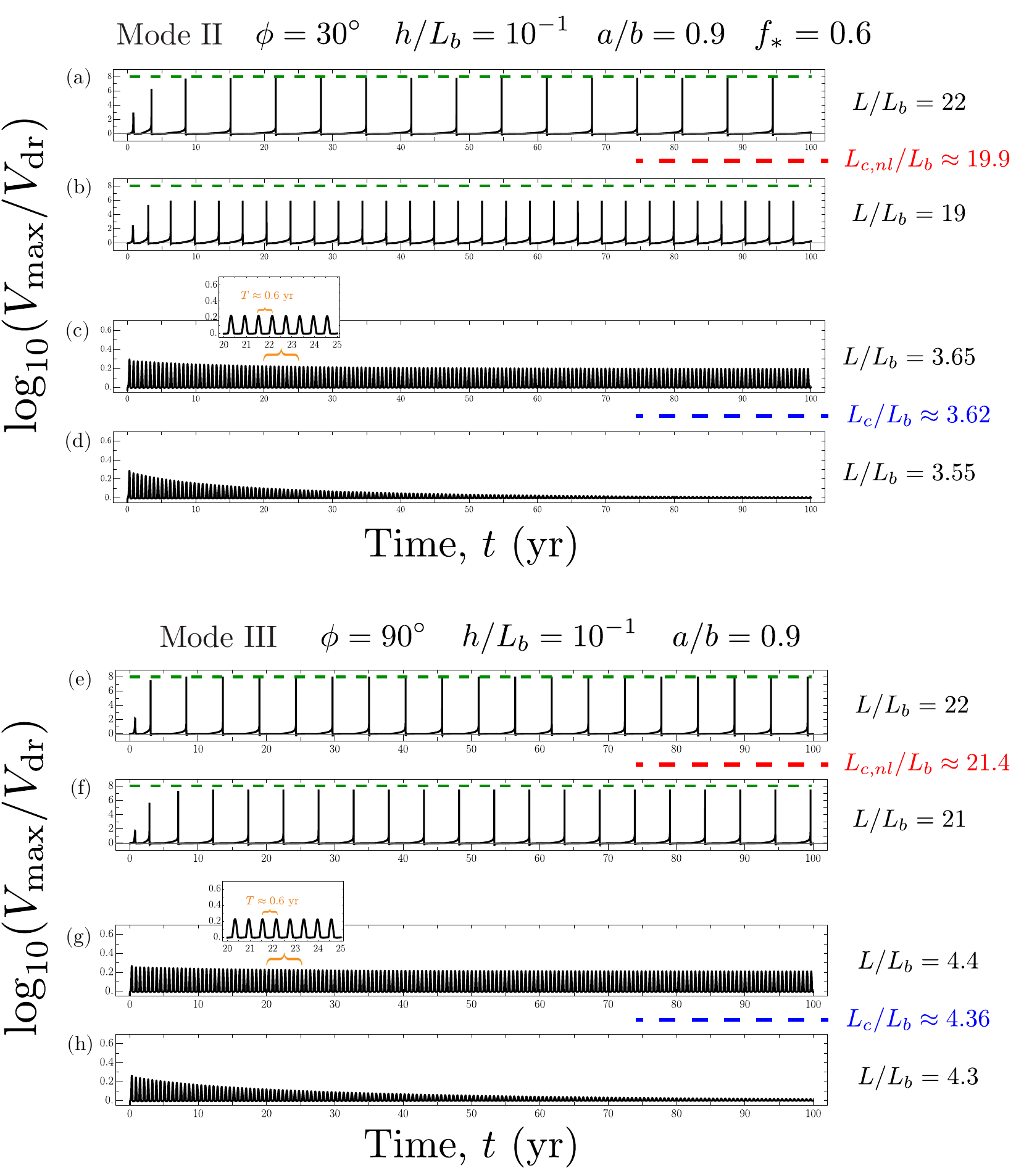}
    \caption{Quasi-dynamic simulations testing the linear and nonlinear critical half-lengths for the unlocked configuration at $h/L_b=0.1$ and $a/b=0.9$. Panels (a)--(d) show mode II deformation with $\varphi=30^\circ$ and $f_*=0.6$, and panels (e)--(h) show vertical mode III deformation. The blue and red annotations indicate the predicted linear and nonlinear critical half-lengths, respectively. The green dashed line denotes the common reference velocity $V_{\mathrm{dyn}}=0.1$ m/s, at which elastodynamic effects are expected to become important under constant effective normal stress. For mode II, slip-induced changes in effective normal stress may shift the local transition velocity below this reference.}
    \label{fig:Numerics}
\end{figure}

To identify accelerations that approach the elastodynamic regime, we use $V_{\mathrm{dyn}}=10^{-1}$ m/s ($\log_{10}\left(V_{\mathrm{dyn}}/V_{\mathrm{dr}}\right)=8$), shown by the green dashed lines in Fig.~\ref{fig:Numerics}. Following \citet{RubinAmpuero2005}, this value provides a representative velocity at which radiation damping and inertial effects become important under constant effective normal stress. It is directly applicable to mode III, where anti-plane slip does not induce normal-stress changes. For mode II, we retain it as a reference velocity, although the corresponding local transition velocity may evolve with the effective normal stress.

For mode III, the predicted linear threshold $L_c/L_b\simeq4.36$ is tightly bracketed by the simulations. At $L/L_b=4.3$, the initial perturbation decays and the system returns to steady sliding, whereas at $L/L_b=4.4$ it develops recurrent bounded slip-rate oscillations. The predicted nonlinear threshold $L_{c,\mathrm{nl}}/L_b\simeq21.4$ is similarly bracketed by $L/L_b=21$ and $22$. At $L/L_b=21$, slightly below the predicted threshold, the maximum slip rate remains below $V_{\mathrm{dyn}}$. At $L/L_b=22$, slightly above the threshold, the maximum slip rate repeatedly reaches the green dashed line. Within the spatial and parameter resolution of the simulations, the mode III results therefore recover both the linear and nonlinear stability boundaries.

The mode II simulations also accurately recover the predicted linear boundary. For $\varphi=30^\circ$ and $f_*=0.6$, the analysis gives $L_c/L_b\simeq3.62$. The simulation at $L/L_b=3.55$ returns to stable creep, whereas that at $L/L_b=3.65$ develops recurrent aseismic slip-rate oscillations. Thus, simulations immediately below and above the predicted threshold recover stable sliding and slow-slip events, respectively.

The insets in Fig. 12(c) and 12(g) show that the recurrence interval between events follows Eq. (\ref{eq:unlocked_mode_period}), the analytically derived equation for perturbation mode period that is valid in the linear regime. Using the relevant values listed in Table \ref{tab:SimulationParameters}, this equation yields $T\approx0.6$ yr.

The mode II nonlinear boundary requires more care because slip induces changes in effective normal stress. The analysis predicts $L_{c,\mathrm{nl}}/L_b\simeq19.9$. At $L/L_b=19$, slightly below this value, the maximum slip rate remains below the fixed reference velocity. At $L/L_b=22$, above the predicted threshold, it reaches $V_{\mathrm{dyn}}$. The transition defined using the common 0.1 m/s reference is therefore bracketed between these two simulated lengths and contains the nonlinear stability prediction.

This comparison should not be interpreted as a precise determination of the value of $L/L_b$ at which $V_{\mathrm{dyn}}$ is reached, since only discrete fault lengths are simulated. In addition, for mode II, slip-induced changes in effective normal stress can modify the velocity scale at which elastodynamic effects become important, so that the fixed value $V_{\mathrm{dyn}}=0.1$ m/s should be regarded as a reference threshold. Given also the leading-order nature of the nonlinear analysis, the simulations should therefore be viewed as supporting the predicted transition rather than as providing an independent high-precision estimate of $L_{c,\mathrm{nl}}$.

\subsection{Buried fault -- locked scenario}
\label{app:QD_simulations_locked}

For the buried fault, we solve for the initial slip rate using Gauss-Chebyshev quadrature as we did in Section \ref{sec:locked}. We then interpolate the initial slip rate vector onto our BEM mesh and use it to load the fault via a back-slip method. For mode II deformation and dip $\phi=30^\circ$ and $f_*=0.6$, our analysis gives $L_c/L_b\approx4.44$. For mode III deformation and dip $\phi=90^\circ$ our analysis gives $L_c/L_b\approx5.38$.

\begin{figure}[t!]
    \centering
    \includegraphics[width=0.99\linewidth]{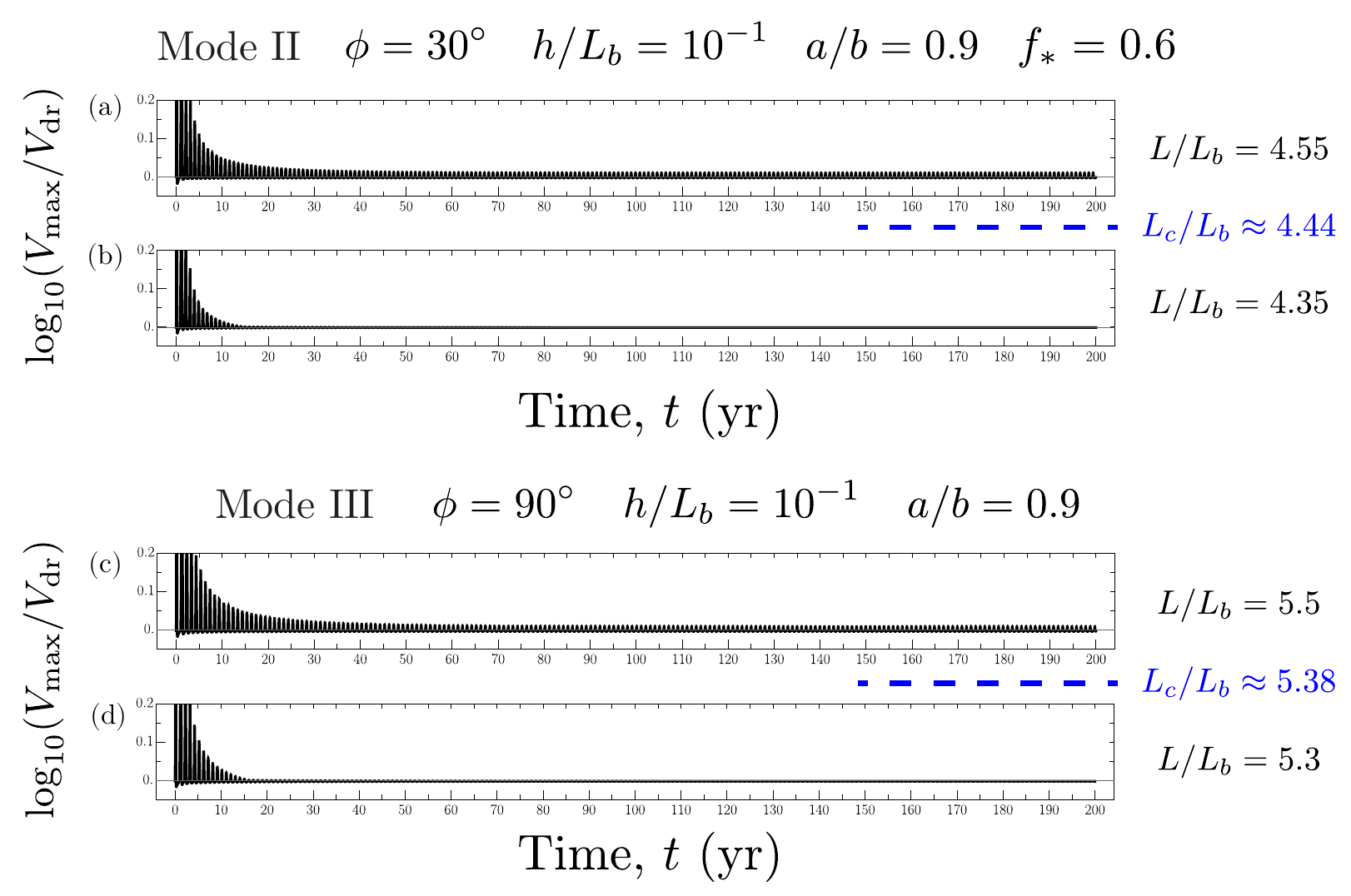}
    \caption{Quasi-dynamic simulations testing the linear critical half-lengths for the locked configuration at $h/L_b=0.1$ and $a/b=0.9$. Panels (a) and (b) show mode II deformation with $\varphi=30^\circ$ and $f_*=0.6$, and panels (c) and (d) show vertical mode III deformation. The blue annotations indicate the predicted linear critical half-lengths.}
    \label{fig:NumericsLocked}
\end{figure}

For both mode II and mode III, the predicted critical lengths for linear instability, $L_c/L_b\simeq4.44$ and $L_c/L_b\simeq5.38$, respectively, are nicely bounded by the simulations--see Figure \ref{fig:NumericsLocked}. At $L/L_b=4.55$ for mode II and $L/L_b=5.5$ for mode III, the perturbation evolves into recurrent bounded oscillations in slip rate. At $L/L_b=4.35$ for mode II and $L/L_b=5.3$ for mode III, the perturbation decays with time and the slip rate returns to its steady state value.

\section{Estimate of the neglected nonlinear coupling term}
\label{app:coupling_error}

We estimate the contribution of $\Delta f\,\Delta\sigma_{\hat y\hat y}'$ using the prescribed slip-rate history and leading aging-law approximation of Section~\ref{sec:non_linear_stability}. For a computed self-similar profile $\mathcal W(\bar{x})$, we define
\begin{equation}
C_W(\bar x) = \frac ab-\min\left[\mathcal W(\bar x),1\right], \qquad G_W(\bar x) \equiv \bar{\mathcal L}_{\hat y\hat y} [\mathcal W](\bar x).
\label{eq:nonlinear_error_profile_functions}
\end{equation}
Thus, Eqs. \eqref{eq:selfsimilar_friction_rate} and the normal component of \eqref{eq:nonlinear_balance_modeII} reduce respectively to the following compact forms: $\dot f\simeq bC_W/t_f$ and $\mathcal L_{\hat y\hat y}[V]=b\sigma_{\hat y\hat y}^{b\,\prime}G_W/t_f$, where $\sigma_{\hat y\hat y}^{b\,\prime}$ is the reference effective normal stress.

We choose a starting time $t_0$ within the accelerating regime and define $\zeta=\ln\left((t_{\mathrm{ins}}-t_0)/t_f\right)$.
For $V=D_c\mathcal W/t_f$, integrating from $t_0$ gives
\begin{equation}
\begin{aligned}
    &\delta(\bar x,t)-\delta(\bar x,t_0) = D_c\mathcal W(\bar x)\zeta,\\
    &\Delta f(\bar x,t) \simeq \Delta f_0(\bar x)+bC_W(\bar x)\zeta,\\
    &\Delta\sigma_{\hat y\hat y}'(\bar x,t) = \Delta\sigma_0'(\bar x)+b\Sigma_rG_W(\bar x)\zeta.
\end{aligned}
\label{eq:logarithmic_strength_increments}
\end{equation}
Here $\Delta f_0=\Delta f(\bar x,t_0)$ and $\Delta\sigma_0'=\Delta\sigma_{\hat y\hat y}'(\bar x,t_0)$ are measured from the reference state. At interior points with $\mathcal W>0$, the slip-rate amplification is $V(t)/V(t_0)=t_{f0}/t_f$.

\begin{figure}[t!]
    \centering
    \includegraphics[width=0.32\linewidth]{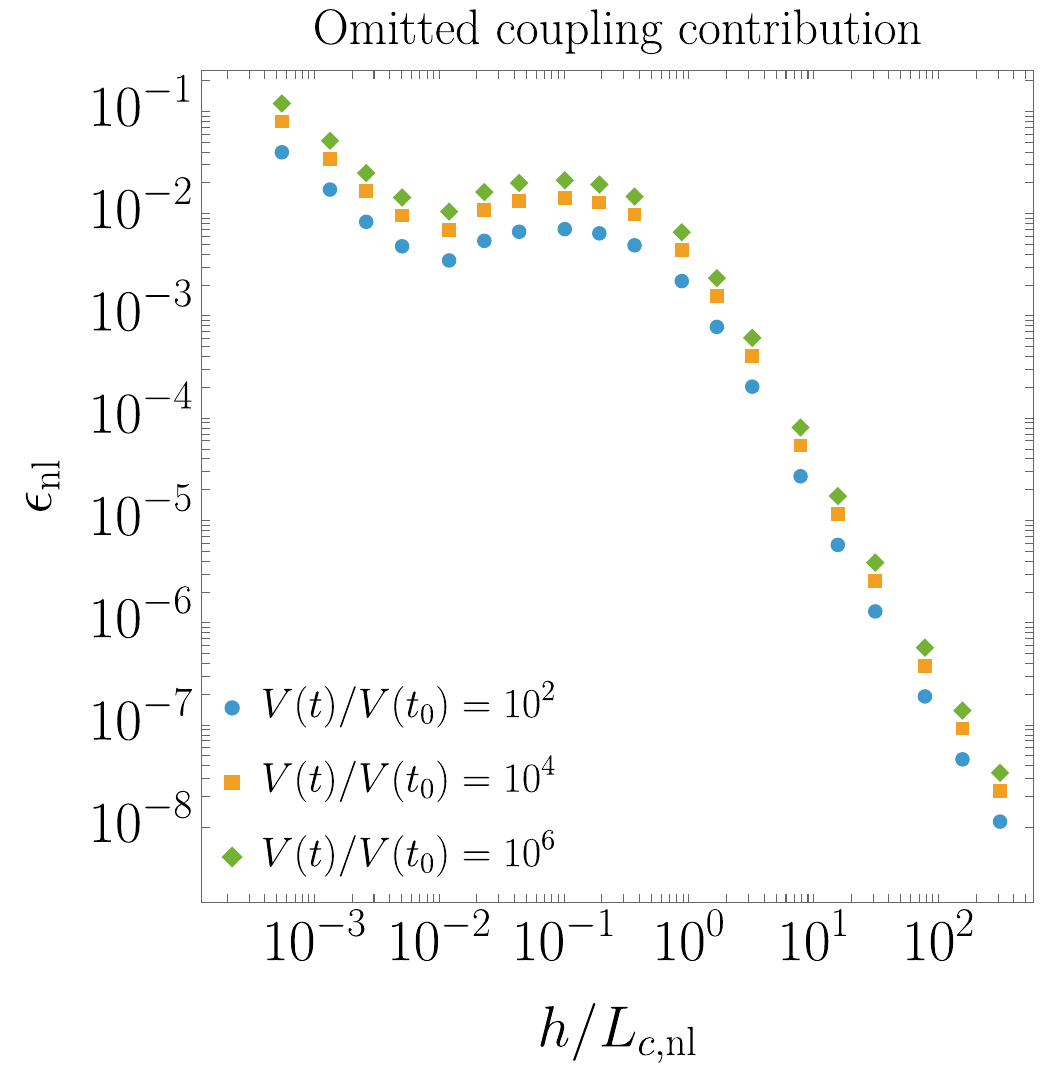}
    \includegraphics[width=0.32\linewidth]{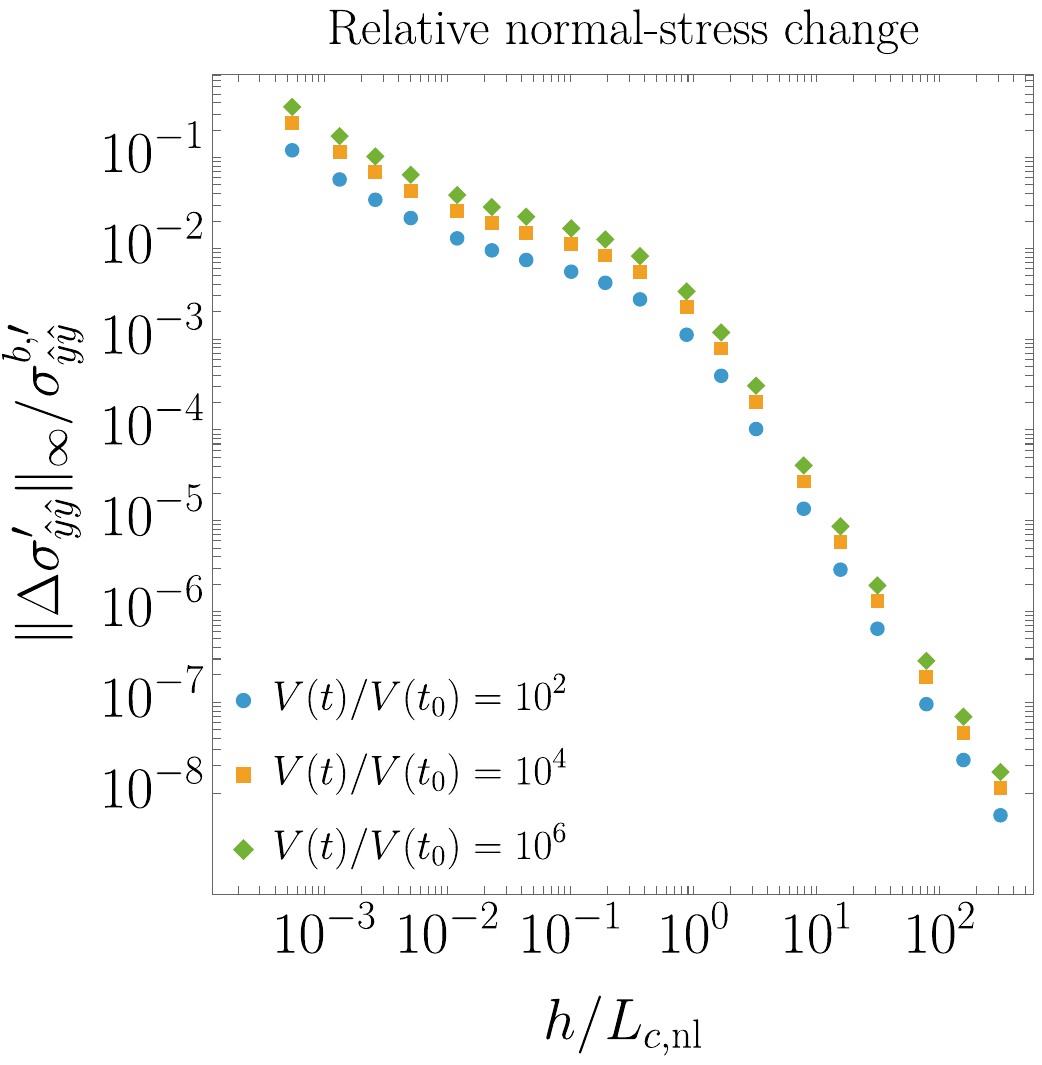}
    \includegraphics[width=0.32\linewidth]{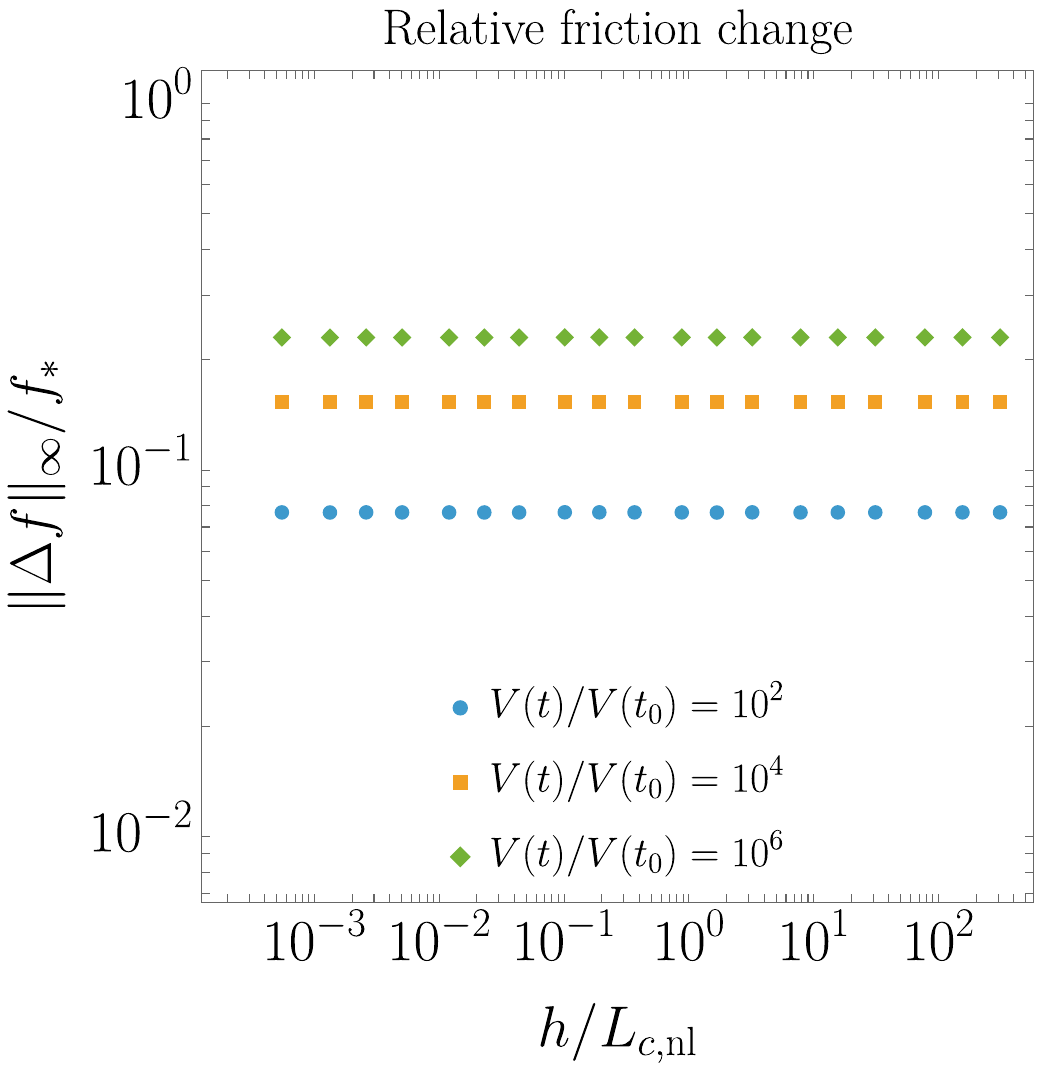}
    \caption{Quantification of the coupling approximation for the mode II example presented in Fig. \ref{fig:non_linear}, using the same parameters and the corresponding nonlinear profiles at $L=L_{c,\mathrm{nl}}$. Left: normalized omitted stress-rate contribution $\epsilon_{\mathrm{nl}}$. Middle: relative effective-normal-stress change, $\|\Delta\sigma_{\hat y\hat y}'\|_\infty/\sigma_{\hat y\hat y}^{b\,\prime}$. Right: relative friction-coefficient change, $\|\Delta f\|_\infty/f_*$. All quantities are plotted against $h/L_{c,\mathrm{nl}}$. Blue circles, orange squares, and green diamonds correspond to slip-rate amplifications $V(t)/V(t_0)=10^2$, $10^4$, and $10^6$, respectively.}
    \label{fig:Error}
\end{figure}

Substituting these expressions into the omitted rate term, Eq.~\eqref{eq:omitted_coupling_rate}, gives
\begin{equation}
    \mathcal R_{\mathrm{nl}} \simeq \frac{b\sigma_{\hat y\hat y}^{b\,\prime}}{t_f}\left[ C_W\frac{\Delta\sigma_0'}{\sigma_{\hat y\hat y}^{b\,\prime}} +G_W\Delta f_0 +2b\zeta C_WG_W\right].
\label{eq:leading_omitted_coupling_rate}
\end{equation}
The last term results from differentiating the product of the two logarithmic increments. Whereas the retained stress-rate terms scale as $1/t_f$, this contribution generally grows as $\zeta/t_f$.

To quantify the importance of the neglected term, we normalize $\mathcal{R}_{\mathrm{nl}}$ by the friction-rate contribution retained in the leading-order model:
\begin{equation}
\epsilon_{\mathrm{nl}}(t) = \frac{t_f\|\mathcal R_{\mathrm{nl}}\|_\infty}{b\sigma_{\hat y\hat y}^{b\,\prime}\|C_W\|_\infty}.
\label{eq:leading_coupling_rate_error}
\end{equation}
Here, $\|\cdot\|_\infty$ denotes the maximum absolute value over the fault segment. 

If the initial offsets $\Delta f_0$ and $\Delta \sigma_0^\prime$ are negligible, Eq.~\eqref{eq:leading_coupling_rate_error} simplifies to
\begin{equation}
\epsilon_{\mathrm{nl}} \simeq 2b\zeta \frac{\|C_WG_W\|_\infty}{\|C_W\|_\infty}.
\label{eq:coupling_error_small_offsets}
\end{equation}
Thus, the neglected term becomes more important for larger $b$, stronger slip-induced normal-stress changes, and larger slip-rate amplification, as expected. 

The approximation is restricted to intervals over which $ \epsilon_{\mathrm{nl}}\ll1$, $\|\Delta f\|_\infty/f_*\ll1$ and $\|\Delta\sigma_{\hat y\hat y}'\|_\infty/\sigma_{\hat y\hat y}^{b\,\prime}\ll1$. These conditions can be checked using Eqs.~\eqref{eq:logarithmic_strength_increments} and~\eqref{eq:coupling_error_small_offsets}, assuming that $\Delta f_0$ and $\Delta \sigma_0^\prime$ are sufficiently small.

Fig. \ref{fig:Error} shows the error estimates for the mode II example in Fig. \ref{fig:non_linear} with $\phi=30^\circ$ and $f_*=0.6$, evaluated using the corresponding profiles at $L=L_{c,\mathrm{nl}}$. As we can observe, the omitted coupling contribution and normal-stress change decrease rapidly in the deep regime, as expected. At the shallowest configuration shown, $h/L_{c,\mathrm{nl}}\simeq5.5\times10^{-4}$, six decades of slip-rate amplification give $\epsilon_{\mathrm{nl}}\simeq0.119$ and $\|\Delta\sigma_{\hat y\hat y}'\|_\infty/\sigma_{\hat y\hat y}^{b\,\prime} \simeq0.361$. The relative friction change is nearly independent of depth, with values of approximately $0.077$, $0.153$, and $0.230$ for two, four, and six decades of amplification. Under the negligible-offset assumption, these estimates are well below 1, and indicate that the approximation is more restrictive for shallow patches and longer acceleration intervals. Note that these estimates measure only the neglected coupling term under the leading aging-law approximation. They do not assess the accuracy of the state-evolution approximation (or provide an error bound on $L_{c,\mathrm{nl}}$).

% ----------------------------------------------------------------------
% References

\bibliographystyle{plainnat}
\bibliography{ref}

\end{document}